\documentclass[twocolumn]{aastex631}
\usepackage{amsmath,amssymb,amstext}
\usepackage{gensymb}
\usepackage{multirow}
\usepackage{rotating}
\usepackage{tabularx}
\usepackage{comment}
\usepackage{multirow}
\usepackage{natbib}

\usepackage{xspace}
\usepackage{booktabs}
\usepackage[version=4]{mhchem}

\newcommand{\jwst}{\texttt{jwst}\xspace}
\newcommand{\eureka}{\texttt{Eureka!}\xspace}
\newcommand{\exotedrf}{\texttt{ExoTEDRF}\xspace}

\newcommand{\jedi}{\texttt{ExoTiC-JEDI}\xspace}
\newcommand{\picaso}{\texttt{PICASO}\xspace}
\newcommand{\poseidon}{\texttt{POSEIDON}\xspace}

\usepackage{xspace}
\usepackage{upgreek}
\newcommand{\um}{\ensuremath{\upmu\mathrm{m}}\xspace}

\defcitealias{Lustig-Yaeger2023}{Lustig-Yaeger \& Fu et al. 2023}
\defcitealias{Moran2023}{Moran \& Stevenson et al. 2023}
\defcitealias{May2023}{May \& MacDonald et al. 2023}

\begin{document}

\title{HAT-P-11b with NIRSpec/G395H: A Warm Neptune with CO$_2$, Aerosols, and No Evidence for Sulphur Photochemistry}
%HAT-P-11b: A Low-Metallicity Warm Neptune lacking SO$_2$

%paper champion, theory lead 

\author[0000-0001-8703-7751]{Lili Alderson} 
\altaffiliation{Joint First Authors}
% \email{lili.alderson@cornell.edu}
\affiliation{Department of Astronomy, Cornell University, 122 Sciences Drive, Ithaca, NY 14853, USA}

\author[0000-0001-9665-5260]{Charlotte Fairman} 
\altaffiliation{Joint First Authors}
% \email{charlotte.fairman@bristol.ac.uk}
\affiliation{School of Physics, University of Bristol, HH Wills Physics Laboratory, Tyndall Avenue, Bristol BS8 1TL, UK}

\author[0000-0002-6721-3284]{Sarah E. Moran} 
\affiliation{Department of Astronomy, University of Maryland, 4296 Stadium Drive, College Park, MD 20742, USA}

\author[0009-0009-6718-6595]{Skylar S. Larsen} 
\affiliation{Department of Astronomy, Cornell University, 122 Sciences Drive, Ithaca, NY 14853, USA}

\author[0000-0003-0973-8426]{Eva-Maria Ahrer} 
\affiliation{Max-Planck-Institut f\"{u}r Astronomie, K\"{o}nigstuhl 17, 69117 Heidelberg, Germany}

\author[0000-0002-3328-1203]{Michael Radica} 
\affiliation{Department of Astronomy \& Astrophysics, University of Chicago, 5640 South Ellis Avenue, Chicago, IL 60637, USA}

\author[0000-0002-8837-0035]{Julianne I. Moses} 
\affiliation{Space Science Institute, Boulder, CO 80301, USA}

\author[0000-0003-4328-3867]{Hannah R. Wakeford} 
\affiliation{School of Physics, University of Bristol, HH Wills Physics Laboratory, Tyndall Avenue, Bristol BS8 1TL, UK}

\author[0000-0002-8507-1304]{Nikole K. Lewis}
\affiliation{Department of Astronomy, Cornell University, 122 Sciences Drive, Ithaca, NY 14853, USA}

\author[0000-0002-8515-7204]{Jayesh Goyal}
\affiliation{School of Earth and Planetary Sciences (SEPS), National Institute of Science Education and Research (NISER), HBNI, Odisha, India}

\author[0000-0002-9733-0617]{Matt Lodge} 
\affiliation{School of Physics, University of Bristol, HH Wills Physics Laboratory, Tyndall Avenue, Bristol BS8 1TL, UK}

\author[0000-0003-4816-3469]{Ryan J. MacDonald}
\affiliation{School of Physics and Astronomy, University of St Andrews, North Haugh, St Andrews, KY16 9SS, UK}

\author[0000-0002-2643-6836]{Daniel Valentine} 
\affiliation{School of Physics, University of Bristol, HH Wills Physics Laboratory, Tyndall Avenue, Bristol BS8 1TL, UK}

% \author[0000-0002-2643-6836]{Jeff?} 
% \affiliation{An Institution}

% \author[0000-0002-2643-6836]{Maria?} 
% \affiliation{An Institution}

\begin{abstract}

We present two JWST NIRSpec/G395H transit observations of the $\sim$800\,K, 0.45\,R$_\mathrm{J}$, 0.08\,M$_\mathrm{J}$ exo-Neptune HAT-P-11b, which was previously observed to have an anomalously low metallicity $\sim$0.1$\times$\,solar) for its mass. We refine the orbital parameters of HAT-P-11b using 11 sectors of TESS data to inform our JWST reductions, resulting in a 2.8--5.2\,$\mu$m transmission spectrum with a median transit depth uncertainty of 50\,ppm across three independent reductions. Across both visits, we see increased absorption at 4.4\,$\mu$m, corresponding to \ce{CO2}, but not at 4.05\,$\mu$m, which would correspond to \ce{SO2}. We interpret our transmission spectrum with \poseidon free chemistry retrievals and \picaso thermochemical equilibrium and \texttt{PICASO+KINETICS} disequilibrium forward models. With our NIRSpec/G395H data alone, we are unable to constrain the atmospheric composition, with variations in the retrieved \ce{CO2} abundance (Visit 1=$-4.83^{+1.71}_{-1.30}$, Visit 2=$-2.75^{+1.48}_{-3.40}$).
Our forward models strongly favour cloudy $<$50$\times$\,solar atmospheres over cloud-free high-metallicity atmospheres, and rule out the presence of sulphur photochemistry in atmospheres $>$10$\times$\,solar.
When we combine our JWST observations with archival HST STIS and WFC3 spectra, our retrievals, which include a stellar contamination component, find strong evidence for \ce{CO2} ($\ln{B} = 22.78$) and \ce{H2O} ($\ln{B} = 7.89$), weak evidence for \ce{CH4} ($\ln{B} = 1.98$) and no \ce{SO2}. 
Though HAT-P-11A is currently in a quiescent phase, we retrieve on the 0.3--5.2\,$\mu$m transmission spectrum with and without stellar contamination, as the HST observations were obtained during the earlier, more active period. A range of possible atmospheric metallicities are plausible depending on the retrieval set-up. Without the inclusion of stellar contamination, we find a sub-solar metallicity in agreement with previous analyses, but when considering stellar contamination, we find a more enhanced metallicity, consistent with expectations for exo-Neptunes based on the Solar System mass metallicity trend.

\end{abstract}


%%%%%%%%%%%%%%%%%%%%%%%%%%%%%%%%%%%%%%%%%%%%%%%%%%%%%%%%%%%
\section{Introduction} 
\label{section:intro}
%%%%%%%%%%%%%%%%%%%%%%%%%%%%%%%%%%%%%%%%%%%%%%%%%%%%%%%%%%%

Exo-Neptunes -- exoplanets of similar size to Neptune and Uranus -- represent a parameter space of complex and intriguing potential, with a diverse possible range of formation histories \citep[e.g.,][]{Rogers2011,Helled2014}, interiors \citep[e.g.,][]{Zeng2019,Guzman-Mesa2022}, and atmospheric chemistries \citep[e.g.,][]{Moses2013,Crossfield2017,moses22,Brande2023}. Observations of the Solar System giant planets show a tentative trend that suggests that lower-mass planets, including those of Neptune-size, should have enhanced atmospheric metallicities assuming formation via core accretion \citep{Pollack1996, Fortney2013, Mordasini2016}.
%Studies of exoplanets have long tried to search for trends and correlations between atmospheric and other system properties, in the hopes of understanding the driving factors behind spectroscopic observations. One of the first such trends to emerge was the expectation based on the Solar System giant planets that lower-mass planets should have enhanced atmospheric metallicities assuming formation via core accretion \citep{Pollack1996, Fortney2013, Mordasini2016}. 
Exo-Neptunes would therefore be expected to have super-solar metallicities to the order of $\sim$100$\times$\,solar; but, observations of exo-Neptunes with HST present a confusing picture, with sub- and super-solar outliers \citep[e.g.,][]{Crossfield2013,Ehrenreich2014,Wakeford2017Sci,Lothringer2018,Benneke2019,Chachan2019,WakefordDalba2020}. 

However, the metallicities of most exoplanets observed prior to JWST are derived from the measured abundance of H$_2$O, whereas the Solar System mass-metallicity trend is typically derived through the measured CH$_4$ abundance \citep[e.g.,][]{Atreya2016}, thus presenting a mismatch between the methods used to obtain the Solar System versus the exoplanet trend. For exo-Neptune atmospheres in particular, the dominant carbon-bearing species -- whether CH$_4$, CO$_2$ or CO -- is expected to be highly sensitive to the temperature, metallicity, and C/O ratio \citep{lodders2010,Moses2013GJ436,venot2014}, so understanding the carbon inventory of their atmospheres is key to probing the atmospheric chemistry. 

Disequilibrium chemistry is also expected to play a key role in the atmospheres of exo-Neptunes, altering the abundances of species away from equilibrium expectations and complicating the interpretation of derived properties such as metallicity and C/O \citep{Line2011,Moses2011,venot2014,Zamyatina2023,mukherjee25}. Disequilibrium chemistry is an important consideration for exo-Neptunes, in part because photochemical processes are expected to be more dominant at temperatures $\lesssim$1000\,K \citep[e.g.,][]{Zahnle2009,moses24,Crossfield2025,mukherjee25}, and exo-Neptunes tend to be cooler than their hot Jupiter counterparts (due to the presence of the hot Neptune desert, a paucity of short-period Neptune-sized exoplanets, \citealt{Mazeh2016}) and so are more likely to occupy this parameter space. 
%The importance of disequilibrium chemistry for exo-Neptunes occurs in part because exo-Neptunes tend to be cooler than their hot Jupiter counterparts (due to the presence of the hot Neptune desert, a paucity of short-period Neptune-sized exoplanets, \citealt{Mazeh2016}), and photochemical processes are expected to be more dominant at ``warmer" temperatures \citep[e.g.,][]{Zahnle2009,moses24,Crossfield2025,mukherjee25}.
Although a wide range of chemical species are impacted by disequilibrium chemistry, the presence of sulphur-bearing species such as SO$_2$ and CS$_2$ are among the clearest diagnostics for the presence of these processes, particularly photochemistry \citep{Zahnle2009,Tsai2023,moses24,Crossfield2025,Triantafillides2026,yang26}.

JWST, with its ability to obtain spectroscopy at IR wavelengths $>$0.6\,$\mu$m, presents some of the first opportunities to understand carbon and sulphur chemistry within exo-Neptune atmospheres. Early results include detections of CO$_2$ \citep[e.g.,][]{Welbanks2024,Barat2025,Gressier2025,Mayo2025,Sarkar2026}, CH$_4$ \citep[e.g.,][]{Beatty2024,Barat2025,Sarkar2026}, SO$_2$ \citep[e.g.,][]{Beatty2024,Dyrek2024,Barat2025,Gressier2025}; and studies tracing the importance of aerosols \citep[e.g.,][]{Gao2023,Kempton2023,Dyrek2024,Coulombe2025,Ashtari2026}.
%With detections of sulphur-bearing species one of the stand-out advances from JWST across all transiting exoplanets \citep[see e.g.,][]{Alderson2023,Rustamkulov2023,Dai2026,Triantafillides2026}, recent studies have begun to probe population trends, finding a so-called shoreline between SO$_2$ and metallicity \citep{crossfield25} and  CS$_2$ \citep{yang26}.

\subsection{The HAT-P-11 System}

One of the first Neptune-sized exoplanets to be discovered \citep{Bakos2010}, HAT-P-11b has a radius of 5\,R$_\mathrm{\oplus}$, and a mass of 25.4\,M$_\mathrm{\oplus}$ \citep[$\sim$1.15\,R$_\mathrm{Neptune}$, $\sim$1.6\,M$_\mathrm{Neptune}$;][]{Basilicata2024}. Orbiting its K4-type host star with a period of 4.89\,days \citep{Huber2017}, HAT-P-11b is on an eccentric orbit, varying in equilibrium temperature between 630--950\,K throughout its orbit (see Table \ref{table:system}). The orbit of HAT-P-11b is close to polar, with a sky-projected obliquity of $\lambda\sim106\degree$ \citep{Winn2010, Hirano2011, Sanchis-Ojeda2011} and the stellar rotational pole inclined away from the observer by $\sim$100$\degree$ \citep{Deming2011, Morris2017_dynamo}. 

\begin{deluxetable}{lll}
%\tablewidth{0pt}
\tablehead{\colhead{Property}&\colhead{Value}&\colhead{Reference}}
\startdata
P (d) &  4.887802443$\pm$3.4$\times10^{-8}$ & \citet{Huber2017} \\
M$_\mathrm{p}$ (M$_\mathrm{J}$) & 0.0787$\pm$0.0048 & \citet{Basilicata2024} \\
R$_\mathrm{p}$ (R$_\mathrm{J}$) & 0.4466$\pm$0.0059 & \citet{Basilicata2024} \\
$e$ & 0.218$^{+0.034}_{-0.031}$ & \citet{Yee2018} \\
$\omega$ ($\degree$) & 199$^{+184}_{-16}$ & \citet{Yee2018}\tablenotemark{$*$} \\
$\lambda$ & 106$\degree$ & \citet{Sanchis-Ojeda2011} \\
T$_\mathrm{eq}$ (K) &  789\tablenotemark{$\dagger$} &  \\
\hline
R$_{*}$ (R$_{\odot}$) & 0.695$\pm$0.015 & \citet{Southworth2011} \\
T$_\mathrm{eff}$ (K) & 4780$\pm$50 & \citet{Southworth2011} \\
log(g) & 4.663$\pm$0.012 & \citet{Southworth2011} \\
{[}M/H{]} & 0.31$\pm$0.05 & \citet{Southworth2011} \\
P$_\mathrm{Rot}$ (d) & $\sim$29.2 & \citet{Bakos2010} 
\tablecaption{System Properties for HAT-P-11b.}
\enddata 
\tablenotetext{*}{\citet{Yee2018} report $\omega=19\degree$, however, this value is obtained using \texttt{RadVel} \citep{Fulton2018_radvel}, which fits for the argument of periastron of the stellar orbit. To obtain the argument of periastron of the planet's orbit, 180$\degree$ must be added to this value. } 
\tablenotetext{\dagger}{Value at transit calculated using the orbital parameters of \citet{Yee2018}.} 
\label{table:system}
\end{deluxetable}

HAT-P-11A is a known active star, and is among the most well-studied exoplanet hosts \citep[e.g.,][]{Winn2010,Deming2011,Sanchis-Ojeda2011,Beky2014,Beky2014spotrod,Morris2017_dynamo,Morris2017_chromosphere,Morris2018,Yee2018,morris2020,Schutte2023,Basilicata2024,Morris2025,Niraula2026}. Observed extensively by the Kepler Mission from 2009--2011, spot crossing events have been observed to be extremely common, with a least one, if not multiple, spots present in the majority of transits of HAT-P-11b \citep{Sanchis-Ojeda2011,Beky2014,Morris2017_dynamo}. During the \textit{Kepler} era, the light curve of HAT-P-11A showed pronounced rotational modulation, with an amplitude of $\sim$2\% \citep{Morris2017_chromosphere,Niraula2026} and a stellar rotation period of $\sim$29\,days \citep{Bakos2010,Sanchis-Ojeda2011,Beky2014}. Given HAT-P-11b's period of 4.89\,days, this produces a stellar-to-planetary period ratio of 6:1 \citep{Winn2010,Sanchis-Ojeda2011}, which, in combination with the spin-orbit misalignment, produces a strobospheric effect, wherein the transit chord of HAT-P-11b passes over the same portion of the stellar surface every six transits \citep{Beky2014}. This system configuration means that the timing of spot crossings within the transit light curve of HAT-P-11b trace the latitudes at which spots are present on the stellar surface, constrained to active latitudes at $\sim\pm16\degree$ from the equator, similar in nature to those observed on the Sun \citep{Deming2011,Sanchis-Ojeda2011,Morris2017_dynamo}. The repeating nature of HAT-P-11b's transit chord also allows the lifetime of spots to be traced, with evidence for persistent individual spots \citep{Beky2014}. Further ground-based monitoring of the activity levels of HAT-P-11A show that between 2008--2017, the \ion{Ca}{2} H\,\&\,K $S$-index appears to indicate a long-duration activity cycle ($\geq$10\,years), with activity at maximum during the \textit{Kepler} era, decreasing to a minimum around 2016 before rising again in 2017 \citep{Morris2017_chromosphere}.

The ubiquity of stellar spots on HAT-P-11A has made it a benchmark star for the development of stellar modelling tools \citep[e.g.,][]{Oshagh2013,Beky2014spotrod}, and the consideration of both occulted and unocculted spots is a key factor in the interpretation of atmospheric observations of HAT-P-11b \citep[e.g.,][]{Fraine2014,Mansfield2018H11Helium,Chachan2019,Murgas2019,Fairman2024}. However, more recent observations complicate this picture. Analysis of TESS (Transiting Exoplanet Survey Satellite) observations, which span from 2019--2024, show a decrease in rotational modulation both compared to the \textit{Kepler} era, but also across the TESS era, from $\sim$1\% in 2017--2022 down to 0.2\% by 2024 \citep{Niraula2026}. More recent $S$-index observations complement these results, showing a marked decrease to their lowest observed levels in 2024 \citep{Yee2024,Morris2025}. 

To further complicate the system, a second planet, HAT-P-11c, was identified via its radial velocity signature \citep{Yee2018}, and further corroborated and confirmed by \citet{Yee2024} and \citet{An2025}. HAT-P-11c is Jupiter-like in mass ($2.68\pm0.41$\,M$_J$) and period ($9.21\pm0.08$\,yr), but has a significant orbital eccentricity ($0.652\pm0.017$; \citealt{An2025}). Further observations and analysis have found evidence for a large mutual inclination between HAT-P-11b and HAT-P-11c \citep{Xuan2020, An2025}, suggesting that a combination of dynamical processes (including planet-planet scattering, von-Zeipel-Lidov-Kozai cycles, and high-eccentricity migration) created the orbital architecture observed today \citep{Lu2025}. The presence of an outer giant planet and the complex dynamical history of the system likely influenced the formation and evolution of HAT-P-11b, shaping its present-day atmospheric composition \citep{Chatziastros2024}. 

As an early discovered exo-Neptune, HAT-P-11b has been the subject of extensive observation and analysis, including ground and space-based atmospheric characterisation \citep[e.g.,][]{Fraine2014,Chachan2019,Murgas2019}, high-resolution \citep[e.g.,][]{Basilicata2024} and escaping atmosphere studies \citep[e.g.,][]{Allart2018,Mansfield2018H11Helium,Ben-Jaffel2022hp11cos}, theoretical modelling \citep[e.g.,][]{Spiegel2010,Zamyatina2023,Chatziastros2024}, and even radio observations \citep[][]{LecavelierdesEtangs2013}. 

HAT-P-11b's transmission spectrum has previously been observed with the Hubble Space Telescope's (HST) STIS/G430L\,\&\,G750L in 2017 (PI D. Sing \& M. López-Morales, GO-14767), WFC3/G102 in 2016 (PI J. Bean, GO-14793), and WFC3/G141 in 2012 (PI D. Deming, GO-12449), producing continuous wavelength coverage between 0.35--1.7\,$\mu$m,  with photometry from the Spitzer Space Telescope at 3.6 and 4.5\,$\mu$m in 2011 (PI D. Deming, GO-80128). Although these observations span multiple epochs of the host star's activity cycle, efforts have been made to provide a consistent interpretation of HAT-P-11b's atmosphere. Using the WFC3/G141 and \textit{Spitzer} observations, \citet{Fraine2014} found evidence for H$_2$O absorption with a predominantly cloud-free atmosphere to $\sim$1\,mbar. When combining the complete HST observations, however, \citet{Chachan2019} instead found combined evidence for H$_2$O and CH$_4$ and were unable to distinguish between the two species given their overlapping opacities in the NIR, with best-fit models incorporating a high-altitude cloud layer. In both cases, atmospheric models struggled to fit both the HST and \textit{Spitzer} observations, with the \textit{Spitzer} transit depths offset $\sim$100\,ppm lower than the HST data. Observations of the metastable \ion{He}{1} triplet have additionally constrained the mass-loss rate \citep{Allart2018,Mansfield2018H11Helium}, while high-resolution observations have detected the presence of H$_2$O and NH$_3$ with tentative evidence for CO$_2$ and CH$_4$. 
%- detections of h2o \citep{Fraine2014,Cubillos2022}. \citep{Chachan2019} find combined evidence for h2o and ch4 (since features overlap at wfc3 wvls) but cannot distinguish between which is present with their chem eq models
% - evidence for high altitude clouds \citep{Chachan2019,Cubillos2022}
%- at high resolution detect H2O and NH3, potential evidence of CO2 and CH4 \citep{Basilicata2024}

%Among the exo-Neptune population, HAT-P-11b has long been identified as an outlier.  
%Given the mass-metallicity trend observed for the Solar System planets, Neptune-sized exoplanets should be expected to have super-solar metallicities to the order of $\sim$100$\times$solar \citep[e.g.,][]{Fortney2013,Mordasini2016}. While most exo-Neptunes observed prior to the launch of JWST follow this trend, HAT-P-11b appears to be an outlier \citep{WakefordDalba2020}. 
One of the most striking conclusions from early studies of HAT-P-11b's atmosphere is its status as seemingly one of the most significant outliers from the Solar System mass-metallicity trend. Modelling the 0.35--1.7\,$\mu$m HST transmission spectrum under chemical equilibrium, \citet{Chachan2019} found a metallicity of $0.1\times$\,solar with a 3-$\sigma$ upper limit of $86\times$\,solar, in contention with the expectation for a 0.08\,$M_\mathrm{J}$ planet. However, when including the \textit{Spitzer} photometry, \citet{Chachan2019} instead find a metallicity of $\sim$100$\times$\,solar. A similar result was found by \citet{Fraine2014}, who obtained a best-fit metallicity of $\sim$190$\times$\,solar with a 3-$\sigma$ upper limit of $700\times$\,solar when considering the WFC3/G141 and \textit{Spitzer} observations. While this value is more in line with the mass-metallicity trend, the shallow transit depths at 3.6 and 4.5$\mu$m lead to a worse overall model fit with poor constraints on atmospheric parameters. Later reanalyses of the HST transmission spectrum using free retrievals have found both sub-solar \citep{Welbanks2019} and super-solar \citep{Cubillos2022} atmospheric metallicities. 

Of course, as with most exoplanets, HAT-P-11b's metallicity as determined by HST is driven by the abundance of H$_2$O alone. Thus, without IR observations to probe the carbon content of its atmosphere, the understanding of HAT-P-11b's metallicity and C/O ratio is incomplete. Here, we utilise new NIRSpec/G395H transmission observations from 2.8--5.2\,$\mu$m obtained by our JWST program, ``Not Your Normal Neptune: Exploring the Chemical Processes at Play in HAT-P-11b'' (GO-4105, PIs L. Alderson \& C. Fairman), to carry out this task, and uncover whether HAT-P-11b is indeed such an outlier compared to its exo-Neptune peers.
%, - metallicity is complicated and confusing. \citep{Fraine2014} say best fit 100x upper limit 700x from g141 and \textit{Spitzer} using chem eq (although solar with cloud deck is also okay fit), \citep{Chachan2019} say 0.1x solar 86x upper limit with g141+g102+stis but difficulty reconciling low \textit{Spitzer} depths getting worse fit to spectrum when including and less well constrained params with sim100x - both versions of fits have long tails to solar/supersolar values, \citep{Welbanks2019} using free retrievals get subsolar from chachan spectrum but \citep{Cubillos2022} using free retreivals and chachan get 10x (pretty sure neither of these people did tlse modelling), from high res \citep{Basilicata2024} get super solar in chem eq but a lower metallicity under diseq chem (whatever the fuck lower means), \citep{Ben-Jaffel2022hp11cos} get upper limit 2x solar from their COS data (but the fit looks rough as hell and the text skirts around whether this is actually just for the deep atmosphere at 200bar even though they constantly compare to yayaati's paper)

%Any new atmospheric observations of HAT-P-11b hoping to construct a panchromatic transmission spectrum, therefore face a challenge. 

This paper is laid out as follows: Section \ref{section:tess} describes the refinement of HAT-P-11b's orbital parameters using TESS observations. In Section \ref{section:obs}, we detail our observations, and describe our reduction methods in Section \ref{section:data_reduction}. We present the transmission spectrum of HAT-P-11b in Section \ref{section:results}, and interpret the transmission spectrum using retrievals and forward models in Sections \ref{section:retrievals} \&
\ref{section:forward_models}, respectively. Finally, we discuss our interpretations in Section \ref{section:discussion}, and summarise our conclusions in Section \ref{section:conclusions}.

%%%%%%%%%%%%%%%%%%%%%%%%%%%%%%%%%%%%%%%%%%%%%%%%%%%%%%%%%%%
\section{TESS Photometry} 
\label{section:tess}
%%%%%%%%%%%%%%%%%%%%%%%%%%%%%%%%%%%%%%%%%%%%%%%%%%%%%%%%%%%

%\subsection{Revised Orbital Ephemeris} \label{section:ephemeris}

To refine the orbital parameters of HAT-P-11b and ensure a consistent set of values could be employed in our JWST analysis, we fit the wealth of HAT-P-11b transits that have been observed by TESS \citep{Ricker2014}. As of writing, HAT-P-11b is visible in 11 sectors of TESS photometry files, the first being sector 14 (July 18 -- August 14, 2019), and the last being sector 83 (September 5 -- October 1, 2024). We used all 11 available sectors of Presearch Data Conditioning Simple Aperture Photometry (PDC-SAP) light curves \citep{Smith2012, Stumpe2012}, which were processed via the TESS Science Processing Operations Center \citep[SPOC,][]{Jenkins2016} and stored in the Mikulski Archive for Space Telescopes (MAST). All light curves were retrieved from MAST using the \texttt{lightkurve} Python package \citep{Lightkurve2018} and had an exposure time of 120 seconds.

Upon visual inspection, none of the $\sim$60 transits of HAT-P-11b observed with TESS displayed obvious star spot crossings, in contrast with previous \textit{Kepler} observations, where most transits contain at least one or more spot crossings \citep{Deming2011,Sanchis-Ojeda2011, Beky2014, Beky2014spotrod, Morris2017_dynamo}. Although TESS's photometry is less precise than \textit{Kepler}'s, the amplitudes of typical spot crossings in the \textit{Kepler} data can be significant fractions of the transit depth, and as such, if comparable spot crossings had occurred during the TESS era, they should be detectable. \citet{Niraula2026} also report a lack of prominent spot crossings in TESS observations of HAT-P-11b, in addition to a reduction in the stellar variability both since the \textit{Kepler} era, and across the 11 sectors of TESS data, corresponding to an implied spot coverage fraction of only a few percent. As such, we do not include any spot modelling in our TESS transit fits.

% New parameters table
\begin{deluxetable}{lcc}
%\centering
\label{table:tess}
\startdata
\hline
\tablehead{\colhead{}&\colhead{Prior / Fixed Value }&\colhead{Result}}
$P$ (days) & {[}4.8868023, 4.8888023{]}  & 4.8878023$\pm$4$\times10^{-7}$    \\
$T_0$ (BTJD) & {[}1686.7, 1687.7{]}  & 1687.2064$\pm$0.0001     \\
$R_p/R_*$ & {[}0.05383, 0.06183{]}   & $0.0583^{+0.0002}_{-0.0003}$ \\
$b^2$  & {[}1$\times10^{-8}$, 0.22{]}   & $0.03^{+0.02}_{-0.03}$   \\
$\zeta$ & {[}20.57, 22.57{]} & 21.62$\pm$0.02   \\
$a/R_*$  & --  & $17.4^{+0.3}_{-0.2}$\tablenotemark{$\dagger$}     \\
$i (\degree)$ & --  & 89.4$\pm$0.3\tablenotemark{$\dagger$}      \\
$u_1$  & 0.507 & --   \\ %2675248927918   & --   \\
$u_2$  & 0.129 & --   \\ %0376950072994   
$\sigma$  & {[}0, 1{]}  & 2.943$\times10^{-4}\pm$9.3$\times10^{-6}$     \\
$\rho$    & {[}0, 100{]}   & 0.47$\pm$0.02    
\tablecaption{Prior boundary conditions and resulting parameters from TESS.}
\enddata
\tablenotetext{\dagger}{Calculated from the posteriors of b$^2$ and $\zeta$}
\end{deluxetable}

Using \texttt{emcee} \citep{Foreman-Mackey2013} and \texttt{celerite} \citep{Foreman-Mackey2018}, we use a joint Markov-Chain Monte Carlo (MCMC) and Gaussian Process (GP) sampling algorithm to fit a \texttt{batman} transit model  \citep{Kreidberg2015} to all 11 sectors of TESS data simultaneously.% to derive HAT-P-11b’s orbital and planetary parameters. 
Because HAT-P-11b has a non-negligible eccentricity, solving for inclination and $a/R_*$ can introduce degeneracy in the fit. We instead fit for the parameterisation of \cite{Pal2010}, which uses the square of the impact parameter, $b^2$, and $\zeta$, which is related to $a/R_*$ and the transit duration (as defined by Equations 1--3 of \citealt{Pal2010}). We therefore fit for: transit midpoint ($T_0$) in Barycentric TESS Julian Date (BTJD), period ($P$) in days, planetary radius divided by the stellar radius ($R_p/R_*$), and $b^{2}$ and $\zeta$. The model includes a GP with a Matern-3/2 kernel to fit and remove stellar variability, and residuals are consistent with a normal distribution. Prior distributions were uniform. The MCMC used 20 walkers, which ran for a total of 50,000 steps each, with the first 2,885 steps of each walker removed as burn-in.

Quadratic limb darkening parameters were fixed, derived from the package \texttt{ExoTiC-LD} \citep{Grant2024} via the Phoenix stellar model \citep{Husser2013} closest to the stellar parameters as reported in Table~\ref{table:system}. The priors and results of the MCMC model can be found in Table \ref{table:tess}. Listed uncertainties encompass 68$\%$ of the parameter distributions.

%%%%%%%%%%%%%%%%%%%%%%%%%%%%%%%%%%%%%%%%%%%%%%%%%%%%%%%%%%%
\section{JWST NIRSpec Observations} 
\label{section:obs}
%%%%%%%%%%%%%%%%%%%%%%%%%%%%%%%%%%%%%%%%%%%%%%%%%%%%%%%%%%%

We observed two transits of HAT-P-11b with JWST NIRSpec \citep{Birkmann2022NIRSpec} using the high-resolution (R$\sim$2700) G395H mode, commencing on July 13 2024 at 19:27 UTC and July 18 2024 at 16:45 UTC (GO-4105, PIs L. Alderson \& C. Fairman). We note that the two transits are one orbital period apart; however, due to the polar orbit of HAT-P-11b and the rotation rate of HAT-P-11A, the transit chords for each visit will have spanned different sections of the stellar surface separated by $\sim60\degree$.
The NIRSpec/G395H mode results in spectroscopy from 2.87--5.14\,$\mu$m, split across the NRS1 and NRS2 detectors (with a gap between 3.72--3.82\,$\mu$m). For both observations, we used the NIRSpec Bright Object Time Series (BOTS) mode with the SUB2048 subarray, F290LP filter, S1600A1 slit, and NRSRAPID readout pattern. Both observations lasted 5.26 hours and consisted of 5218 integrations with 3 groups per integration, for an effective integration time of 2.706\,s. %Each observation consisted of sufficient time to cover the 2.36-hour transit as well as pre- and post-transit baseline. 

%%%%%%%%%%%%%%%%%%%%%%%%%%%%%%%%%%%%%%%%%%%%%%%%%%%%%%%%%%%
\section{Data Reduction} 
\label{section:data_reduction}
%%%%%%%%%%%%%%%%%%%%%%%%%%%%%%%%%%%%%%%%%%%%%%%%%%%%%%%%%%%

Following other NIRSpec/G395H transmission spectra analyses \citep[e.g.,][]{Alderson2023, May2023, Wallack2024, Gressier2025, Triantafillides2026}, we reduced the data using multiple independent pipelines to assess the robustness of our resulting conclusions. The details of our \jedi \citep{Alderson2022}, \exotedrf \citep{radica_exotedrf_2024}, and \eureka \citep{Bell2022} reductions are described below (Sections \ref{section:jedi}, \ref{section:exotedrf} \& \ref{section:eureka}).

\subsection{\texttt{ExoTiC-JEDI} Reduction} \label{section:jedi}

\begin{table*}[ht!]
\centering
\caption{Best fit values for the four individual white light curve fits for \jedi, \exotedrf, and \eureka, as shown in Figure \ref{figure:wlc}.}
\label{table:fit_table}
\begin{tabular}{ccc|c|c|c|c}
\hline
\multicolumn{3}{c|}{}  & T$_{0}$ (MJD) & $a/R_*$ & $i$ ($\degree$) & R$_p$/R$_*$ \\ \hline
%\multicolumn{3}{c|}{\citet{Luque2021}}           & 58571.4167$\pm$1e-3  &  27.87$^{+0.97}_{-1.02}$  &  89.65$^{+0.22}_{-0.37}$ & 0.0316$^{+0.0008}_{-0.0011}$  \\ \hline
%\multicolumn{3}{c|}{\citet{Fridlund2024}}           & 59288.8713$^{+1.0e-3}_{-1.1e-3}$  &  --   &  89.41$^{+0.39}_{-0.36}$ & --   \\ \hline
%%%%%%%%%%%%%%%%
\multicolumn{1}{c|}{\multirow{4}{*}{\jedi}}   & \multicolumn{1}{c|}{\multirow{2}{*}{Visit 1}} & NRS1 & 60504.968896$\pm$2e${-5}$  & --   & 89.527$\pm$0.008 & 0.058058$\pm$5e-5  \\
\multicolumn{1}{c|}{}                                        & \multicolumn{1}{c|}{}                         & NRS2 & 60504.968856$\pm$3e${-5}$   & --   & 89.527$\pm$0.008 & 0.058358$\pm$7e-5  \\
\multicolumn{1}{c|}{}                                        & \multicolumn{1}{c|}{\multirow{2}{*}{Visit 2}} & NRS1 & 60509.856653$\pm$2e${-5}$ & --   & 89.533$\pm$0.009 & 0.058206$\pm$5e-5  \\
\multicolumn{1}{c|}{}                                        & \multicolumn{1}{c|}{}                         & NRS2 & 60509.856674$\pm$2e${-5}$   & --   & 89.548$\pm$0.012 & 0.058221$\pm$7e-5  \\ \hline
%%%%%%%%%%%%%%%%
%%%%%%%%%%%%%%%%
\multicolumn{1}{c|}{\multirow{4}{*}{\exotedrf}}   & \multicolumn{1}{c|}{\multirow{2}{*}{Visit 1}} & NRS1 & 60504.968833$\pm$2e-5  & \multirow{2}{*}{17.09$^{+0.10}_{-0.09}$}   & \multirow{2}{*}{90.856$^{+0.069}_{-0.077}$} & 0.058831$\pm$7e-05  \\
\multicolumn{1}{c|}{}                                        & \multicolumn{1}{c|}{}                         & NRS2 & 60504.968786$\pm$2e-5   &    &  & 0.058817$\pm$8e-05  \\
\multicolumn{1}{c|}{}                                        & \multicolumn{1}{c|}{\multirow{2}{*}{Visit 2}} & NRS1 & 60509.856655$\pm$2e-5 & \multirow{2}{*}{17.36$\pm$0.11}   & \multirow{2}{*}{89.410$^{+0.132}_{-0.103}$} & 0.058565$^{+6e-05}_{-7e-05}$  \\
\multicolumn{1}{c|}{}                                        & \multicolumn{1}{c|}{}                         & NRS2 & 60509.856599$\pm$2e-5   &   &  & 0.058228$\pm$8e-05  \\ \hline
%%%%%%%%%%%%%%%%
\multicolumn{1}{c|}{\multirow{4}{*}{\eureka}}   & \multicolumn{1}{c|}{\multirow{2}{*}{Visit 1}} & NRS1 & 60504.968828$\pm$2e-5  & --   & 89.498$^{+0.009}_{-0.008}$ & 0.058462$\pm$6e-05  \\
\multicolumn{1}{c|}{}                                        & \multicolumn{1}{c|}{}                         & NRS2 & 60504.968897$\pm$3e-5  & --   & 89.526$^{+0.012}_{-0.011}$ & 0.058236$\pm$7e-05  \\
\multicolumn{1}{c|}{}                                        & \multicolumn{1}{c|}{\multirow{2}{*}{Visit 2}} & NRS1 & 60509.856615$\pm$2e-5 & --   & 89.474$\pm$0.008 & 0.058569$\pm$5e-05  \\
\multicolumn{1}{c|}{}                                        & \multicolumn{1}{c|}{}                         & NRS2 & 60509.856687$\pm$2e-5   & --   & 89.492$^{+0.011}_{-0.010}$ & 0.058487$\pm$7e-05  \\ \hline                    
\end{tabular}
\end{table*}

The Exoplanet Timeseries Characterisation - JWST Extraction and Diagnostic Investigator (\jedi) software \citep{Alderson2022JEDI} performs end-to-end analyses of JWST time-series data from initial \texttt{uncal} files through to fitted light curves and transmission spectra. Throughout our analysis, we treat each visit and each of the NRS1 and NRS2 detectors separately. We test a range of values for all necessary parameters at each reduction stage to find those that produce the smallest out-of-transit scatter in the resulting white light curves.  

Our \jedi reduction follows the same standard set-up as described in \citet{Alderson2024, Alderson2025}, with stages 1 and 2 of \jedi acting as a wrapper to the \jwst pipeline (v1.17.1, context map 1322; \citealt{Bushouse2022}). In stage 1, for both visits and detectors, we carry out the standard superbias, saturation, dark current, and linearity corrections, and perform a jump correction with a detection threshold of 15-$\sigma$. We note that, unlike previous \jedi analyses, we do not use the custom superbias correction available within \jedi, as we found that updated bias files now provide better corrections than have been previously available, and as such, the custom correction did not provide any improvement \citep[see][for details on the NIRSpec superbias for exoplanet TSO data]{Alderson2023}. We utilise \jedi's custom 1/$f$ noise correction, masking the spectral trace 15-$\sigma$ from the dispersion axis, and perform ramp fitting to produce our \texttt{rateints} files. We then use \jwst stage 2 to produce the 2D wavelength map needed to produce the wavelength solution for this data. 

At stage 3, we identify pixels with data quality flags of ``do not use'', ``saturated'', ``dead'', ``hot'', ``low quantum efficiency'', and/or ``no gain value'', and replace them with the median of the four neighbouring pixels in the row (i.e., two pixels to either side of the pixel). To correct for any further bad pixels, we identify pixels that were 20-$\sigma$ outliers temporally and replace them with the median of the nearest ten pixels in the row of the specific integration, and 6-$\sigma$ outliers spatially within a 101 pixel window with the nearest four pixels in the row. A column-by-column destriping is additionally performed to remove any remaining 1/$f$ noise. For both visits and both detectors, the reduction favoured an extraction aperture of 5$\times$ the FWHM of the spectral trace, equivalent to $\sim$7 pixels from edge to edge of the aperture. Following previous \jedi reductions, we carry out intrapixel extraction \citep[e.g.,][]{Alderson2024, Wallack2024, Alderson2025}. Along with extracting the 1D stellar spectra, we obtain $x$- and $y$-positional shifts from the 1D stellar spectra to be used in the systematic model for the light curve fitting.

We produce white light curves across the full wavelength range of the NIRSpec/G395H for both visits, using wavelengths of 2.814-3.717\,$\mu$m for NRS1 and 3.824-5.111\,$\mu$m for NRS2, and spectroscopic light curves in bins 30 and 60 pixels wide ($\sim$0.02\,$\mu$m, R$\sim$200 and $\sim$0.04\,$\mu$m, R$\sim$100, respectively). Prior to fitting, we clip any outliers from the light curves greater than 4-$\sigma$ using \texttt{scipy.signal.medfilt}. For all light curves across both visits, we use nested sampling with \texttt{dynesty} \citep{Speagle2020} at 1000 live points to fit for a \texttt{batman} \citep{Kreidberg2015} transit model simultaneously with a systematic model. Our systematic model, $S(\lambda)$, took the form

$$ S(\lambda) = s_0 + (s_1 \times x_{s}|y_{s}|) + (s_2 \times t) + (s_3 \times t^2) \mathrm{,}$$

\noindent where $x_s$ is the $x$-positional shift of the spectral trace, $|y_s|$ is the absolute magnitude of the $y$-positional shift of the spectral trace, $t$ is the time and $s_0, s_1, s_2$ are coefficient terms. We found that the quadratic term was necessary to fit the slight curvature in the white light curves. Stellar limb darkening is held fixed to values calculated with \texttt{ExoTiC-LD} \citep{Grant2024} using the parameterised quadratic law \citep{Kipping2013}, with a Phoenix stellar model \citep{Husser2013} matching the stellar parameters as reported in Table \ref{table:system}. 

\begin{figure*}
\begin{centering}
\includegraphics[trim={0 0 2.56cm 0},clip,width=0.8\textwidth]{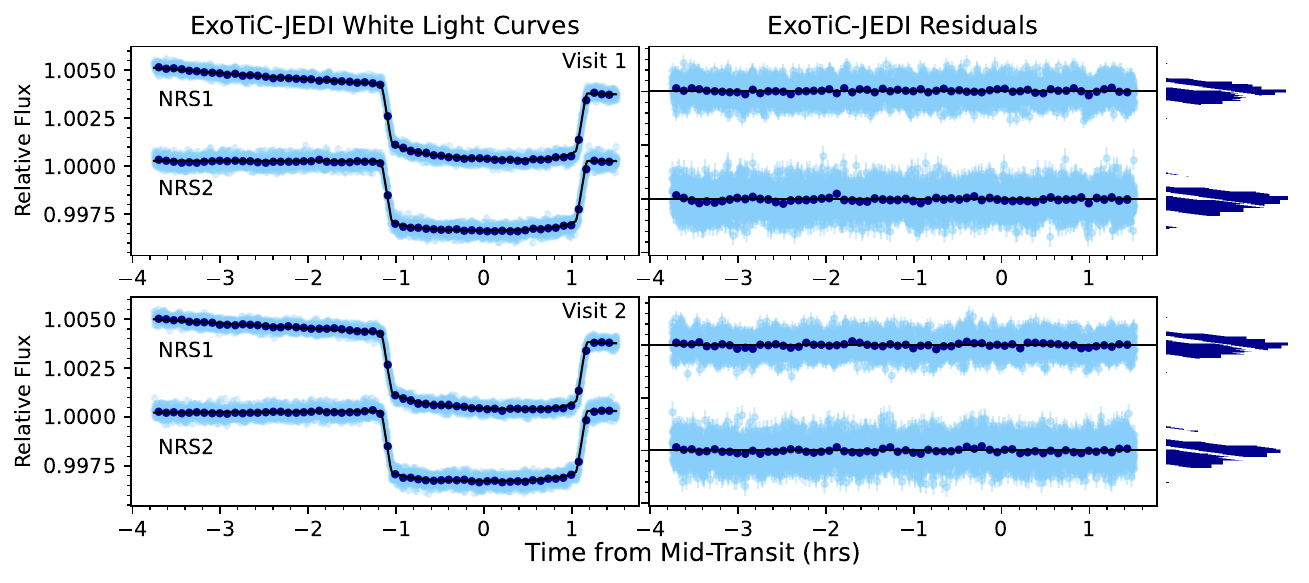}
\includegraphics[trim={0 0 2.56cm 0},clip,width=0.8\textwidth]{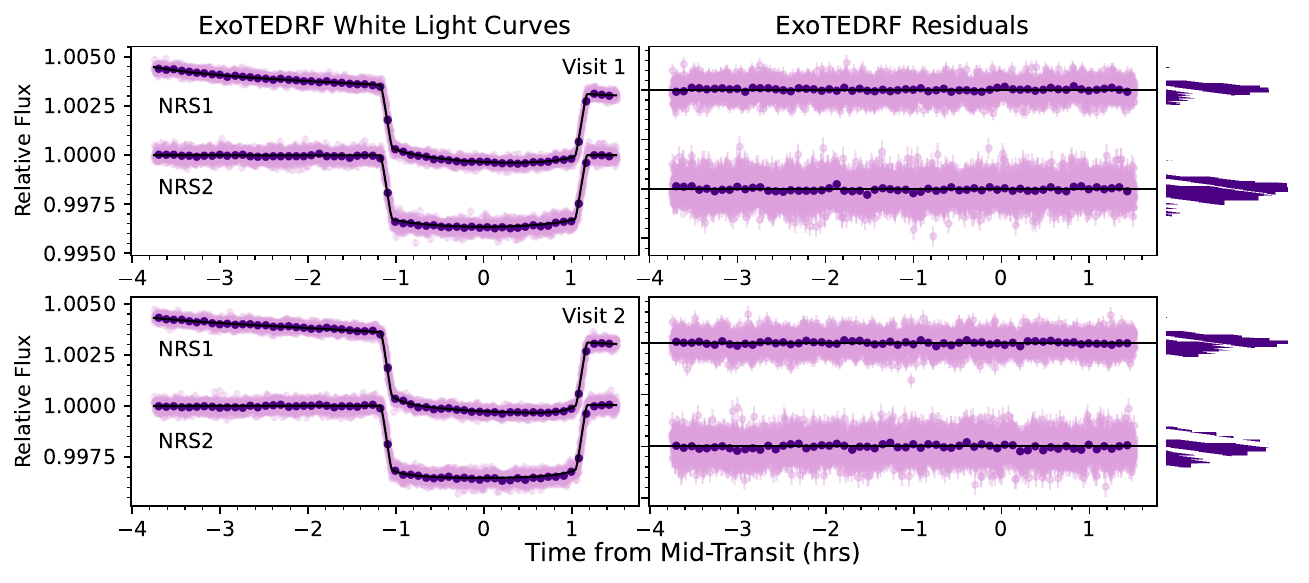}
\includegraphics[trim={0 0 2.56cm 0},clip,width=0.8\textwidth]{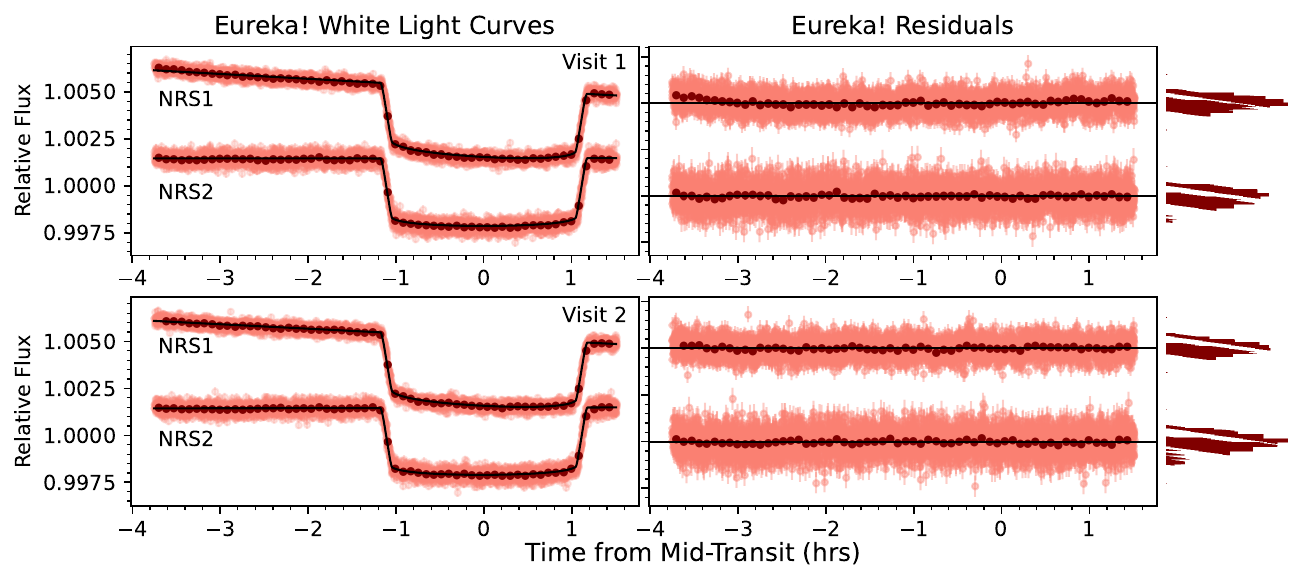}
\caption{The \jedi (blue), \exotedrf (purple), and \eureka (red) white light curves for each detector and visit, with best-fit models and the associated residuals. The alternate colours demonstrate binned light curves and residuals, which are plotted for reference. }%Histograms of the residuals are shown in the rightmost column.} 
\label{figure:wlc}   
\end{centering}
\end{figure*}

For the white light curves, we fit for the system inclination, $i$, the center of transit time, $T_0$, and the ratio of the planet to stellar radii, $R_p/R_*$, using the system parameters resulting from the TESS light curve fits presented in Table \ref{table:tess} as our initial values, with wide uniform priors. The period, $P$, and the ratio of the semi-major axis to the stellar radius, $a/R_*$, were fixed to the values obtained from the TESS fit, with the eccentricity, $e$, and argument of periastron, $\omega$, fixed to the values presented in \citet{Yee2018}, which are consistent with the parameterisation used for the TESS fit. We additionally fit for an error inflation term.%, and do not trim any integrations from the start or the end of light curves. 
The fitted white light curves and residuals are shown in Figure \ref{figure:wlc}, and the resulting parameters are listed in Table \ref{table:fit_table}. For the spectroscopic light curves, we fit for $R_p/R_*$, holding $T_0$ and $i$ fixed to their respective white light curve fit values (Table \ref{table:fit_table}). The resulting transmission spectra for both visits are shown in Figure \ref{figure:tspec}.

%if we use tess values as priors then we find inclination is actually 89.53 not 89.4, although this is within the uncertainties found from tess, and find a discrepancy between visits in a/r*. if we fix a/r* and inc to values from tess then fitter struggles to converge. if we hold inc fixed to tess value and fit for a/r* fitter still struggles to converge. fixing a/r* we again find inc = 89.53 with good agreement between visits. better agreement in system params when fixing a/r* than inclination, median difference in trans spec between the two however is 1ppm

% rp	0.05846183897426250	-5.62004270272601E-05	+5.65201766541262E-05	
% t0	60509.856630745300	-1.95942920981906E-05	+1.94590102182701E-05	
% inc	89.49763306288930	-0.00823022430144249	+0.008512921417178630	
% rp	0.05823593648084330	-7.12224362777805E-05	+7.24054459945514E-05
% t0	60509.85669934940	-2.54486512858421E-05	+2.50117809628136E-05
% inc	89.52580837866880	-0.011334238057756400	+0.012190191502199400

% rp	0.05856917639222310	-5.43883291659886E-05	+5.28706123713099E-05
% t0	60509.85661548210	-1.75951718119904E-05	+1.80084243766032E-05
% inc	89.47354984236020	-0.008071084924907270	+0.0076066296026482400
% rp	0.05848656789997210	-7.47967578051748E-05	+7.10790411890677E-05
% t0	60509.856687029900	-2.39840155700222E-05	+2.46701529249549E-05
% inc	89.49152508568140	-0.010168260269281900	+0.011245562386136500

\subsection{\texttt{exoTEDRF} Reduction} \label{section:exotedrf}

To cross-check the \texttt{ExoTiC-JEDI} results, we also process the HAT-P-11b data with the \texttt{exoTEDRF} pipeline \citep{radica_exotedrf_2024, Radica2023, Feinstein2023}, closely following the methodology laid out for NIRSpec/G395H observations in recent works \citep[e.g.,][]{ahrer_escaping_2025, radica_sueprsolar_2026}. Briefly, we remove a bias frame constructed using the median of the first groups for each visit. 1/$f$ noise and background emission is subtracted using a median of each detector column, masking all rows within 10 pixels of the trace. Cosmic rays are flagged using a time-domain outlier clipping algorithm \citep[e.g.,][]{radica_muted_2024}, with an outlier threshold of 7-$\sigma$ relative to the surrounding five frames.

After ramp fitting, we do a second 1/$f$ noise and background sweep, as well as flag and interpolate pixels that deviate by more than 7-$\sigma$ from the surrounding pixels both spatially and temporally. For spatial flagging, a 3$\times$3 box is used as the comparison window, and the neighbouring five frames for temporal flagging. We apply the principal component analysis (PCA) algorithm from \citet{radica_sueprsolar_2026}, but do not identify any clear data-driven signals requiring removal from the data. Finally, we trace the NRS1 and NRS2 spectra from each visit with the \texttt{edgetrigger} algorithm \citep{radica_applesoss_2022} before applying an aperture extraction with a width of 7 pixels.

We construct white light curves separately for each visit and each detector and use the flexible \texttt{exoUPRF} algorithm \citep{radica_exouprf_2024} to fit them. The astrophysical transit model uses \texttt{batman} as a backend \citep{Kreidberg2015}. We hold the period, eccentricity, and argument of periastron fixed to the same values as for \texttt{ExoTiC-JEDI}, and put wide priors on the inclination, scaled semi-major axis, scaled planet radius, and transit zero point. We also fit separately for the mid-transit times from NRS1 and NRS2 for each visit following recent findings of transit time offsets between the two NIRSpec detectors \citep[e.g.,][]{Wallack2024}. We indeed find an offset of $\sim$5\,s between the NRS1 and NRS2 mid-transit times for each visit.

We include a systematics model consisting of a slope to each detector and each visit, as well as an exponential decay to fit the ramp at the beginning of each NRS1 light curve. Limb-darkening is fit using the power2 law \citep{claret_power-2_2022, hestroffer_centre_1997} using wide, uninformative priors. Finally, we include a scatter term added in quadrature to the extracted flux errors.

For the spectroscopic light curves, we first bin the native resolution data down to match the 30- and 60-pixel-wide bins defined for the \texttt{ExoTiC-JEDI} spectrum. In addition to the parameters held fixed for the white light curve fits, we also fix to the best-fitting white light values the mid-transit time, a/R$_*$, and inclination for the transit model, as well as the ramp exponential decay timescale for the systematics model. We again use the power2 law for limb darkening, but use a Gaussian prior with a width of 0.1 centered on the predicted values from \texttt{ExoTiC-LD} \citep{Grant2024} using the 3D \texttt{stagger} grid \citep{Magic2015s} at each wavelength bin using the parameters listed in Table \ref{table:system}. We sample the parameter space for all fits using the \texttt{dynesty} nested sampler \citep{Speagle2020} with 1000 live points. The best-fit white light curve parameters can be found in Table \ref{table:fit_table}, while the fitted white light curves are shown in Figure~\ref{figure:wlc}. The resulting transmission spectra from each visit is shown in Figure \ref{figure:tspec}.

\subsection{\texttt{Eureka!} Reduction} \label{section:eureka}

We perform a third independent reduction using the \texttt{Eureka!} pipeline \citep[version 1.4.dev75+g764a234e3,][]{Bell2022}, following similar reduction parameters to other NIRSpec/G395H observations \citep[e.g.,][]{Ahrer2025Kelt7b,Ahrer2025_w94,Meech2025}. To summarise, we use Stages 1 \& 2 of \texttt{Eureka!} as a wrapper to run the first two stages of the \texttt{jwst} pipeline \citep[v1.20.2, context map 1464;][]{Bushouse2022}. We use the default settings, with the exception of a column-by-column background subtraction at the group stage to remove 1/f noise and, similar to the \texttt{ExoTiC-JEDI} reduction, we increase the detection threshold of the jump correction step, here to 10-$\sigma$. As it is common since it is not needed in relative flux measurements, we do not run the flux calibrations step (\texttt{photom\_step}). 

At Stage\,3 we mask pixels with entries in the data quality flag arrays (equivalent to flagged as ``do not use''). We perform further outlier masking by rejecting pixels $>$7-$\sigma$ along the time axis. We further use 7-$\sigma$ as the threshold for identifying outliers during another column-by-column background subtraction, which can be described as a constant-value fit to the background ($>$8 pixels from the center of the trace) and extrapolated to the spectral trace. We perform optimal extraction \citep{Horne1986} and use the median frame to construct the normalised spatial profile for this method; we use a 7-$\sigma$ outlier rejection threshold when flagging outliers in the median frame. We use $9$\,pixels for our aperture during optimal extraction. 

Similar to the other two reductions, we generate white light curves for the two detectors of NIRSpec/G395H for both visits, using wavelengths of 2.675-3.718\,$\mu$m for NRS1 and 3.824-5.175\,$\mu$m for NRS2. The spectroscopic light curves were binned to the same two grids as \texttt{ExoTiC-JEDI} and \texttt{exoTEDRF}, in bins with widths of 30 and 60 pixels. We mask outliers, identified using a 5-$\sigma$ clipping threshold from the rolling median (calculated using a 25-pixel box-car filter). For each bin, we calculate theoretical limb-darkening values with \texttt{ExoTiC-LD} \citep{Grant2024}, using the 4-parameter law together with the 3D stellar model grid \texttt{stagger} \citep{Magic2015s} and the stellar parameters listed in Table \ref{table:system}. 

For both visits, we first fit the white light curves for NRS1 and NRS2 separately to identify the system parameters, inclination using a uniform prior $\mathcal{U}(89.0, 89.8)$, mid-transit time using a Gaussian prior $\mathcal{N}(60509.8571023, 0.01)$, and transit depth using uniform prior of $\mathcal{U}(0.0483, 0.0683)$.
Similar to \texttt{ExoTiC-JEDI}, we fix the period and the scaled stellar radius, $a/R_*$, to the values obtained from the TESS combined transit light curve fit (Table\,\ref{table:tess}), and the eccentricity and argument of periastron to the values derived by \citet{Yee2018}. The limb-darkening parameters were held fixed to the generated values as described above. We additionally fit for two parameters describing a linear systematic trend ($c0$ using $\mathcal{U}(0.95, 1.05)$, $c1$ using $\mathcal{N} (0, 0.01)$) and a multiplier to the noise ($\epsilon_\mathrm{infl}$). 

\begin{figure*}[ht!]
\begin{centering}
\includegraphics[width=0.975\textwidth]{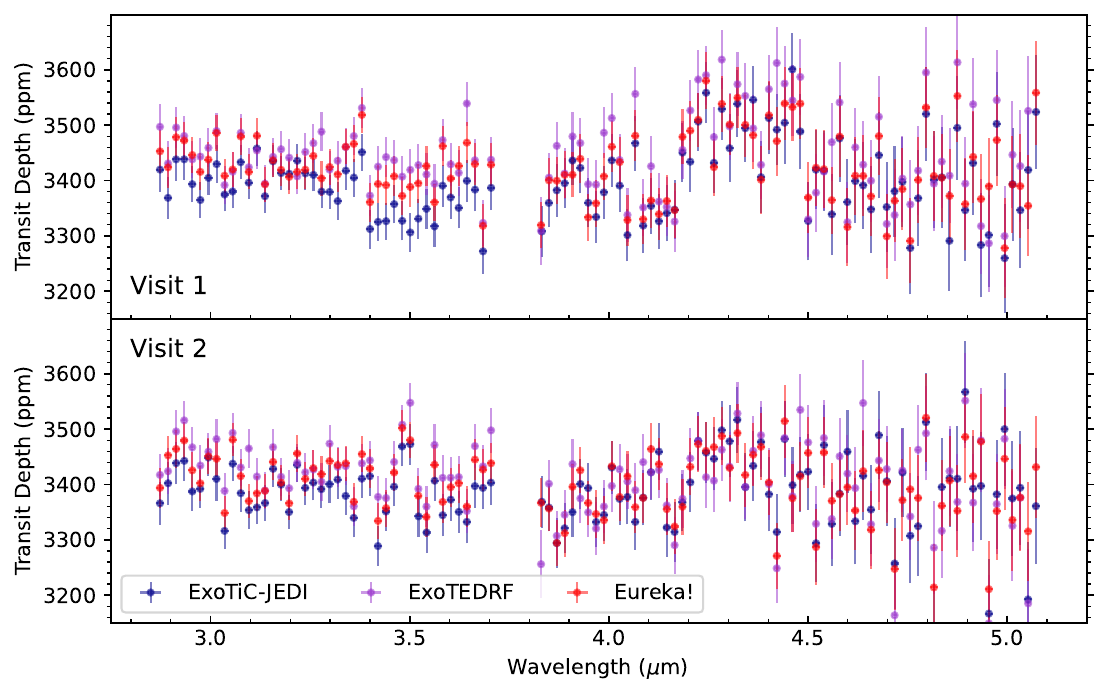}
\caption{Transmission spectra produced by the \jedi (blue), \exotedrf (purple), and \eureka (red) reductions for Visit 1 (top) and Visit 2 (bottom) in bins 30 pixels wide. The pipelines have median differences of 25\,ppm (between \jedi and \eureka), 22\,ppm (between \exotedrf and \eureka) and 46\,ppm (between \exotedrf and \jedi) for Visit 1, and 20\,ppm, 13\,ppm and 24\,ppm (respectively) for Visit 2, compared to a median transit depth uncertainty of $\sim$50\,ppm for both visits across all pipelines.
} 
\label{figure:tspec}   
\end{centering}
\end{figure*}

The white light curves together with their models and residuals are shown in Figure \ref{figure:wlc} along with \texttt{ExoTiC-JEDI} and \texttt{exoTEDRF}. The fitted system parameters ($i$, $T_0$, and R$_p$/R$_*$) and their uncertainties for the white light curve fits of both visits for NRS1 and NRS2 are listed in Table \ref{table:fit_table}. With the exception of R$_p$/R$_*$, these values were then fixed for fitting the individual spectroscopic light curves. For each light curve, we utilise the nested sampling algorithm \texttt{dynesty} \citep{Speagle2020} at 300 live points to fit the \texttt{batman} \citep{Kreidberg2015} transit model together with a linear systematic model.
The resulting transmission spectra for both visits are shown and compared with \texttt{ExoTiC-JEDI} and \texttt{exoTEDRF} in Figure \ref{figure:tspec}.

%%%%%%%%%%%%%%%%%%%%%%%%%%%%%%%%%%%%%%%%%%%%%%%%%%%%%%%%%%%

\section{Transmission Spectrum} 
\label{section:results}

\begin{figure}
\begin{centering}
\includegraphics[width=0.48\textwidth]{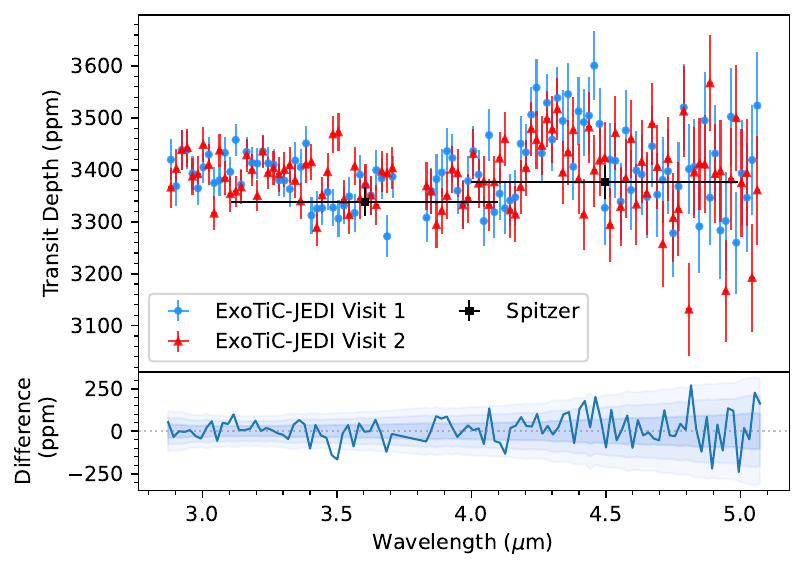}
\caption{Top: \jedi transmission spectra compared between Visit 1 (blue circles) and Visit 2 (red triangles). The \textit{\textit{Spitzer}} transit depths from \citet{Chachan2019} are plotted in black without offsets for reference. Bottom: Residuals between \jedi Visit 1 \& 2. The 1-, 2-, and 3-$\sigma$ median transit depth uncertainty is shown by the shaded regions.
} 
\label{figure:tspec_visit}   
\end{centering}
\end{figure}

Our NIRSpec/G395H transmission spectra of HAT-P-11b are shown in Figure \ref{figure:tspec}. All three of the \jedi, \exotedrf, and \eureka reductions show very similar morphologies, with a gentle rise towards blue wavelengths across NRS1 and a feature around 4.4\,$\mu$m, though the feature appears by eye to be larger in Visit 1 than Visit 2 in Figure \ref{figure:tspec}, the visits overplotted in Figure \ref{figure:tspec_visit} show that they are broadly consistent within error bars. For the 30-pixel bins, the pipelines have median differences of 25\,ppm (between \jedi and \eureka), 22\,ppm (between \exotedrf and \eureka) and 46\,ppm (between \exotedrf and \jedi) for Visit 1, and 20\,ppm, 13\,ppm and 24\,ppm (respectively) for Visit 2, compared to a median transit depth uncertainty of $\sim$50\,ppm for both visits across all pipelines. 
%\textcolor{red}{As shown in Figure \ref{figure:tspec_visit}, we see a very slight difference in the amplitude and shape of the feature at 4.4\,$\mu$m, which we discuss in our modelling in Sections \ref{section:retrievals} and \ref{section:forward_models}. Although this feature appears to be different between the two visits by eye, all three of our reductions find transit depths consistent to within 3=$\sigma$ between the two visits, as shown in Figure \ref{figure:tspec_reductions_comp}.}
Our JWST spectra agree well with the transit depths obtained by \textit{\textit{Spitzer}} \citep{Chachan2019}, as shown in Figure \ref{figure:tspec_visit}. Given the consistency in the different transmission spectra between the reductions compared to the spectral precision, we take the \jedi reduction forward for our atmospheric modelling and interpretation (see Sections \ref{section:retrievals} \& \ref{section:forward_models}), assessing both the individual visits and their weighted average.

Consistent with our TESS analysis as described in Section \ref{section:tess}, we do not see any evidence of star spot crossings in either visit (see Figure \ref{figure:wlc}), despite the history of spot crossings in most (but not all) transits observed by \textit{Kepler} and HST \citep[see e.g.,][]{Morris2017_dynamo,Mansfield2018H11Helium}. Recent analysis of HAT-P-11A has shown a decrease in the rotational modulation amplitude and $S$-index, indicating a decline in stellar activity towards a minimum in 2024, coincident with our JWST observations \citep{Morris2025,Niraula2026}. Based on these factors, the fraction of the stellar surface covered by star spots during our observations is expected to be of the order a few percent, significantly lower than inferred from stellar spectra measured with HST during the peak of activity in the \textit{\textit{Kepler}} era ($\sim$30\%, \citealt{Niraula2026}). It is therefore not surprising that we do not see any spot crossings. Nevertheless, we consider the possibility of stellar contamination in our atmospheric modelling, since a lack of spot crossings does not inherently imply a lack of unocculted spots. %This also allows us to combine our new JWST data with the previously published HST results from \citet{Chachan2019} and evaluate the impact of stellar activity across the whole planet's spectrum. 
% we shall have to do **something** about the increased activity during the \textit{Kepler} era 

%%%%%%%%%%%%%%%%%%%%%%%%%%%%%%%%%%%%%%%%%%%%%%%%%%%%%%%%%%%
\section{Retrievals} 
\label{section:retrievals}

We conduct free chemistry retrievals on the \jedi %30-pixel and 60-pixel resolution 
NIRSpec G395H spectra for both individual visits and the weighted average spectrum using \poseidon \citep{MacDonald2017,MacDonald2023}. We first focus on the inferences from our JWST NIRSpec observations alone, before turning to combined inferences from JWST and HST.

To compare retrieval models, we make use of the reduced $\chi^2$ as a measure of goodness of fit of the median retrieved spectrum. 
For model comparison, we adopt both the Bayesian evidence, ln($\mathcal{Z}$), and the BPICS, which is suggested in \citet{Thorngren2026} as a suitable metric for atmospheric retrievals as it utilises the posterior mean of the likelihood, and thus, does not rely on a point estimate.
The BPICS is defined as

\begin{equation*}
     \mathrm{BPICS} = -2 E_\theta[\ln(p(y/\theta)] + 2P_D 
\end{equation*}

where E$_\theta$ is the posterior mean of the likelihood and $P_D$ is the effective number of parameters. For this term, we set $P_D = k$ as described in \citep{Thorngren2026} %and justified in \citep{ando, 
such that the penalty term is equivalent to that of the AIC.  

\subsection{JWST Only}
\label{section:jwst_only}

\subsubsection{JWST Only Retrieval set-up}
\label{section:jwst_only_retrieval_config}

We initiate an atmosphere model with 100 pressure levels from 100--10$^{-9}$ bar, uniformly spaced in log pressure. The background gas is assumed to be H$_2$- and He-dominated, with a fixed He/H$_2$ volume mixing ratio of 0.17. We include opacities from the following chemical species: H$_2$O \citep{Polyansky2018}, CO \citep{Li2015}, CO$_2$ \cite{Yurchenko2020}, CH$_4$ \citep{Yurchenko2024}, NH$_3$ \citep{Coles2019}, HCN \citep{Barber2014}, H$_2$S \citep{Azzam2016}, CS$_2$ \citep{Gordon2022}, and SO$_2$ \cite{Underwood2016}. Given our chemical inventory, opacity from collision-induced absorption is included for the following species pairs: H$_2$-H$_2$, H$_2$-He, H$_2$-CH$_4$, CO$_2$-H$_2$, CO$_2$-CO$_2$, CO$_2$-CH$_4$ \citep{Karman2019}.
% The stellar and planetary parameters used to define the model atmosphere are given in Table \ref{tab:retrieval_priors}.
We allow the planetary reference radius to vary with a uniform prior, whilst the planetary surface gravity, log($g$), is sampled using a Gaussian prior with a mean and standard deviation equivalent to the calculated log($g$) from the literature planetary mass and radius values. A breakdown of the parameters and priors used within the retrieval analysis is presented in Table \ref{tab:retrieval_priors}.

\begin{deluxetable}{lc}
    
%\tablewidth{0pt}
\tablecaption{Fixed stellar and planetary parameters, alongside prior ranges of free parameters used in the \poseidon{} free chemistry retrievals. $\mathcal{U}$ indicates a uniform prior range and $\mathcal{N}$ indicates a Gaussian prior, where we specify the mean and standard deviation. }
\label{tab:retrieval_priors}
\tablehead{\colhead{}&\colhead{\poseidon}}
\startdata
            \hline 
            \textbf{Fixed Parameters} \\
            \hline
            $R_\mathrm{*}$($R_\odot$) & 0.76  \citep{Basilicata2024}\\
            T$_\mathrm{*}$ (K) & 4780 \citep{Yee2018} \\
            $\log{g_\mathrm{*}}$ (cgs) & 4.66 \citep{Southworth2010} \\
            $[\mathrm{Fe/H}]_\mathrm{*}$ & 0.31 \citep{Yee2018} \\
            $M_\mathrm{P}$($M_\mathrm{J}$) & 0.0787 \citep{Basilicata2024} \\
            $R_\mathrm{P}$($R_\mathrm{J}$) & 0.447 \citep{Basilicata2024} \\
            \hline
            \hline
            \textbf{Priors} \\
            \hline
            $R_{\mathrm{P_{ref}}}$ ($R_\mathrm{P}$) & $\mathcal{U}$(0.85, 1.15)\\
            $\log{g}$ (cgs) & $\mathcal{N}$(2.99, 0.87)$^a$  \\
            $\delta_\mathrm{rel, i}$ (ppm) & $\mathcal{U}$(-1000, 1000) \\
            \hline
            \textbf{\textit{Isothermal P-T profile}} \\
            $T$ (K) & $\mathcal{U}$(300, 2000)\\
            \textbf{\textit{5 parameter P-T profile}} \\
            $T_\mathrm{ref}$ (K) & $\mathcal{U}$(300, 2000)\\
            $a_1$, $a_2$ (K) & $\mathcal{U}$(0.02, 2)\\
            $\log{P_1}$, $P_2$, $P_3$ (bar) & $\mathcal{U}$(-9, 2) \\
            \hline
            \textbf{\textit{Species Abundances}} \\
            $\log{X}$ (VMR) & $\mathcal{U}$(-12, -0.1) \\
            \hline
            \textbf{\textit{Cloud parameters}} \\
            $\log{a}$ & $\mathcal{U}$(-4, 8)  \\
            $\gamma$ & $\mathcal{U}$(-20, 2)  \\
            $\log{\mathrm{P_{cloud}}}$ (bar) & $\mathcal{U}$(-7, 2)  \\
            $\phi_\mathrm{cloud}$ & $\mathcal{U}$(0, 1)  \\
            \hline
            \textbf{\textit{Stellar Heterogeneity}} \\
            $T_\mathrm{phot}$ (K) & $\mathcal{N}$($T_\mathrm{eff}$, 50)\\
            $T_\mathrm{het}$ (K) & $\mathcal{U}$(3500, 1.2$T_\mathrm{eff}$)\\
            $f_\mathrm{het}$ (K) & $\mathcal{U}$(0, 0.5)\\
            \textbf{\textit{2-component model}} \\
            $T_\mathrm{fac}$ (K) & $\mathcal{U}$(3500, $T_\mathrm{eff}$)\\
            $T_\mathrm{spot}$ (K) & $\mathcal{U}$($T_\mathrm{eff}$, 1.2$T_\mathrm{eff}$)\\
            \hline
        \enddata
    \tablenotetext{a}{$\log{g}$ and $\log{g_\mathrm{err}}$ are calculated from the $M_\mathrm{P}$ and $R_\mathrm{P}$ fixed parameter values and errors.}% All log parameters are base 10.}
\end{deluxetable}

Our model transmission spectra are computed on a R=50,000 grid, from 2.6 to 5.2 \um. This resolution was chosen such that the model wavelength grid is approximately 100$\times$ the maximum resolution of the 30-pixel binned data. The model atmosphere is then binned to the resolution of our observed spectra and convolved with the NIRSpec G395H point spread function and integrated over the instrument transmission function. We explore the parameter space via Nested Sampling using the \texttt{PyMultiNest} package \citep{Feroz2008, Feroz2009, Buchner2014, Feroz2019}, with 1000 live points.

\begin{figure*}[ht!]
    \centering
    {\includegraphics[width=0.48\textwidth]{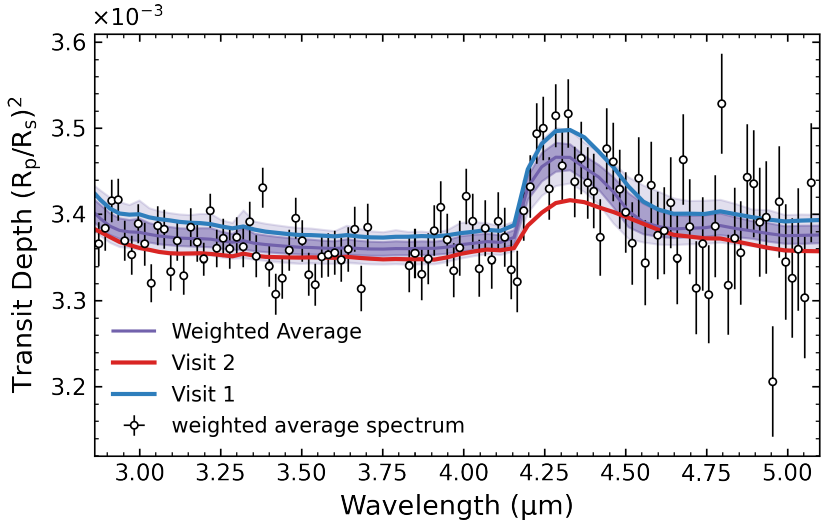} }%
    % \qquad
    {\includegraphics[width=0.48\textwidth]{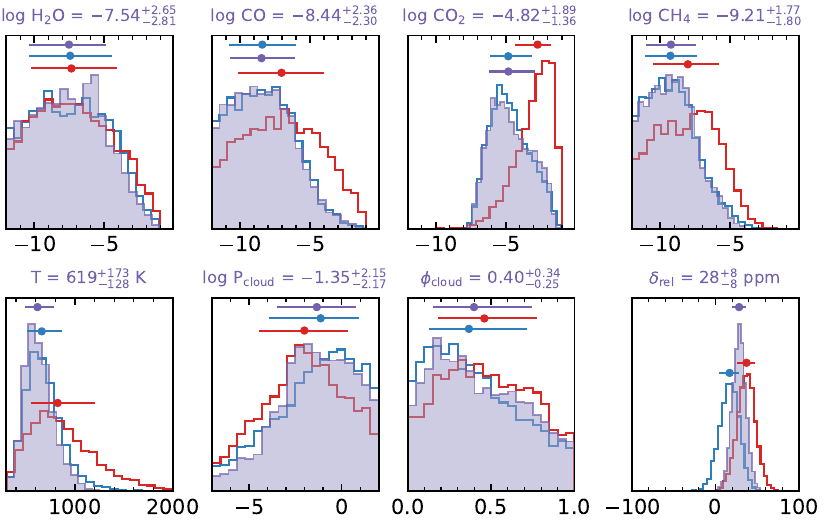} }%
    \caption{Retrievals on the JWST NIRSpec/G395H visits only. Left: Median retrieved spectrum for Visit 1 (blue), Visit 2 (red), and the weighted average (purple), with 1- and 2-$\sigma$ contours plotted for the weighted average shown by the dark and light purple shaded regions, respectively. The weighted average 30-pixel spectrum is plotted by the data points. For a clearer comparison of the Visit 1 and 2 retrievals alone, the Visit 1 and 2 observations are plotted alongside their retrieved spectra and confidence intervals in Fig \ref{fig:app_jwst_only}. Right: Retrieved parameter posteriors for Visit 1 (blue), Visit 2 (red), and the weighted average (filled purple). Median values with 1-$\sigma$ uncertainties are plotted for each retrieval by the data points. The median values and 1-$\sigma$ uncertainties for the weighted average are listed above each plot and correspond to the 16th and 84th percentiles from the sampling.}
    \label{fig:retrieval_jwst_only}
\end{figure*}

For our initial retrieval set-up, we test two different pressure-temperature (P-T) profiles: an isothermal atmosphere, and the five-parameter profile from \citet{Madhu2009}. The retrievals include either a grey cloud deck, described by a pressure level below which clouds provide infinite opacity, log($P_\mathrm{cloud}$), or the deck-haze prescription from \citet{MacDonald2017} where, in addition to log($P_\mathrm{cloud}$), optical scattering is parameterised by a scattering slope term, $\gamma$, and log($a$), which scales the H$_2$ Rayleigh scattering cross section defined at 350\,nm. For both of these cloud prescriptions, an additional cloud fractional coverage term, $\phi_\mathrm{cloud}$, is included, as it has been shown that inhomogeneous cloud coverage can mimic high mean molecular weight atmospheres \citep{Line2016}. Despite the evidence suggesting HAT-P-11A is currently in a quiescent phase of its stellar cycle \citep{Niraula2026}, we additionally test for stellar contamination with a one-component heterogeneity model. The star is parameterised by a photospheric temperature, T$_\mathrm{phot}$, with a Gaussian prior of 50$K$, where the mean and standard deviation are set by the measured effective temperature of HAT-P-11A in Table \ref{tab:retrieval_priors}; a heterogeneity temperature, T$_\mathrm{het}$, given a uniform prior between 3500\,K (the lower bound of the \citealt{Castelli2003} stellar grid) and 1.2$\times$\,$T_\mathrm{eff}$; and a heterogeneity covering fraction spanning a uniform prior from 0--0.5. We additionally allow for an offset between the NRS1 and NRS2 detectors ($\delta_{rel}$).

% We use the Bayesian evidence, $\ln{\mathcal{Z}}$

% \subsubsection{Statistical Metrics}
% \label{section:stats}
% To compare retrieval models, we make use of the reduced $\chi^2$ as a measure of goodness of fit of the median retrieved spectrum. 
% For model comparison, we adopt both the Bayesian evidence, ln($\mathcal{Z}$), and the BPICS, which is suggested in \citet{Thorngren2026} as a suitable metric for atmospheric retrievals as it utilises the posterior mean of the likelihood, and thus, does not rely on a point estimate.
% The BPICS is defined as

% \begin{equation}
%     BPICS = -2 E_\theta[\ln(p(y/\theta)] + 2P_D 
% \end{equation}

% where E$_\theta$ is the posterior mean of the likelihood and $P_D$ is the effective number of parameters. For this term, we set $P_D = k$ as described in \citep{Thorngren2026} and justified in Ando 2011, such that the penalty term is equivalent to that of the AIC (ref).  
% % should probably say something here about the log evidence. Or model complexity... They penalise it differently... 
% Where sigma significances are calculated following the approach outlined in Thorngren 2026, where #this depends on what we do. 
% Add bit onto the table of statistics that goes through where the values are significant for lnZ and for delta IC. 

\subsubsection{JWST Only Results}
\label{section:jwst_only_results}

For retrievals on the JWST data alone, our retrieval complexity tests are statistically indistinguishable from each other when comparing the Bayesian evidence, with Bayes factors $\ln{B}<$0.5. As such, we select the lowest complexity model, an isothermal P-T profile with no stellar contamination, and a cloud deck without a haze prescription. The atmospheric solutions between each of the retrieval tests are effectively invariant to model complexity and spectral binning. Neither the stellar contamination model nor the P-T prescription have a significant impact on the retrieved posterior distributions. 

We present the 30-pixel weighted average spectrum, alongside the retrieved spectra and posterior distributions for both visits and the weighted average in Figure~\ref{fig:retrieval_jwst_only}. Full cornerplots are shown in Figure \ref{fig:jwst_corner}. We note that not all parameters are well constrained, as we discuss throughout this Section. With the exception of \ce{CO2}, neither visit can constrain the volume mixing ratios (VMRs) of our parameter species. 
The visits show variation in the retrieved \ce{CO2} abundances and temperature distributions. Although consistent within their 1-$\sigma$ errors, the \ce{CO2} VMRs for Visits 1 and 2 are $-4.83^{+1.71}_{-1.30}$ and $-2.75^{+1.48}_{-3.40}$, respectively, leading to retrieved atmospheric metallicities of $0.042^{+2.10}_{-0.039} \times$\,solar and $5.25^{+40.46}_{-5.09} \times$\,solar. As demonstrated in Figure \ref{figure:tspec_visit}, the transit depths between 4-5\,\um are greater in Visit 1 than Visit 2, though remain within 3-$\sigma$ uncertainties. The high retrieved \ce{CO2} abundance for Visit 2 is, paradoxically, a consequence of a higher metallicity --- and thus higher mean molecular mass and smaller scale height --- being invoked to fit the lower amplitude of the \ce{CO2} feature in Visit 2. The wider constraints and higher median temperature on Visit 2 can also be explained by this same phenomenon of degeneracy between atmospheric scale height -- which is temperature-dependent -- and species abundance. Neither visit is able to constrain the cloud pressure level nor coverage fraction. 

A physical meaning behind the different retrieval results for Visit 1 and Visit 2 is unclear. Given the expected stellar variability at the time of the NIRSpec observations \citep[][]{Morris2025,Niraula2026}, and the fact that the apparent difference is in the CO$_2$ band and not the H$_2$O band, as is expected from both theory \citep[e.g.,][]{Rackham2018,Rackham2019} and other exoplanet observations \citepalias[e.g.,][]{May2023,Moran2023}, it is highly unlikely that the difference is driven by different stellar activity between the visits. A difference in the clouds between the two visits could reduce the amplitude of the CO$_2$ feature, however, we are unable to robustly constrain a difference in the cloud properties between the two visits with our retrievals. Additional visits could help to further determine what drives the retrievals to obtain different CO$_2$ abundances. Regardless, as the data themselves are within the 3-$\sigma$ uncertainties of each other, we proceed with our weighted average retrieval results.

The weighted average retrieval produces an atmosphere most closely aligned to the Visit 1 solution.
An atmospheric temperature is retrieved at $618^{+169}_{-128}$\,K, with an overall metallicity of $0.037^{+2.72}_{-0.035} \times$\,solar. This metallicity value is calculated from the posterior distributions of all gaseous species, but given the broad retrieved posteriors for most species, this result is predominantly influenced by the \ce{CO2} abundance for which we find a VMR of $-4.82^{+1.90}_{-1.36}$\,dex. The retrieved median and 1-$\sigma$ uncertainties, alongside retrieval statistics for all model parameters, are displayed in Table \ref{tab:jwst_retrieval_results}. We note that for several parameters, particularly regarding the cloud properties and photochemical tracers, we are primarily deriving a lower limit on the strength of cloud opacity or an upper limit on the abundance of photochemically active species.

\subsection{HST + JWST}
\label{section:jwst+hst}
Due to the limited information content we find with the NIRSpec data alone, we combine our observations with archival HST data \citep{Chachan2019} to extend the wavelength coverage and better constrain \ce{H2O} abundances and cloud properties. It is important to highlight that the activity of HAT-P-11A has varied significantly between the JWST and HST observation epochs, with the JWST observations occurring at an activity minimum and the HST observations occurring close to what is thought to be the maximum \citep{Morris2017_dynamo,Chachan2019,Niraula2026}. Therefore, we cannot assume the stellar photospheres at each epoch are consistent, which complicates our atmospheric retrievals as stellar contamination can impact the inferred atmospheric composition due to the transit light source effect \citep{Rackham2018, Rackham2019}. Given the activity of HAT-P-11A during the HST observations, the panchromatic HST transmission spectrum presented in \citet{Chachan2019} includes a correction for unocculted spot contamination. The spot coverage fraction at the time of transit was estimated from \textit{Kepler} and ground-based photometric monitoring, using the covering fraction found from \citet{Morris2017_chromosphere, Morris2017_dynamo} as a median value. The activity-corrected transmission spectrum varies most significantly for the STIS/G430 observation, where the transit depths decrease by $\sim 150$ppm at the shortest wavelengths. %Figure 7 in \citet{Chachan2019} presents the HST transmission spectrum of HAT-P-11b, with and without this stellar activity correction.

\subsubsection{HST + JWST Retrieval set-up}
\label{section:hst+jwst_retrievals}

To run retrievals on the combined HST + JWST datasets, we expand the model wavelength grid down to 0.34 \um at a resolution of $R$ = 10,000, to encompass the HST data. Given the extended wavelength coverage into the optical, we expand our cloud model to allow for a scattering slope as default, as described in \citet{MacDonald2017} and Section \ref{section:jwst_only_retrieval_config}.%, where, in addition to a covering fraction and grey cloud pressure level, the optical slope is parameterised by a scattering slope term, $\gamma$, and $\log{a}$, which scales the \ce{H2} Rayleigh scattering cross section defined at 350 nm. 

Similarly to the JWST data only retrievals, a hierarchy of retrieval models are tested, where the P-T profile and stellar contamination complexity are varied.  We ultimately adopt an isothermal P-T profile, as we find no evidence in favor of the presence of a more complex profile. To model the impact of unocculted spots on the transmission spectrum, we test one and two-component stellar parameterisations. As with the JWST-only retrievals, the stellar disc is characterised by a photospheric temperature, $T_\mathrm{phot}$, heterogeneity covering fractions, $f_{het}$, and either one or two heterogeneity temperatures, $T_{het}$,. The two-component model enforces a prior condition that one component must be hotter and the other colder than the background photosphere. A full breakdown of the retrieval priors is presented in Table~\ref{tab:retrieval_priors}. 

Most significantly, we test the robustness of our retrievals to offsets between each of the HST instruments. Given HAT-P-11b has variable stellar activity, and the HST observations span a period of five years, ending seven years before the JWST observations, testing offsets between each instrument, grating, and grism allows for the uncertainty surrounding the stellar activity to be accounted for. Moreover, the unocculted stellar contamination correction was applied separately to each instrument, therefore a comprehensive offset treatment captures any uncertainty associated with these corrections. To reduce the computational expense of these retrievals, we carry out our initial tests combining only the Visit 1 NIRSpec/G395H 60-pixel spectrum with the HST data. 
% add in here something that basically says - isothermal, and then stellar contamination depends on the statistical metric used. We discuss both the stellar contaminated and non stellar

\begin{figure*}
    \centering
    \includegraphics[width=\linewidth]{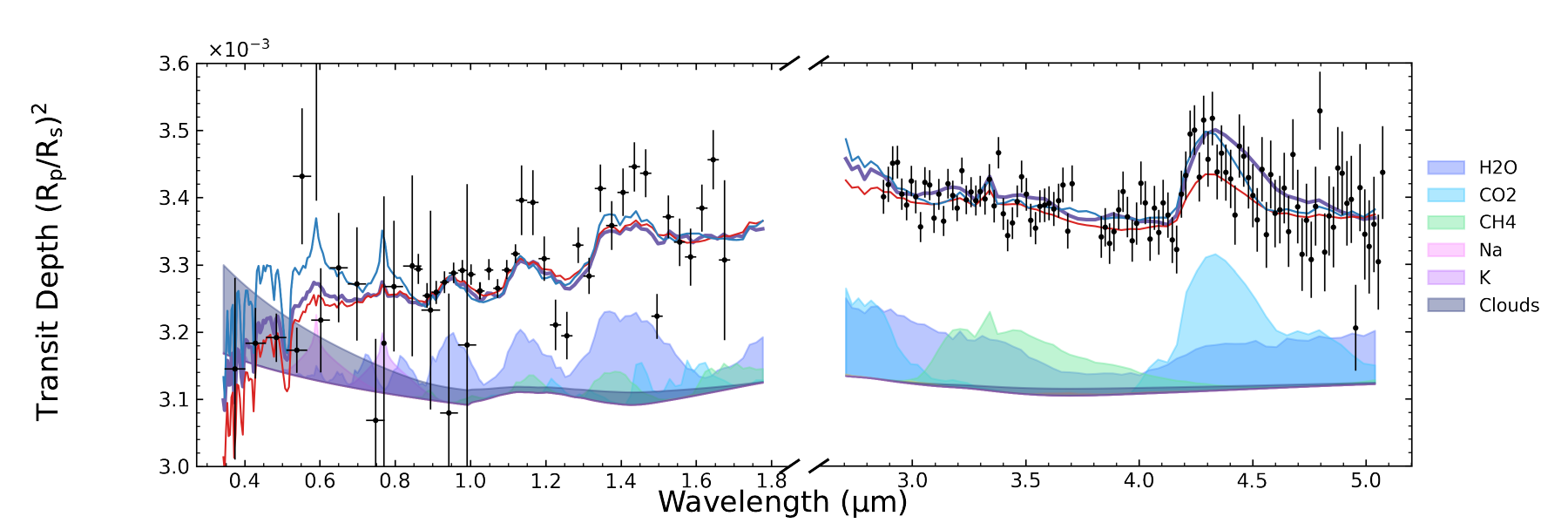}
    \includegraphics[width=\linewidth]{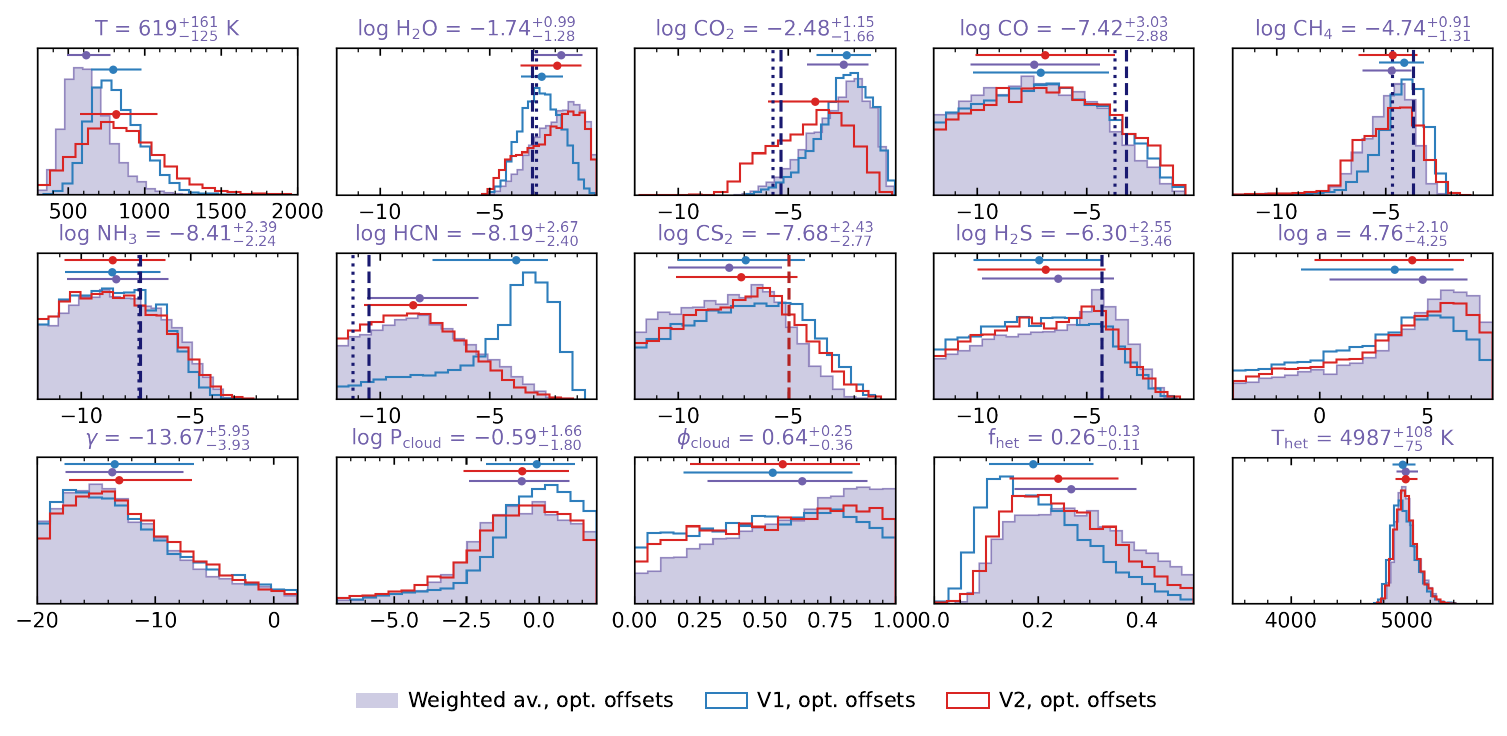}
    \caption{Retrievals on the HST STIS+WFC3 and JWST NIRSpec/G395H spectra for the optimised offset scenario. Top: Median retrieved spectrum for Visit 1 (blue), Visit 2 (red) and the weighted average (purple). Contributions from individual molecules and the total contribution from aerosols are shown by the shaded regions at the bottom of the plot. We note that the aerosol contribution is most prominent below 1\,$\mu$m. The weighted average 30-pixel spectrum and HST spectrum from \citet{Chachan2019} are plotted by the data points. Bottom: Retrieved parameter posteriors for Visit 1 (blue), Visit 2 (red), and the weighted average (filled purple). Median values with 1-$\sigma$ uncertainties are plotted for each retrieval by the data points. The median values and 1-$\sigma$ uncertainties for the weighted average are listed above each plot, and correspond to the 16th and 84th percentiles from the sampling. The navy vertical lines indicate the species abundances calculated under thermochemical equilibrium with \picaso, for a stellar metallicity \citep[$\mathrm{[M/H}$ = 0.31,][]{Basilicata2024} atmosphere with a solar C/O (C/O = 0.46) ratio (dashed) and a C/O ratio of 0.12 (dotted). For \ce{CS2}, we plot the abundance of the 3$\times$ solar, C/O = 0.46 chemical kinetics model presented in Figure \ref{fig:picaso_deq} in dark red.}
    \label{fig:retrieval_hst_jwst}
\end{figure*}

% ref table
Allowing for offsets between each instrument finds a solution where we can group the NIRSpec/G395H NRS1 and NRS2 detectors and WFC3 G102 and G141 spectra. In contrast, an offset is recovered between the STIS G430 and G750 gratings of $\sim 120$ ppm. Therefore, we test two different offset prescriptions for each visit and the weighted average. The first model, referenced herein as the ‘optimised’ offset model, groups the data into four: STIS/G430 alone, STIS/G750 alone, WFC3/G102 and WFC3/G141 together, and NIRSpec/G395H NRS1 and NRS2 together, allowing for three offsets. We determined the need for offsets in this set-up by first running a retrieval where all datasets were allowed to vary freely, and then kept only those that were retrieved to be non-zero, resulting in this optimised set-up. The second model, referred to as the ‘instrumental’ offset model, groups the HST data by instrument (STIS/G430 and STIS/G750 together, and WFC3/G102 and WFC3/G141 together), but also allows an offset between the NIRSpec/G395H NRS1 and NRS2 detectors, for a total of three offsets. This represents a baseline assumption of where offsets may be expected without additional information from the spectrum. Across the Visit 1, Visit 2, and weighted average retrievals, the Bayesian evidence favors the optimised offsets with $\ln{B}$ values $>$ 2.5 in all cases, yet the BPICS does not favor either model. For our finalised model set-ups, we run retrievals on the weighted average of the 30-pixel JWST spectra for both visits, with the added HST data.

\subsubsection{HST + JWST Results}
% include detection significances for H2O, CO2 and CH4 here, when calculated and all retrievals finished

\begin{figure*}
    \centering
    %\subfloat{{\includegraphics[width=0.405\textwidth]{figs/paper_plots/met_ctoo_retrieval.pdf} }}%
    % \qquad
    {\includegraphics[width=0.9\textwidth]{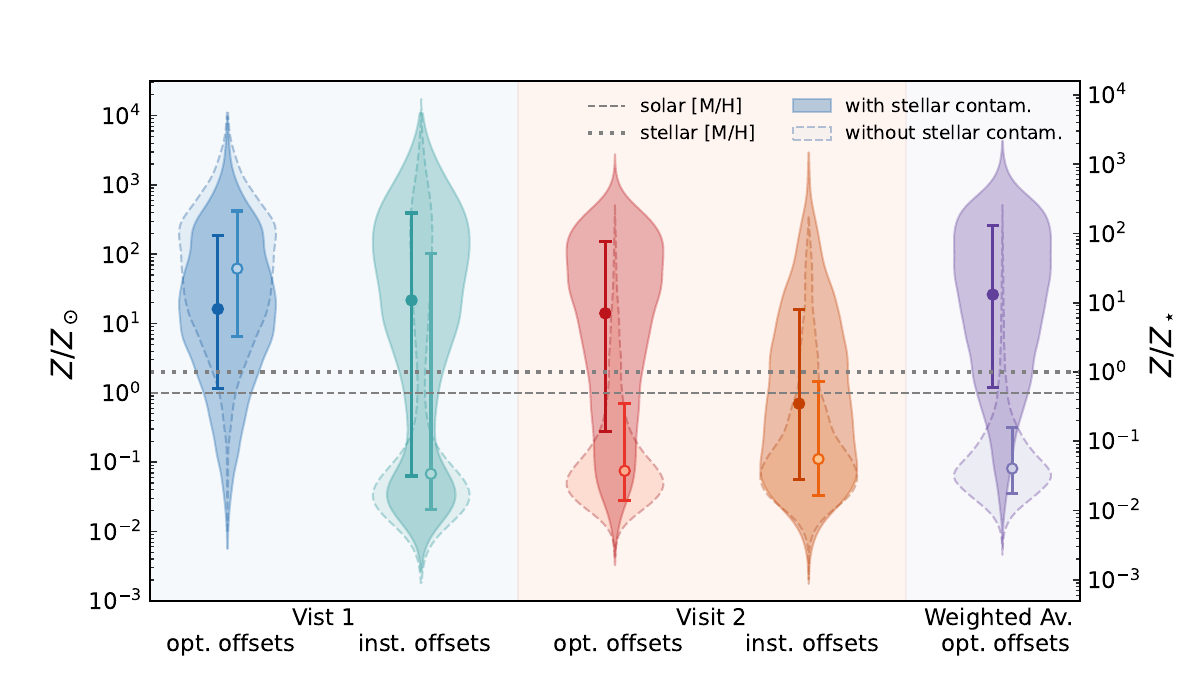} }%
    \caption{Retrieved metallicity distributions from the HST STIS+WFC3 and JWST NIRSpec/G395H spectra across Visits 1, 2, and the weighted average of the visits, for both the optimised and instrumental offset models. The optimised offset model groups the data into four: STIS/G430 alone, STIS/G750 alone, WFC3/G102 and WFC3/G141 together, and NIRSpec/G395H NRS1 and NRS2 together, allowing for three offsets. The instrumental offset model groups the HST data by instrument (STIS/G430 and STIS/G750 together, and WFC3/G102 and WFC3/G141 together), and allows an offset between the NIRSpec/G395H NRS1 and NRS2 detectors, for a total of three offsets. Over-plotted are the corresponding 1-$\sigma$ metallicity limits. Metallicities are scaled relative to both solar (left axis) and stellar (right axis) abundances. Models with and without stellar contamination are outlined with a solid and dashed line and plotted with solid and open markers, respectively. This information is also plotted in Figure \ref{fig:hp11_mets}, to additionally demonstrate that each visit obtains consistent results for like-for-like retrieval set-ups (e.g., the metallicity for the inst. offsets model with stellar activity is consistent between Visit 1 and Visit 2, etc.).}
    \label{fig:retrieval_metallicity}
\end{figure*}

Figure \ref{fig:retrieval_hst_jwst} presents the retrieved spectra and the posterior distributions of a subset of the retrieved parameters from the joint HST + JWST retrievals of the Visit 1, 2, and weighted average NIRSpec/G395H spectra. Full cornerplots are shown in Figure \ref{fig:hst_jwst_corner}. We reiterate that not all parameters are well constrained, as we discuss throughout this Section. For the weighted average spectrum, we find an atmospheric metallicity of $26^{+234}_{-25} \times$\,solar ($13^{+117}_{-13} \times$\,stellar, \citealt{Southworth2011,Basilicata2024}) and C/O ratio of $0.12^{+0.18}_{-0.09}$, corresponding to \ce{H2O}, \ce{CO2}, and \ce{CH4} VMRs of $-1.74^{+0.99}_{-1.28}$, $-2.48^{+1.15}_{-1.66}$ and $-4.74^{+0.91}_{-1.31}$ at a temperature of $619^{+161}_{-125}$\,K. 
For each of these species, we perform Bayesian model comparison, excluding each of their opacities in turn. We find `strong' evidence for both \ce{CO2} and \ce{H2O} based on the Jeffreys' scale \citep{Trotta2008}, with Bayes factors of $\ln{B}$ = 22.78 and 7.89, respectively. We only find `weak' evidence for \ce{CH4}, with a Bayes factor of $\ln{B}$ = 1.98. For reference, the Jeffreys' scale states that $\ln{B}>5$ constitutes strong evidence, while $1<\ln{B}<2.5$ constitutes weak evidence.

The median retrieved cloud parameters suggest a lack of contributing cloud opacity to the 3--5\um region of the transmission spectrum (see Figure \ref{fig:retrieval_hst_jwst}), with a cloud deck pressure of $\log{P_\mathrm{cloud}} = -0.60^{+1.67}_{-1.83}$ bar. However, the 3-$\sigma$ constraints span pressures as low as $10^{-6}$ bar, so the presence of cloud opacity in the near infrared cannot be ruled out. The retrieval tends towards a solution with a significant aerosol scattering slope to counterbalance the slope introduced by the retrieved faculae contribution (e.g., Panels (c) and (d), Figure \ref{fig:app_retrieval_tests_spectra} and Figure \ref{fig:app_stellar_contam_contribution}) with a heterogeneity temperature $\sim 200$K greater than the stellar effective temperature. 

Within the 1-$\sigma$ uncertainties of the retrieved posterior distributions, the weighted average spectrum recovers solutions consistent with both Visits 1 and 2, as demonstrated by the overlapping metallicity constraints in Figure \ref{fig:retrieval_metallicity}. However, the weighted average \ce{H2O} and \ce{CO2} distributions correspond to the retrieved Visit 2 and Visit 1 distributions for each species, respectively (see Figure \ref{fig:retrieval_hst_jwst}). As shown in Figure \ref{figure:tspec_visit}, the most notable difference in the visit-by-visit JWST NIRSpec spectra is the transit depth between 4.2--4.5\um, the approximate location of \ce{CO2}. This is reflected in the retrieved \ce{H2O} and \ce{CO2} abundances for both visits. Visit 1 recovers \ce{H2O} and \ce{CO2} VMRs of $-2.62^{+0.97}_{-0.94}$ and $-2.34^{+1.12}_{-1.38}$, respectively, whereas Visit 2 finds a higher median \ce{H2O} abundance of $-1.91^{+1.11}_{-1.66}$ and a lower \ce{CO2} abundance of $3.78^{+1.55}_{-2.13}$. In the latter case, the higher \ce{H2O} abundance mutes the spectrum by increasing the atmospheric mean molecular weight (and hence metallicity), and therefore the \ce{CO2} is at a lower abundance than for the JWST-only retrievals. The only marked difference between the remaining parameters is the \ce{HCN} abundance, which has a high-abundance-tailed distribution with a median VMR of $-3.80^{+1.47}_{-3.85}$ in Visit 1. This provides opacity between 3.0--3.2\um and 3.8--4.0\um, compensating for the lower retrieved \ce{H2O} abundance in Visit 1, as can be seen in the spectral decomposition in Panel (e) of Figure \ref{fig:app_retrieval_tests_spectra}. 

These results correspond to the optimised offset model with stellar contamination from selecting the highest Bayesian evidence model. However, as can be seen in Figure \ref{fig:retrieval_metallicity}, the model set-up does influence the resulting atmospheric solution. As our results do not overwhelmingly favor one set-up, particularly when considering different statistical metrics such as the BPICS (see Table \ref{tab:jwst_hst_retrieval_result}), which penalises model complexity more severely, we describe below the robustness of our results to the modelling assumptions made. 

\subsection{Robustness Tests}
\label{section:robustness_tests}

\subsubsection{Instrumental Offsets}
\label{section:tests_offsets}

Figure \ref{fig:app_retrieval_tests_histograms} shows the impact of using either the optimised or instrumental offset treatments on the Visit 1 (top) and 2 (bottom) retrieved posterior distributions, respectively.
% The impact of the G430/G750 offset can be seen in Panels (a) and (b) of Figure \ref{fig:app_retrieval_tests_spectra}. 
In Visit 1, the instrumental offset model recovers a bimodal metallicity solution (see Figure \ref{fig:retrieval_metallicity}) through the \ce{H2O}, \ce{CO2}, and \ce{CH4} abundances, where low abundance modes of these species are correlated with a higher temperature atmosphere. Given the uncertainty of the retrieved parameters, there is no strong correlation between the metallicity, offset treatment, stellar contamination, and cloud parameters. Visit 2, on the other hand, also recovers lower metallicity solutions with the instrumental offsets, yet no bimodality emerges, and the distributions strongly overlap with the optimised offset model. This can be seen in the skew of the metallicity distributions between both model set-ups in Figure \ref{fig:retrieval_metallicity}. 
For both visits, a high abundance mode of $\sim 4.8$\,dex is recovered in the posterior distribution of \ce{H2S}, providing opacity between 3.6--4.2\um.

The contrast between the instrumental model for Visits 1 and 2 is that a small offset between NRS1 and NRS2 of $\sim 20$ppm is retrieved for Visit 2. Because different atmospheres are recovered between these two offset prescriptions, we test two additional model set-ups to isolate the impact of each instrumental offset. Firstly, we modify the optimised offsets model by allowing an additional offset between the NIRSpec/G395H NRS1 and NRS2 instruments, for a total of four offsets. This retrieves a high metallicity atmosphere in agreement with the optimised offset model. Therefore, we can conclude that the offset between NRS1 and NRS2 is not the sole driver of the metallicity difference and \ce{H2S} abundance difference between the optimised and instrumental offset atmospheres, nor does the Bayesian evidence support the inclusion of the NRS1/2 offset ($\ln{B} = 5.13$ in favor of the optimised offset model). We next test a set-up where the instrumental offset model no longer has an offset between NRS1 and NRS2. This results in a higher temperature atmosphere ($\sim 1100$\,K) than both the optimised and instrumental offset models, and a sub-solar metallicity like that of the instrumental offset model. However, the \ce{H2O}, \ce{CO2} and \ce{CH4} distributions are more strongly skewed towards low abundances. Therefore, the impact of the NRS1/NRS2 offset on the atmospheric solution depends on the HST offset set-up, despite the retrieved NRS1/NRS2 offset having a similar value to the average uncertainty of the 60-pixel transit depth spectrum, of 38 ppm. From these tests, we can conclude that the main driver of the metallicity differences between each of the offset models is the transit depth of the STIS/G430 data and its impact on the clouds/\ce{H2O} abundance.

\subsubsection{Stellar Contamination}
\label{section:tests_stellar_contamination}

In addition to our one-component contamination model, we test models with two components and no stellar contamination. The inclusion of two components is not supported by the Bayesian evidence and does not change the retrieved atmosphere. Removing stellar contamination from the model set-up, however, drastically changes the resulting atmosphere. Between models, the Bayesian evidence in favor of stellar contamination ranges from $\ln{B} = $ 0.35--2.09. Such models are supported by the BPICS ($\Delta$BIC spanning -6.0 to -9.2, where BIC is the Bayesian Information Criterion, \citealt{KassRaftery1995}) due to its stronger penalization of model complexity. 

From the posterior distributions displayed in Figure \ref{fig:app_retrieval_tests_histograms} and the retrieved metallicities in Figure \ref{fig:retrieval_metallicity}, the retrievals with no stellar contamination largely result in a low atmospheric metallicity solution, where the weighted average spectrum retrieves a sub-solar (and sub-stellar) metallicity of $0.08^{+0.23}_{-0.05}\times$\,solar and $0.04^{+0.12}_{-0.02} \times$\,stellar. This metal-depleted solution is driven by low abundances of \ce{H2O}, \ce{CO2} and \ce{CH4} and corresponds to the lower metallicity mode of the bimodal solution found for the Visit 1 instrumental offset model. Without a faculae contribution at short wavelengths, there is no retrieved preference for aerosol scattering, such that the shortest wavelength \ce{H2O} bands are not muted by cloud opacity, but instead by low abundance. Both visits show a high abundance mode for \ce{H2S} at a VMR of $\sim -5.1$. Such a solution is required to flatten the spectrum between 3.6--4.2\um, where the opacity contribution of \ce{CH4} drops off due to its lower abundance (see Panels (e) and (g) in Figure \ref{fig:app_retrieval_tests_spectra}). 
To counteract the low metallicity, these solutions recover a higher temperature atmosphere ($T = 1149^{+199}_{-161}$K for the weighted average), which, given the equilibrium temperature of the planet, would be difficult to achieve at the terminator. Without the presence of faculae, significant aerosol scattering is not required to fit the spectrum (see panels (g) and (h), Figure \ref{fig:app_retrieval_tests_spectra}), reflected in the broad retrieved scattering parameters and cloud fraction that tends towards zero coverage. Only the Visit 1 optimised offset model provides an alternate solution, where the retrieved parameters do not diverge from the stellar-contaminated solution. 

%%%%%%%%%%%%%%%%%%%%%%%%%%%%%%%%%%%%%%%%%%%%%%%%%%%%%%%%%%%
\section{Forward Models} 
\label{section:forward_models}

To examine our retrieval results in the context of known chemical equilibrium (and disequilibrium) processes, we also perform a forward model exploration on the JWST data with the \texttt{PICASO} \citep{Batalha2019,Mukherjee2023,Mang2026} radiative-convective thermochemical equilibrium code, as well as a subset of those models post-processed with photochemistry using \texttt{KINETICS} \citep{allen81,yung84,Moses2011}. These models largely support the interpretation of the retrieval analysis in terms of the relative constraining power of the NIRSpec/G395H spectrum.

\subsection{\texttt{PICASO} RCTE}

We generate clear-sky self-consistent radiative convective thermochemical (RCTE) model grids using \texttt{PICASO 4.0} \citep{Mang2026} under \citet{Visscher2010} and \texttt{Photochem} \citep{wogan2025} 
equilibrium chemistry. Our grid includes 1$\times$ to 500$\times$\,solar metallicities, in 9 logarithmic steps from 1$\times$--100$\times$\,solar following \citet{Visscher2010} chemical abundances. We then include 8 linear steps between 100$\times$--500$\times$\,solar using \texttt{Photochem} abundances with \texttt{on-the-fly} chemistry in \texttt{PICASO} where \citet{Visscher2010} chemistry tables are not computed. Our grid covers C/O ratios from 0.12--0.7 in four linear steps and covers intrinsic temperatures of 100--300\,K in 3 steps. All models have a day-night heat redistribution factor of 0.5, assuming full redistribution.
Given the narrow wavelength range probed by NIRSpec/G395H, we post-process our clear-sky models with an opaque grey cloud deck over a grid of cloud-top pressures from 1000--0.01\,mbar in 11 logarithmic steps. In total, this results in 216 clear-sky equilibrium models and 2376 cloudy models.

Our climate runs with metallicities $\leq$100$\times$\,solar were computed with pre-weighted correlated-k opacities from \citet{Lupu2022}, which include \ce{C2H2}, \ce{C2H4}, \ce{C2H6}, \ce{CH4}, CO, \ce{CO2}, CrH, Fe, FeH, \ce{H2}, \ce{H3+}, \ce{H2O}, \ce{H2S}, HCN, LiCl, LiF, LiH, MgH, \ce{N2}, \ce{NH3}, OCS, \ce{PH3}, SiO, TiO, VO, Li, Na, K, Rb, and Cs. For the $>$100$\times$\,solar runs, we use \picaso's \texttt{resort-rebin} to mix the opacities on the fly. The opacities under this assumption include all of the above as well as \ce{O2}, \ce{O3}, \ce{SO2}, \ce{CaH}, \ce{TiH}, and \ce{AlH} \citep{picaso_dev_team_2026_18644980}. We examined the \citet{Visscher2010} and on-the-fly chemistry from \texttt{Photochem} at the 100$\times$ solar boundary, we found that they agree, ensuring no spurious step-function is introduced when we change chemical equilibrium methodology. We initiate each climate run with a \citet{Guillot2010} temperature profile with upper and lower boundaries at 1000 and 10$^{-6}$\,bar, with 91 pressure levels, and iterate on the location of convective zones until convergence.

\subsection{Photochemical Modelling with \texttt{KINETICS}}

\begin{figure*}
    \centering
    \includegraphics[width=0.49\linewidth]{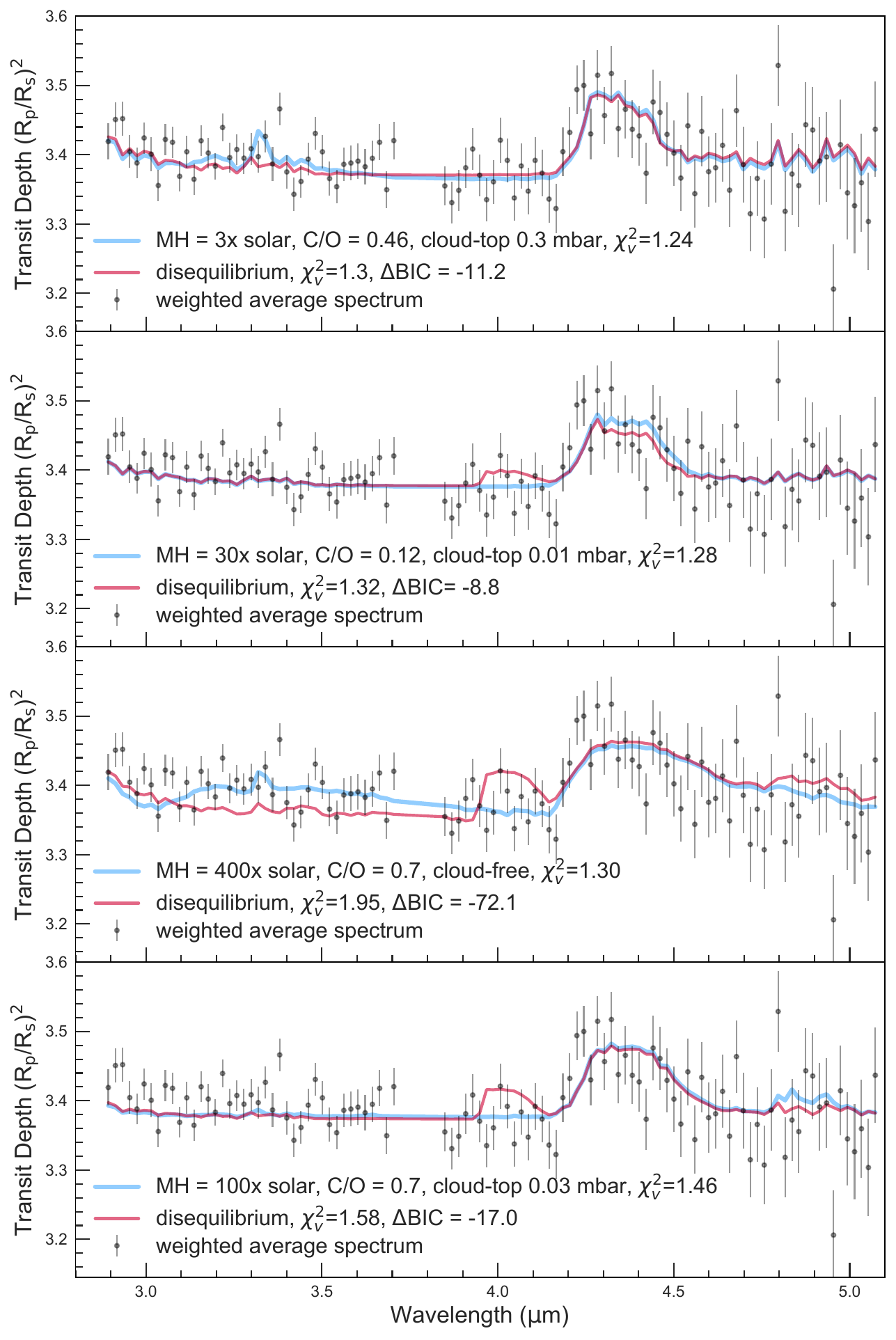}
    \includegraphics[width=0.46\linewidth]{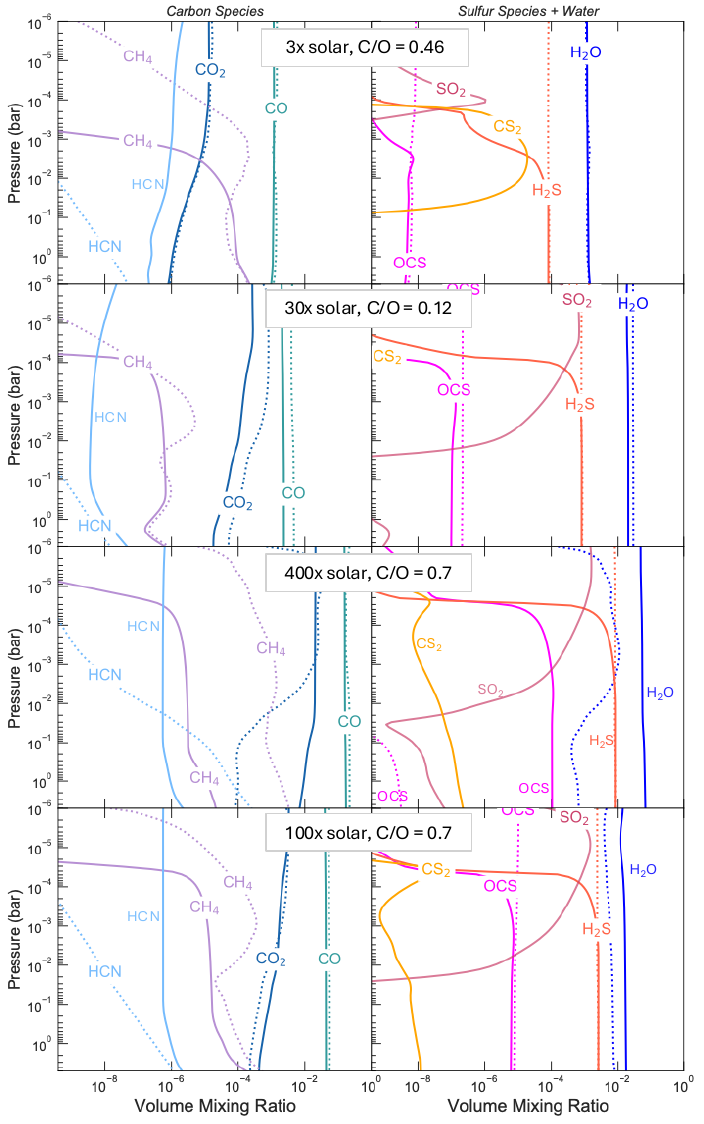}
    \caption{A representative exploration of equilibrium vs. disequilibrium models. Left: spectra with equilibrium models in blue and disequilibrium in red with the weighted average NIRSpec/G395H data in grey. Right: volume mixing ratios of key species (first column shows major carbon species abundances and second column shows major sulphur species and water abundances). For the volume mixing ratios, dotted lines indicate the equilibrium abundances and solid lines show the disequilibrium abundances via \texttt{KINETICS}. As shown in the statistics in the left spectral plots, equilibrium models are strongly preferred by the data.}
    \label{fig:picaso_deq}
\end{figure*}

In addition to the \texttt{PICASO}-based thermochemical-equilibrium models, we also generate forward models that include photochemistry and disequilibrium quenching for a subset of the grid (see Figure \ref{fig:picaso_deq}), using the Caltech/JPL \texttt{KINETICS} model \citep{allen81,yung84,Moses2011}.  This 1D thermochemical/photochemical kinetics and transport model uses finite-difference techniques to solve the coupled continuity equations that determine how the vertical profiles of atmospheric constituents are affected by chemical production and loss, and vertical transport that act to drive the atmospheric composition away from thermochemical equilibrium.  The chemical reaction list in the model includes 150 neutral species containing the volatile elements H, He, O, C, N, S, and Cl that interact through $\sim$2350 kinetic reactions.  The reaction list is taken from the \texttt{KINETICS} runs described in \citet{Tsai2023}; recent modelling using the same reaction list demonstrates that HAT-P-11b should reside in the warmer planetary $T_{\mathrm{eq}}$ regime where SO$_2$ rather than CS$_2$ is expected to be the dominant sulphur-based photochemical product, at least for atmospheric metallicities $\gtrsim$10$\times$\,solar where sulphur products might be abundant enough to be detectable with JWST \citep{zahnle09soot,Tsai2023,moses24,mukherjee25,Crossfield2025,yang26}. Both forward and reverse reactions are included in the model, allowing the atmosphere to kinetically reproduce thermochemical equilibrium when chemical time constants are shorter than transport time scales and naturally predict quenched abundances when vertical transport dominates over chemistry.

Vertical transport in the model is handled by molecular and ``eddy'' diffusion, where the latter process parameterises convection, atmospheric wave breaking, and turbulent mixing at all scales.  This turbulent mixing depends on dynamical factors not captured in 1D models, and as such, is often left as a free parameter in 1D chemical modelling. We use free-convection and mixing-length theories to define the eddy diffusion coefficient $K_{zz}$ in the convective region of the troposphere and Eq.~(1) of \citet{Moses2022} for the radiative region above the radiative-convective equilibrium boundary.  

The \texttt{KINETICS} model does not self-consistently calculate temperatures, therefore we use the \texttt{PICASO} models described above to define the vertical thermal profiles needed for \texttt{KINETICS}. For robust results, the top of the photochemical models -- in our case at 10$^{-11}$ bar -- must lie at pressure levels where the atmosphere is optically thin to all incoming ultraviolet and x-ray stellar radiation, so we extend the upper boundary of the \texttt{PICASO} models assuming an isothermal atmosphere, after first removing the top few layers that are affected by boundary effects in the radiative modelling.  The \texttt{KINETICS} models assume a fixed zenith angle of 83$^{\circ}$ relevant to the transmission observations, and calculations are run to steady state.  

We assume thermochemical equilibrium at all pressure-temperature points as the initial composition, although because we do not include metals or silicates, our assumed metallicity and C/O ratio are relevant to the region above the major tropospheric equilibrium clouds. This differs from the \texttt{PICASO} calculations, leading to some notable differences in the deep abundances of some species. However, as we show in Figure \ref{fig:picaso_deq} (right column panels), the major carbon-, sulphur-, and oxygen-bearing species are similar at depth with the exception of CH$_4$, H$_2$O, and OCS in the highest metallicity case. As we show in Section \ref{section:retrievals}, there is only weak evidence for CH$_4$, and both the CH$_4$ and H$_2$O abundance constraints span their abundance between disequilibrium and equilibrium, while OCS is undetectable at any of its levels within our forward models. Therefore, we do not expect the deep atmospheric differences in our equilibrium vs. disequilibrium forward models to impact our interpretation of HAT-P-11b's atmosphere. %\textcolor{red}{Should I do something about this?  It's probably responsible for some of the chi sq differences between the PICASO models and photochemistry models in Fig. 7, and is most noticeable at higher metallicities.  It's definitely affecting H2O in the higher-metallicity, higher-C/O models, which is not shown in Fig. 7 (why not shown H2O instead of HCN?).  I could probably tweak C/O to better fit the equilibrium water results, for instance, although I don't know why CH4 is so different in the 400x metallicity case, and there might not be a solution that more closely matches both CH4 and H2O.  Note that quenching is responsible for most of the differences you see for CH4, CO, CO2, while photochemistry alone affects the sulphur species.}

\begin{figure*}
    \centering
    \includegraphics[width=0.49\linewidth]{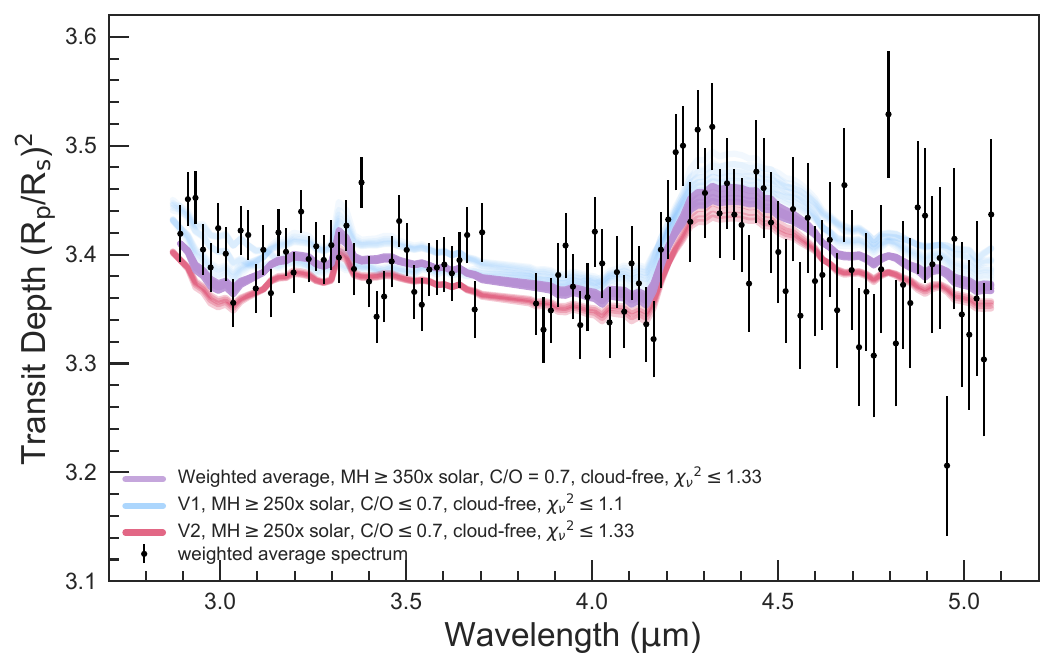}
    \includegraphics[width=0.49\linewidth]{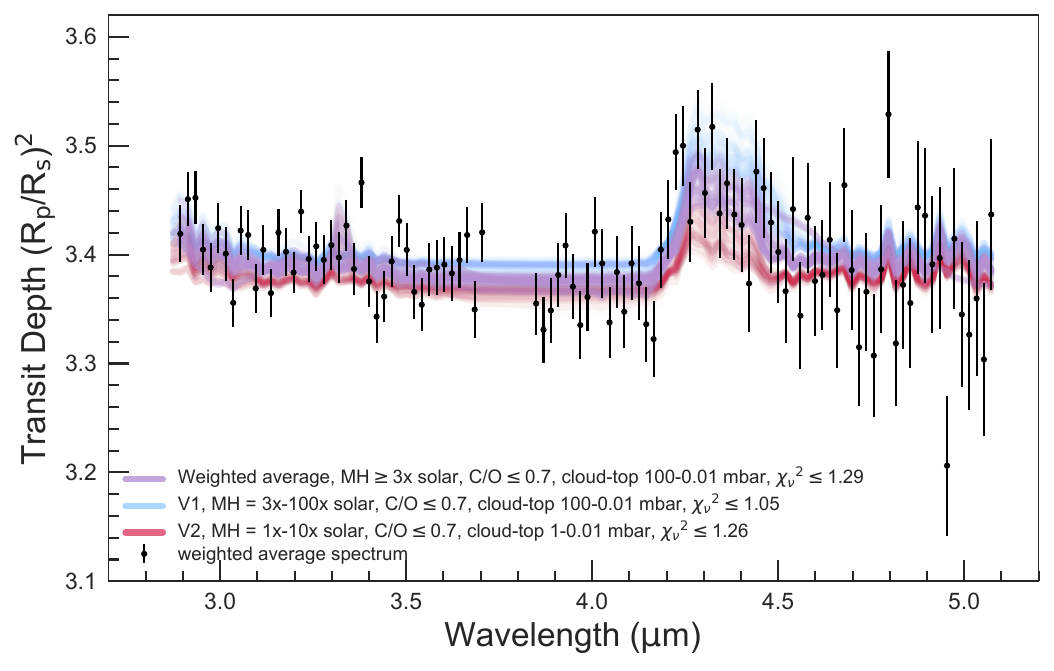}
    \caption{PICASO equilibrium best-fitting models ($\Delta$BIC $<$ 6 of the single best-fit model), with clear atmospheres shown left and cloudy atmospheres shown right. Models fit to the weighted average are shown in purple, to Visit 1 in blue, and to Visit 2 in red. The NIRSpec G395H data are shown as black points. In a cloudless atmosphere, high metallicities are strongly preferred, while cloudy atmospheres support anything from near solar to 100$\times$\,solar with a cloud deck at or above 0.1 bar.}
    \label{fig:picaso_eq}
\end{figure*}

%%%%%%%%%%%%%%%%%%%%%%%%%%%%%%%%%%%%%%%%%%%%%%%%%%%%%%%%%%%

\subsection{Forward Model Best Fits}

To interpret our forward models, we perform a goodness-of-fit test via $\chi$$^2$ analysis comparing the transmission spectra of our models to our data. We generate these model spectra using an opacity database \citep{Batalha2022} containing \ce{C2H2}, \ce{CH4}, CO, \ce{CO2}, \ce{H2O}, \ce{H2S}, K, Na, OCS, and \ce{SO2}, which was computed line-by-line at 10$^{6}$ by \citet{freedman2008} and \citet{Ehsan2021} and resampled to $R$ = 15,000. We rebin our models to the resolution of the data, examining both the 30 pixel and 60 pixel reductions for each visit as well as the 30 pixel weighted average of the two visits. We find that the choice of data resolution impacts the single best fit preferred by the data, but that the family of best fits is consistent across binnings. 

A wide range of our forward models -- clear equilibrium, cloudy equilibrium, and both clear and cloudy disequilibrium -- fit the data well, with reduced-$\chi$$^2$ $\leq$ 1.5. Therefore, in order to make sense of these thousands of forward model fits, we use the BIC, defined as $BIC = \chi^2 + k~ln(n)$, where $k$ is the number of model parameters (4 for equilibrium clear sky, 5 for equilibrium cloudy, and 5-6 for disequilibrium clear and cloudy) and $n$ is the number of data points. We compare the $\Delta$BIC between fits to evaluate the comparative goodness-of-fit for each model. A $\Delta$BIC $>$ 6 is considered a strong preference for the lower BIC model, and these cases that fall below this(compared to the single best fit) for each visit with the 30-pixel \jedi reduction are shown in Figure \ref{fig:picaso_eq}.

In cloudless cases, we decisively prefer high metallicities, with both Visits 1 and 2 and their weighted average strongly ($\chi$$_\nu$$^2$ = 1.33 or better) ruling out atmospheres with metallicities $<$ 250$\times$\,solar. The best-fit metallicity for Visit 1 is lower than for Visit 2, at $\geq$ 300$\times$\,solar vs 400$\times$ solar, respectively. The best fit for the weighted average spectrum of the two is also $\geq$400$\times$\,solar. This represents models that are statistically indistinguishable from each other with $\Delta$BIC $\leq$ 2; in Figure \ref{fig:picaso_eq} we show models that are weakly preferred against the single best fit up to $\Delta$BIC $\leq$ 6. The C/O ratio is unconstrained in single visits, with each grid point from 0.12 to 0.7 representing well-fitting models. In the weighted average spectrum, we do prefer C/O~=~0.7 in the cloudless cases.

Once we include cloudy models, our metallicity constraints shift to markedly lower preferred values. Visit 1 prefers atmospheres $\leq$ 50$\times$\,solar with clouds between 0.3 to 0.01\,mbar. Visit 2 prefers models of 1-2$\times$\,solar with mbar clouds. Falling in between the two visits, the weighted average best fits are $\leq$ 10$\times$\,solar with 0.3\,mbar clouds. As with the clear cases, the C/O ratio is unconstrained regardless of visit. In all cases, we found no preference across intrinsic temperature, which is consistent with previous analyses regarding JWST's sensitivity to this parameter in transmission \citep[e.g.,][]{Alderson2023,Rustamkulov2023,Ahrer2023,Feinstein2023} in the absence of strongly out-of-equilibrium methane \citep[e.g.,][]{Welbanks2024}.

If we compare the $\Delta$BIC between cloudy and clear cases, we find that the cloudy, low ($<$50$\times$\,solar) metallicity models are on the whole strongly ($\Delta$BIC $\geq$ 6) preferred over the high metallicity clear cases. For the individual visits, Visit 2 always prefers the low metallicity, cloudy models, while Visit 1 has only a weak ($\Delta$BIC $\leq$ 2) preference for first few cloudy best-fits, though overwhelmingly the cloudy low metallicity grid is preferred to the high metallicity, clear grid as a whole. For the weighted average dataset, the first two best-fit models of the cloudy low metallicity grid are weakly ($\Delta$BIC $<$ 1) preferred against clear high metallicities, but as with Visit 1, the cloudy models as a whole are strongly preferred. Therefore, while there remains degeneracy over a narrow wavelength range between metallicity and clouds \citep[][]{Benneke2013}, at least when solely considering forward models, we find that HAT-P-11b is most likely a cloudy and surprisingly low-metallicity exo-Neptune.

For the subset of disequilibrium \texttt{KINETICS} models, we chose a representative range of best fits from the equilibrium model set. Therefore, our disequilibrium investigation is not a comprehensive model exploration, but is primarily meant to determine whether we are sensitive to key disequilibrium molecular tracers. Figure \ref{fig:picaso_deq} shows the equilibrium model and its disequilibrium counterpart, along with the abundances of key species for both. The equilibrium models are always statistically preferred over the corresponding disequilibrium scenario. For individual visits at 30$\times$\,solar, there is merely a positive preference for the equilibrium model, driven by the slight decrease in strength of carbon dioxide under disequilibrium as well as the presence of \ce{SO2} under disequilibrium. However, for all other models, the equilibrium case is very strongly ($\Delta$BIC $>$10) preferred over the corresponding disequilibrium scenario. Enhanced metallicity models display a significant SO$_2$ feature at 4.05 $\mu$m that acts as a strong tracer of disequilibrium. The 3$\times$\,solar model has a weaker methane feature at $\sim$3.35 $\mu$m in disequilibrium compared to equilibrium, which results in a strong preference for the equilibrium model despite the lack of a strong \ce{SO2} diagnostic feature. We also note that the 400$\times$\,solar disequilibrium model shown in the third panel has markedly less water in its atmosphere, which removes significant opacity from 3--4\,$\mu$m and also worsens the fit compared to equilibrium. While this is likely due to our treatment of quenching in the \texttt{PICASO} vs \texttt{KINETICS} models, the \ce{SO2} is the strongest diagnostic, and self-consistent treatment of quenching would, likely, simply change the equilibrium model from overwhelmingly strongly preferred to merely strongly preferred.

\section{Discussion} 
\label{section:discussion}

\subsection{Impact of Stellar Activity}\label{section:stars_and_metals}

%We do not expect stellar activity to be meaningfully impacting our NIRSpec/G395H observations for two reasons. Firstly we find evidence in agreement with \citet{Niraula2026} that HAT-P-11b appears to be in a quiescent phase of its stellar cycle, through the lack of prominent spot crossings in the NIRSpec/G395H light curves and archival TESS observations. Secondly, given the effective temperature of HAT-P-11A, the transit light source effect is unlikely to have a strong impact at the near-infrared wavelengths of NIRSpec/G395H. 
%However, 

%Given that we find that constraints from the NIRSpec/G395H observations alone are limited, we supplement our analysis with HST observations. 
Though the lack of prominent spot crossings in the NIRSpec/G395H light curves is evidence in agreement with \citet{Niraula2026} that HAT-P-11A appears to currently be in a quiescent phase of its stellar cycle, our desire to combine these observations with earlier HST data necessarily requires us to consider the impacts of stellar activity. Therefore, our preferred atmospheric models are those which include stellar contamination. Ordinarily, one might be concerned about modelling observations from multiple stellar epochs with a single stellar contamination treatment. However, given the effective temperature of HAT-P-11A, the transit light source effect is unlikely to have a strong impact at the near-infrared wavelengths of NIRSpec/G395H \citep{Rackham2019}. Indeed, Figure \ref{fig:app_stellar_contam_contribution} shows that the retrieved stellar heterogeneity contribution only invokes a small wavelength-independent offset that does not spectroscopically impact the transit depths at NIRSpec/G395H wavelengths, and thus our NIRSpec/G395H based conclusions are robust (the detection of \ce{CO2} and lack of \ce{SO2}).   

However, as we are only able to place broader constraints on broader atmospheric scenarios with the inclusion of archival HST data, our atmospheric inference is dependent on the stellar contamination model we implement. %Clouds, stellar contamination and \ce{H2O} abundance all control the amplitude of spectral features below 1$\um$ and therefore impact the abundances of species with predominant infrared absorption.
For the weighted average transmission spectrum, our \texttt{POSEIDON} retrievals obtain a heterogeneity covering fraction of $26^{+13}_{-11}$\%, broadly consistent with results obtained by \citet{Niraula2026}, who used multi-component stellar spectra modelling of the HST WFC3/G102 and WFC3/G141 observations and found values ranging from 25--33\% depending on the set-up of the fits. However, while \citet{Niraula2026} obtain stellar heterogeneity temperatures significantly cooler than the photospheric temperature ($\Delta$T$\sim$1450\,K), our results find temperatures $\sim$200\,K hotter than the photosphere, consistent with faculae. 

The presence of these faculae is primarily driven by the HST STIS transmission data, which have lower transit depths towards bluer wavelengths, albeit with large uncertainties. We find no evidence for spots when testing a two-component stellar contamination model, but note that a spot contamination correction was applied to the HST data we use, presented in \citet{Chachan2019} (see also Section \ref{section:jwst+hst}). On the flipside, \citet{Niraula2026} were unable to obtain fits to the STIS stellar spectra due to the current limitations of stellar models for cooler stars, particularly towards bluer wavelengths. It is therefore possible that the stellar heterogeneity temperatures would be in better agreement with a more consistent set of observations used in the respective analyses. Future work combining the NIRSpec/G395H observations with NIRISS/SOSS data also taken during the quiescent epoch (GO-5924, PI D. Sing) may be able to better constrain the impact of stellar activity on HAT-P-11b's transmission spectrum.

\begin{figure*}
\begin{centering}
\includegraphics[width=\textwidth]{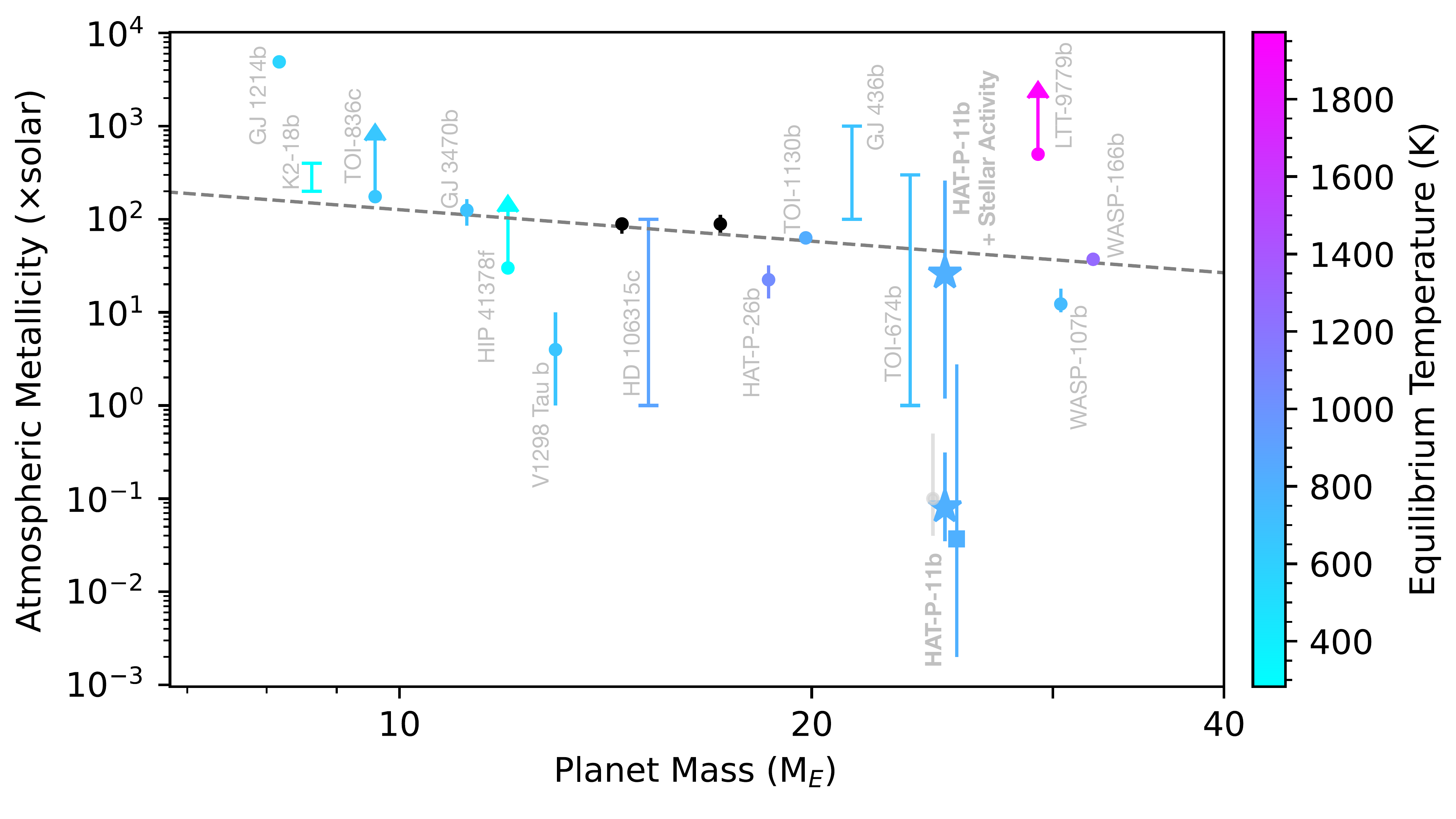}
\caption{Mass-metallicity diagram of exo-Neptunes with published metallicity values. Metallicity constraints are denoted as points with error bars, lower limits are denoted by the points with arrows, and ranges of plausible values are denoted by an error bar with end caps. Exoplanets are coloured according to their equilibrium temperature, while Neptune and Uranus are shown in black. We include the metallicity constraint from both the HAT-P-11b models for the HST+JWST data with and without stellar activity, (stars, as labelled), and the JWST-only model (square). The prior metallicity of HAT-P-11b as measured by HST and \textit{Spitzer} is plotted in grey \citep{Chachan2019}. The grey dashed line shows the trend derived from the Solar System gas giants. References: Uranus, \citet{Sromovsky2011}; Neptune, \citet{Karkoschka2011}; GJ~1214b, \citet{Ohno2025}; K2-18b, \citet{Lavvas2026}; TOI-836c, \citet{Wallack2024}; GJ~3470b, \citet{Beatty2024}; HIP~41378f, \citet{Alam2022}; V1298~Tau~b \citet{Barat2025}; HD~106315c, \citet{Kreidberg2022}; HAT-P-26b, Alderson et al. (in prep); TOI-1130b, \citet{Barat2026}; GJ~436b, \citet{Lothringer2018}; TOI-674b, \citet{Brande2022}; HAT-P-11b, \citet{Chachan2019}; WASP-166b, \citet{Mayo2025}; WASP-107b, \citet{Welbanks2024}; LTT-9779b, \citet{Ashtari2026}.
} 
\label{figure:mm_plot}   
\end{centering}
\end{figure*}

\subsection{Comparison to Previous Work}\label{section:met}

Figure \ref{fig:retrieval_metallicity} shows the retrieved metallicity ratios between visits, offset prescriptions, and stellar contamination. Although model- and visit-dependent, for most cases, we find sub-solar metallicities when stellar contamination is not included, in agreement with the results obtained from chemical equilibrium retrievals to the HST data presented in \citet{Chachan2019}, from which we obtained the HST spectra. Such low metallicities would place HAT-P-11b well below the mass-metallicity trend derived from the Solar System gas giants and would mark HAT-P-11b as an outlier amongst the exo-Neptune population with measured metallicity constraints (see Figure \ref{figure:mm_plot}).

With the inclusion of stellar activity, the retrieved metallicities are consistent with expectations from the Solar System mass-metallicity trend, although we find a wide range of permissible solutions -- the weighted average retrieval allows metallicities spanning 1--260$\times$\,solar (0.6--130$\times$\,stellar), with a median value of 26.18$\times$\,solar (13.12$\times$\,stellar). This value is consistent with that obtained from thermal and structural evolution models by \citet{Thorngren2016}, which predict a metallicity of 27$\times$\,stellar, and is consistent with formation models which predict a roughly stellar atmospheric C/O ratio and super-stellar metallicity \citep{Chatziastros2024}. This range of solutions is also in stronger agreement with \citet{Fraine2014}, who find a best-fitting atmospheric metallicity of 190$\times$\,solar. However, they rule out clouds above $\sim 1$\,mbar, in contrast with our retrieval findings where, although high-altitude clouds are not preferred, cloud decks extending down to $10^{-6}$ bar are allowed at 3-$\sigma$. High metallicity solutions are also found by \citet{Chachan2019} when including the \textit{Spitzer} 3.6 and 4.5\,\um points alongside HST, where a median metallicity of 109$\times$ solar is retrieved, although, like our findings, the 1-$\sigma$ metallicity range spans solutions from sub-solar values to 145$\times$ solar. They note that an offset of between 100-150 ppm would be needed to bring the \textit{Spitzer} data into agreement with their HST-only low metallicity retrieved spectra. We have shown in Figure \ref{figure:tspec_visit} that the NIRSpec/G395H and \textit{Spitzer} transit depths are in good agreement and our retrieved WFC3/G141 and G102 offsets fall within this range.

% \citet{Chachan2019} also fit micro-physical cloud models to the HST and \textit{Spitzer} data, finding both low (1$\times$ solar) and high (5$\times$ solar) atmospheres provide a good match to the observed spectrum, with the 1$\times$ solar atmosphere providing a better fit. 

% picaso - 

% stis sort of helps but is in different era so things are still complicated. look at figures 5 and 6.

% we very much agree with chachan when we don't include stellar activity in the retrievals, which they also didn't include although they say that they corrected their spectra for it. they also had chem eq models which we don't have and they didn't include the \textit{Spitzer} data.

%when we include stellar activity we get something much more inline with what would be predicted for an exo-neptune of this mass, albeit not super well constrained. this makes us agree more with the fraine paper whose best fit was 190x. they had an offset of 93ppm between g141 and \textit{Spitzer} to achieve which is very similar to the offset we have between g395 and g141. including the niriss soss and miri/lrs data may help to break the cloud/star/met degeneracy, but we leave a complete analysis of the 0.3-12um spectrum to future work. 

% MEHtallicity of HP11

\subsection{Equilibrium vs. Disequilibrium Chemistry}\label{section:chem}

%thinking the below goes in the discussion
Within the forward model exploration shown in Figure \ref{fig:picaso_deq}, the presence of SO$_2$ under anything greater than $\sim$10$\times$\,solar metallicity serves as a powerful diagnostic \citep[e.g.,][]{Tsai2023,Polman2023}. The lack of SO$_2$ allows us to rule out out-of-equilibrium models under reasonable cloud conditions for metallicities $\gtrsim$10$\times$\,solar. %The lack of a 4.05\,$\mu$m feature in our NIRSpec observations allows us to put an upper limit on \ce{SO2} across both our forward models and retrievals. 
We cannot conclusively determine whether a cloudy, lower metallicity ($\leq$10$\times$\,solar) atmosphere is in or out of equilibrium given the expected weak \ce{SO2} feature under such conditions, along with the varying allowed methane abundances that would further constrain the C/O ratio and whether active carbon disequilibrium chemistry were present. 

Comparing the forward model exploration to the free chemistry retrievals, the abundance constraints on the JWST-only retrievals are consistent with both the equilibrium and disequilibrium volume mixing ratios at mbar pressure levels as shown in Figure \ref{fig:picaso_deq} up to the 10$\times$\,solar scenario. Beyond this, the retrieved constraints on the \ce{SO2} once again allow us to rule out more elevated metallicity out-of-equilibrium scenarios. A similar picture emerges for the JWST+HST stellar contamination retrieval, in which the retrieved abundances are consistent with the volume mixing ratios for the closest matching forward model ($Z/Z_\odot=30\times$\,solar, C/O\,=\,0.7), with only the upper uncertainty on \ce{SO2} able to distinguish between the equilibrium and disequilibrium scenario.

%From the perspective of the retrievals, when considering the JWST data only, ch4 co and h2s are not consistent with chem eq, but they're not consistent with diseq either - we don't have the data to detect these species so their abundances are low. the forward models have higher cloud. (I am assuming the weighted average jwst only is 10s of times solar idk though)
%if we add in more data (HST) for better constraints the free retrievals with the full data + star agree with the 30x solar c/o=0.12 chem eq models within 1 sig apart from maybe the CO. which might be 2sig. but it's not so much that we are definitively saying this planet is NOT under diseq. just that we don't have the fidelity to distinguish between the two options as shown in panel 2 of figure \ref{fig:picaso_eq}

\subsection{HAT-P-11b in Context}

HAT-P-11b has long been defined by its status as an atmospheric outlier compared to the rest of the exo-Neptune population, but with our transmission spectrum results, can we still consider HAT-P-11b to be ``not your normal Neptune''? 

Figure \ref{figure:mm_plot} shows the mass-metallicity trend as derived from the Solar System giant planets \citep{Wong2004,Fletcher2009,Sromovsky2011,Karkoschka2011}, focused on the exo-Neptune regime ($8<$M$_\oplus<50$). Previous analyses of HAT-P-11b have suggested that its metallicity is a significant outlier compared to other exo-Neptunes \citep[][plotted in grey]{Chachan2019}, with a sub-solar metallicity far below that expected for a $\sim$25\,M$_\oplus$ planet. As discussed in Section \ref{section:met}, our results suggest that although we find solutions in which a sub-solar metallicity is still plausible, scenarios in which HAT-P-11b is consistent with the mass-metallicity trend are also allowed.  As our need to consider retrieval models both with and without stellar activity is driven by the need to include the earlier HST observations to constrain the \ce{H2O}, future work combining the NIRSpec/G395H data with NIRISS/SOSS observations also taken during the quiescent epoch (GO-5924, PI D. Sing) may be able to distinguish between these scenarios.

Should this higher metallicity be preferred, Figure \ref{figure:mm_plot} presents an exo-Neptune population which appears to have relatively little scatter compared to previous iterations which did not have the benefit of results from JWST \citep[see e.g.,][]{WakefordDalba2020}. However, there are, of course, caveats when considering an exoplanet mass-metallicity trend. The data presented in Figure \ref{figure:mm_plot} are obtained from a variety of analyses covering a variety of wavelength regions, and as such may not be directly comparable (i.e., some datasets do not cover 3--5\,$\mu$m and therefore cannot constrain carbon-bearing species; some analyses consider only chemical equilibrium models, some use free chemistry). The trend also considers metallicities compared to the solar value, rather than the stellar metallicity of each system. For HAT-P-11b in particular, this presents an added complication. HAT-P-11A is a metal-rich star ([M/H]=0.31, or approximately 2$\times$ the solar value), and so its metallicity relative to the stellar value is half that of the solar value, once again making it more of an outlier.  

Regardless of the metallicity, the atmosphere of HAT-P-11b remains intriguing for other reasons. Based on our retrieval and forward modelling, we see no evidence of \ce{SO2} or \ce{CS2}, with 3-$\sigma$ upper limits of $\log{X_{\mathrm{SO}_2}} < 3.89$ and $\log{X_{\mathrm{CS}_2}} < 2.14$ from our free chemistry retrievals. Both species are photochemical products which have been observed in exoplanets at similar temperatures and/or masses to HAT-P-11b (e.g., \ce{SO2}: \citealt{Beatty2024,Dyrek2024,Gressier2025}; \ce{CS2}: \citealt{Dai2026,Triantafillides2026,Zhang2026}). For \ce{SO2}, the range of equilibrium temperatures spanned by HAT-P-11b's eccentric orbit places it along the edge of the ``\ce{SO2} Shoreline" \citep{Crossfield2025}, such that, as shown by Figure \ref{fig:picaso_deq}, for higher metallicity scenarios \ce{SO2} should be detectable, but at metallicities $\lesssim$10$\times$\,solar, it should not. 

For \ce{CS2}, photochemical models have shown that at planetary equilibrium temperatures around $\lesssim$600--800\,K, \ce{CS2} should become the dominant observable sulphur photochemical product, provided there is sufficient \ce{CH4} for the pathway to be available \citep{zahnle09soot,moses24,mukherjee25,Triantafillides2026,yang26}. For our HST+JWST stellar contamination retrieval, the abundance of \ce{CH4} in HAT-P-11b's atmosphere (VMR $-4.74^{+0.91}_{-1.31}$) is comparable to those found in V1298\,Tau\,e (VMR $-4.85^{+0.54}_{-0.76}$, \citealt{Dai2026}) and WASP-80b (VMR $-4.2^{+0.5}_{-0.7}$, \citealt{Bell2023}); however, the extended lower bound for HAT-P-11b could allow for an abundance that would be insufficient for \ce{CS2} production. %Additionally, as the \ce{H2S} mixing ratio is lower than that of \ce{CH4} (albeit with wide uncertainties), the production of \ce{CS2} may be being throttled in favour of more oxidised sulphur products. 
V1298\,Tau\,e and WASP-80b also orbit significantly younger stars than HAT-P-11b ($<200$\,Myr compared to 4--12\,Gyr), so the reduced UV flux from HAT-P-11A may further be limiting \ce{CS2} production. %or the \ce{H2S} mixing ratio could be smaller than that of \ce{CH4}, throttling the production of \ce{CS2} in favour of more oxidised sulphur products. V1298\,Tau\,e and WASP-80b also orbit significantly younger stars than HAT-P-11b ($<200$\,Myr compared to 4--12\,Gyr), so the reduced UV flux from HAT-P-11A may also be limiting \ce{CS2} production.  
It is also possible that \ce{CS2} \textit{is} abundant in HAT-P-11b's atmosphere, but the data and uncertainties are not sensitive to the narrow 4.6\,$\mu$m feature. At 3$\times$ solar metallicity, our photochemical models predict that \ce{CS2} would dominate over \ce{SO2}, largely because the \ce{CH4} abundance becomes greater than that of \ce{H2S}, allowing for its production. The data quality, however, allows for a range of abundances of \ce{CS2}, precluding our ability to determine the chemical state of HAT-P-11~b's atmosphere on this basis.% --- unlike the situation at higher metallicities, where CO and \ce{CO2} sequester more of the carbon. 

In summary, although we see no evidence of sulphur photochemistry, we cannot robustly determine whether the atmosphere is in equilibrium given our retrieval constraints and the range of allowed metallicities. Furthermore, though we do not detect \ce{SO2} or \ce{CS2} in our 2.8--5\,$\mu$m NIRSpec observations, \ce{SO2} and \ce{CS2} have prominent features at $\sim$8\,$\mu$m and $\sim$6.7\,$\mu$m respectively, and so may be detectable in MIRI/LRS observations of this target (GO-2950, PI R. Waters).  

%Finally, it is important to consider scale height. Among the earliest discovered exo-Neptunes, HAT-P-11b has one of the  

%hp11 is a high gravity neptune compared to most on plot 10, which has implication for mixing, and may impact the metallicity. people should endevour to look at more high gravity planets. 

%%%%%%%%%%%%%%%%%%%%%%%%%%%%%%%%%%%%%%%%%%%%%%%%%%%%%%%%%%%

\section{Conclusions}
\label{section:conclusions}

We have presented two JWST NIRSpec/G395H observations of the exo-Neptune HAT-P-11b, to obtain its 2.8--5\,$\mu$m transmission spectrum and explore the carbon inventory of its atmosphere for the first time. We conduct \poseidon free chemistry retrievals on both our NIRSpec/G395H spectrum alone and combined with archival HST STIS and WFC3 observations, alongside a forward model exploration with thermochemical equilibrium \picaso models and disequilibrium \texttt{KINETICS} models. Our key findings and conclusions are detailed below: %We produce reductions of each visit with three independent pipelines, \jedi, \exotedrf and \eureka, 

%We interpret the transmission spectrum with \poseidon free retrievals and \texttt{PIACOS} and \textttt{KINETICS} forward models.  

%Although results not constraining, probably more 'accurate' because we have nir wls with we explored better bc we have big range of chemical species opacities in this zone

\begin{itemize}
    %\item Using 11 sectors of TESS data, we refine the orbital properties of HAT-P-11b.
    \item We see no evidence of star spot crossings in the NIRSpec/G395H light curves, consistent with prior evidence from TESS photometry and $S$-index observations that HAT-P-11A is in a quiescent epoch.
    \item We obtain a median transit depth uncertainty of 50\,ppm in bins 30 pixels wide. Our \jedi, \exotedrf, and \eureka reductions are consistent within error bars.% for the same visit., but we find slightly different morphologies between the visits, with a larger feature at 4.4\,$\mu$m for Visit 1 than Visit 2. 
    \item With NIRSpec/G395H alone, our \poseidon free chemistry retrievals are unable to accurately constrain the atmospheric composition of HAT-P-11b. Variations in the \ce{CO2} abundance are found between the two visits, leading to inconsistent metallicity constraints. A physical driver behind this difference is difficult to ascertain. Visit 1 allows atmospheric metallicities spanning sub-solar to solar values due to its lower retrieved \ce{CO2} abundance, whilst Visit 2 allows super-solar metallicities.
    \item When combining our NIRSpec/G395H data with prior HST STIS and WFC3 observations to model the 0.3--5\,\um transmission spectrum, our free chemistry retrievals are more constraining. We find strong evidence for \ce{CO2} ($\ln{B} = 22.78$) and \ce{H2O} ($\ln{B} = 7.89$), but only weak evidence for \ce{CH4} ($\ln{B} = 1.98$) for the weighted average transmission spectrum. We see no evidence of \ce{SO2} or \ce{CS2} in the free chemistry retrievals.
    \item Our equilibrium forward model exploration with \picaso strongly favors ($\Delta$BIC$\geq6$) cloudy, low-metallicity ($<50\times$\,solar) atmospheres over cloud-free high-metallicity atmospheres. 
    \item \texttt{KINETICS}+\picaso models rule out the presence of sulphur photochemistry in atmospheres $\lesssim$10$\times$\,solar due to the lack of a 4.05\,\um \ce{SO2} feature in our NIRSpec observations. In lower metallicity ($<$10$\times$\,solar) atmospheres, the \texttt{KINETICS}+\picaso models show abundant \ce{CS2}, however, the data at the 4.6 $\mu$m \ce{CS2} feature cannot constrain or rule out its presence. We therefore cannot distinguish between equilibrium and disequilibrium scenarios under these conditions.
    \item Our free retrieval constraints cannot distinguish between the individual equilibrium and disequilibrium molecular abundances of the forward models for most scenarios.
    \item A range of possible atmospheric metallicities emerge from each of our modelling efforts. From our free chemistry retrievals with stellar contamination on the 0.3--5\,\um weighted average spectrum, the retrieved metallicity agrees with the Solar System mass-metallicity trend, spanning 1 to 260$\times$ solar. Without stellar contamination, we find a sub-solar metallicity atmosphere in agreement with the analysis of the panchromatic HST transmission spectrum presented in \citet{Chachan2019}. Neither result favors significant cloud opacity at NIRSpec/G395H wavelengths. 
\end{itemize}
Collectively, our results show that though HAT-P-11b may not be such a significant mass-metallicity outlier as previously thought, its lack of obvious sulphur or other photochemistry and the evolving stellar environment still present a deeply intriguing system. Future work combining existing NIRISS/SOSS (GO 5924, PI D. Sing) and MIRI/LRS (GO 2950, PI R. Waters) observations also taken during the current quiescent may be able to break the cloud-metallicity-stellar activity degeneracies we observe and uncover more of HAT-P-11b's atmospheric secrets. \\

%%%%%%%%%%%%%%%%%%%%%%%%%%%%%%%%%%%%%%%%%%%%%%%%%%%%%%%%%%%

%\linebreak

%\begin{acknowledgements} 
% comments that helped improve the quality and clarity of this paper.

\noindent The data products for this manuscript can be found at the following Zenodo repository: 10.5281/zenodo.25250821.
We thank the anonymous referee for their detailed review.
We thank Yayaati Chachan for highlighting the reasoning behind the difference in argument of periastron values between different works. We also thank Dan Huber, Ben Rackham for their advice concerning stellar activity within the TESS data, and Heather Knutson and Leonardo dos Santos for further useful discussion regarding previous observations of this system. SEM thanks C.A.~Moran for consultation on how to best present chemical spaghetti. 
This work is based on observations made with the NASA/ESA/CSA James Webb Space Telescope. The data were obtained from the Mikulski Archive for Space Telescopes at the Space Telescope Science Institute, which is operated by the Association of Universities for Research in Astronomy, Inc., under NASA contract NAS 5-03127 for JWST. These observations are associated with program \#4105. Support for US investigators in program \#4105 was provided by NASA through a grant from the Space Telescope Science Institute, which is operated by the Association of Universities for Research in Astronomy, Inc., under NASA contract NAS5-03127.
L.A. is supported by the Klarman Fellowship.
C.F is funded by the University of Bristol PhD scholarship fund.
H.R.W. was funded by UK Research and Innovation (UKRI) under the UK government’s Horizon Europe funding guarantee [grant number EP/Y006313/1]. J.M. acknowledges support from NASA Exoplanets Research Program grant 80NSSC23K0281
This research made use of the NASA Exoplanet Archive, which is operated by the California Institute of Technology, under contract with the National Aeronautics and Space Administration under the Exoplanet Exploration Program.

Co-Author contributions are as follows: L.A. and C.F. led the original proposal, analysis, and the writing of this work. 
S.S.L. produced the TESS orbital fits with contributions from L.A. 
L.A., E.M.A., and M.C.R. provided data reductions of the JWST data. 
C.F. led the retrieval analysis with contributions from H.R.W. 
S.E.M. produced the PICASO forward models and conducted forward model analysis and interpretation. J.M. provided the KINETICS modelling. 
All authors contributed to the writing and editing of this manuscript. 

%\end{acknowledgements}

\software{\texttt{astropy} \citep{Astropy2013, astropy, AstropyCollaboration2022}, \texttt{batman} \citep{Kreidberg2015}, 
\texttt{dynesty} \citep{Speagle2020}, \texttt{emcee} \citep{Foreman-Mackey2013}, \texttt{Eureka!} \citep{Bell2022},  \texttt{ExoTiC-JEDI} \citep{Alderson2022JEDI}, \texttt{ExoTiC-LD} \citep{Grant2024}, \texttt{ExoTEDRF} \citep{radica_exotedrf_2024}, \texttt{KINETICS} \citep{allen81,yung84,Moses2011}, \texttt{Matplotlib} \citep{matplotlib},  \texttt{NumPy} \citep{numpy}, \texttt{pandas} \citep{pandas}, \texttt{PICASO} \citep{Mang2026}, \texttt{POSEIDON} \citep{MacDonald2017,MacDonald2023}, \texttt{photochem} \citep{Wogan2023}, \texttt{PyMultiNest} \citep{Feroz2008,Feroz2009,Buchner2014,Feroz2019},\texttt{scipy} \citep{scipy}, STScI JWST Calibration Pipeline \citep{Bushouse2022}, \texttt{xarray} \citep{xarray}} 

\facilities{JWST (NIRSpec)} The JWST data presented in this paper were obtained from the Mikulski Archive for Space Telescopes (MAST) at the Space Telescope Science Institute. The specific observations analyzed can be accessed via DOI: 10.17909/fg16-9s80.

\bibliography{refs}{}
\bibliographystyle{aasjournal}

%\newpage

\appendix

\renewcommand\thefigure{\thesection.\arabic{figure}}  
\renewcommand\thetable{\thesection.\arabic{table}}  

\section{Comparison Between Visits}

\begin{figure*}
\begin{centering}
\includegraphics[width=\textwidth]{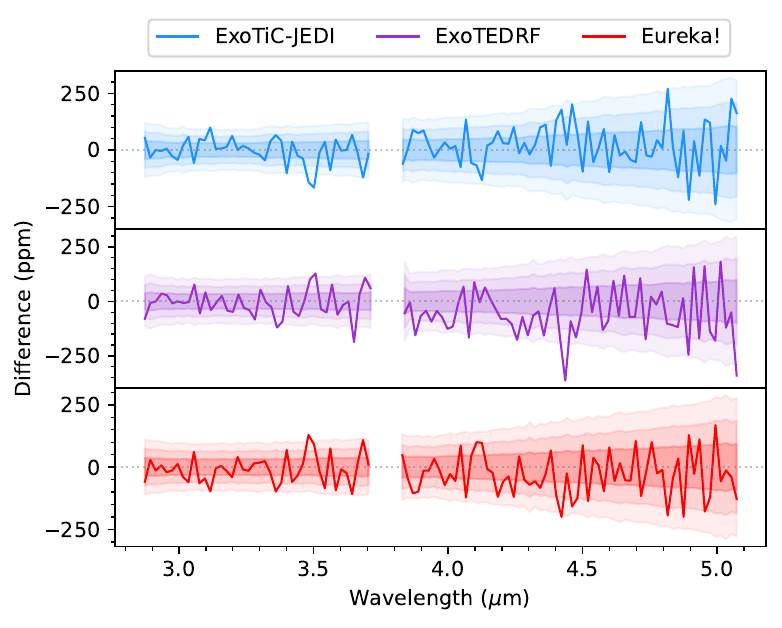}
\caption{Top: Residuals between \jedi Visit 1 \& 2. The 1-, 2-, and 3-$\sigma$ median transit depth uncertainty is shown by the shaded regions. Middle: The same as the top panel, but for \exotedrf. Bottom: The same as the top panel, but for \eureka.
} 
\label{figure:tspec_reductions_comp}   
\end{centering}
\end{figure*} 

\section{Additional Atmospheric Retrieval Materials}

\begin{figure*}
    \centering
    \includegraphics[width=0.7\linewidth]{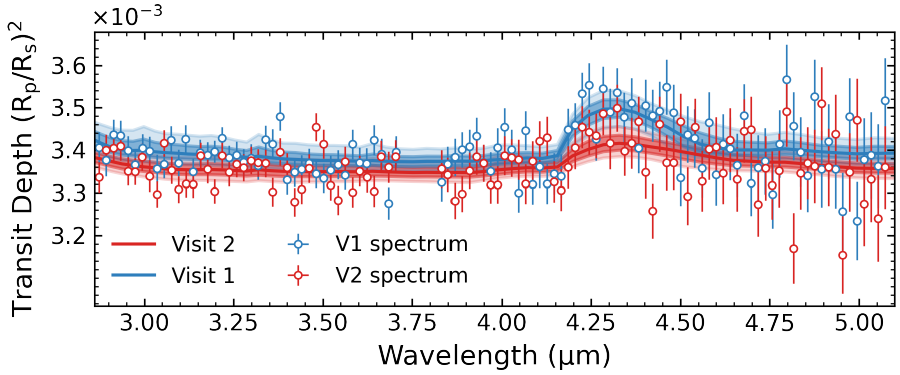}
    \caption{Retrievals on the JWST NIRSpec/G395H visits only. Median retrieved spectra are plotted in the solid lines with 1 and 2-$\sigma$ confidence intervals shown as shaded regions for Visit 1 (blue) and Visit 2 (red). The Visit 1 (blue) and Visit 2 (red) observations are overplotted, with the median retrieved offset for NRS1 applied to each visit (17 ppm for Visit 1 and 37 ppm for Visit 2.}
    \label{fig:app_jwst_only}
\end{figure*}

\begin{figure*}
    \centering
    \includegraphics[width=\linewidth]{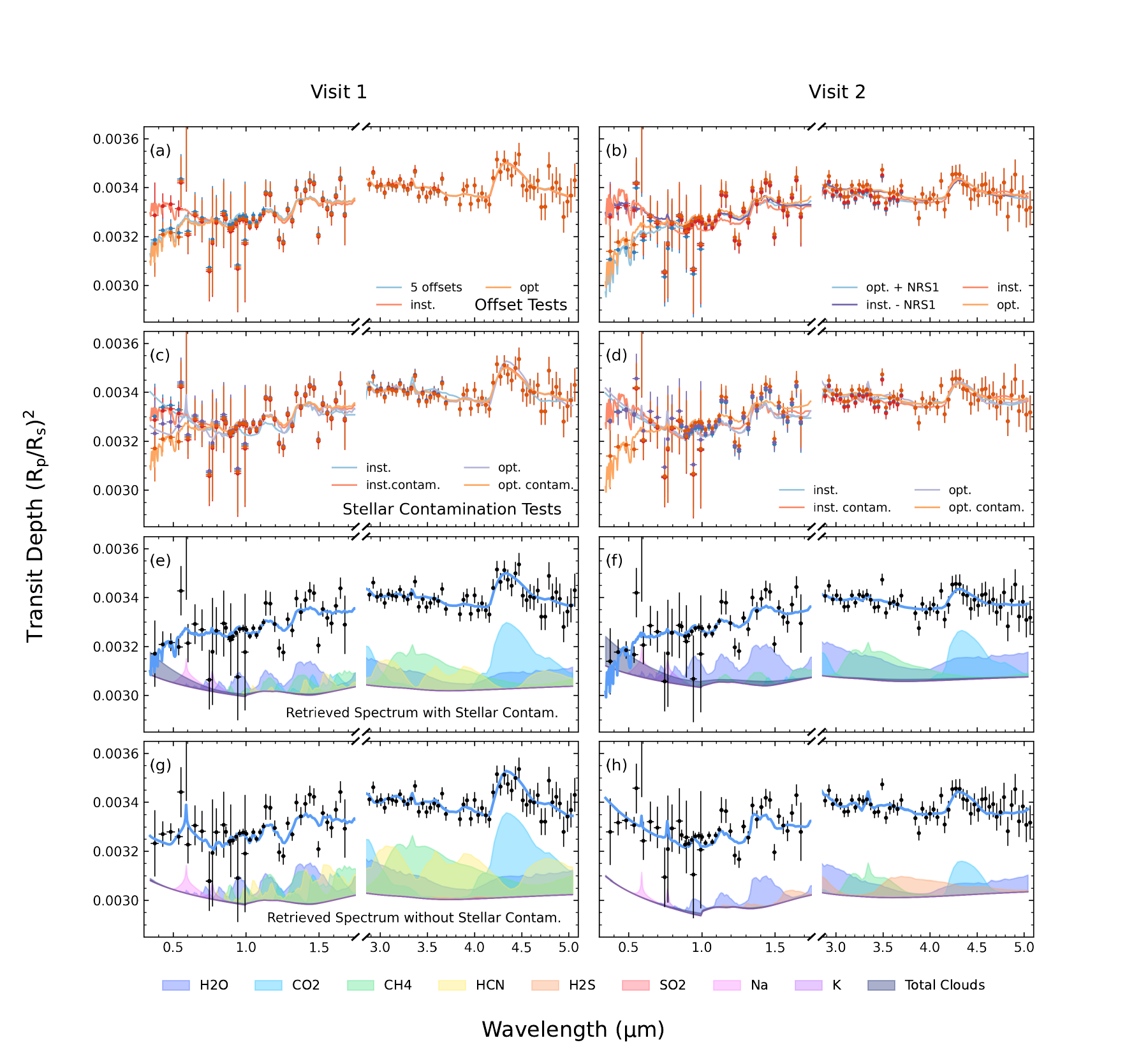}
    \caption{Median spectra from the Visit 1 and 2 free chemistry retrieval tests. Plots (a) and (b) show the spectra from the offset tests, where for Visit 1, we test a 5 offset model where all instruments are offset (blue), the `optimised' (opt.) offset model (orange) and the `instrumental' (inst.) offset model (red). For Visit 2, additional set-ups were tested, with NRS1 added as an offset to the opt. model (blue) and removed from the 'inst.' model (purple). For details on the offset models, see Section \ref{section:hst+jwst_retrievals}.
    Plots (c) and (d) show the retrieved spectra for the opt. and inst. offset models, with (inst., red; opt., orange) and without stellar contamination (inst., blue; opt., purple).
    % Plots (e) and (f) show the impact of stellar contamination on the retrieved atmosphere for the opt. offset model. The blue spectrum shows the median spectrum without stellar contamination. The dashed orange model shows the median spectrum with stellar contamination and the light orange model is the same atmosphere without the stellar contamination component.
    Plots (e) and (f) show the median retrieved opt. offset spectra with stellar contamination with the contributions of clouds and key species shown below. Plots (g) and (h) show the same, for the model without stellar contamination.
    }
    
    \label{fig:app_retrieval_tests_spectra}
\end{figure*}

\begin{figure*}
    \centering
    \includegraphics[width=0.8\linewidth]{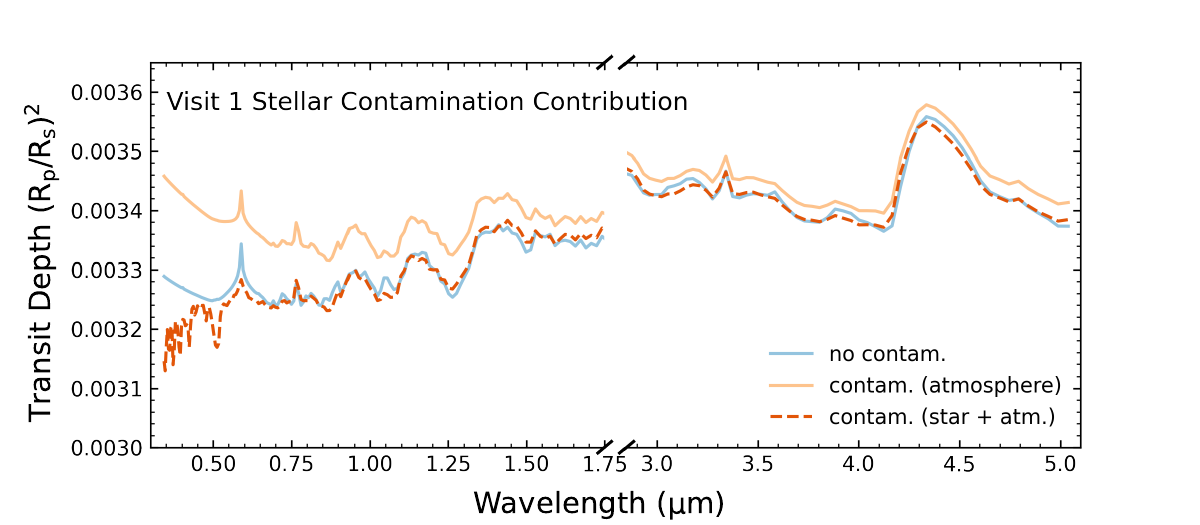}
    \caption{
    The impact of stellar contamination on the retrieved atmosphere for the opt. offset model for Visit 1. The blue spectrum shows the median spectrum without stellar contamination. The dashed orange model shows the median spectrum with stellar contamination and the light orange model is the same atmosphere without the stellar contamination component.
    }
    
    \label{fig:app_stellar_contam_contribution}
\end{figure*}

\begin{figure*}
    \centering
    \includegraphics[width=\linewidth]{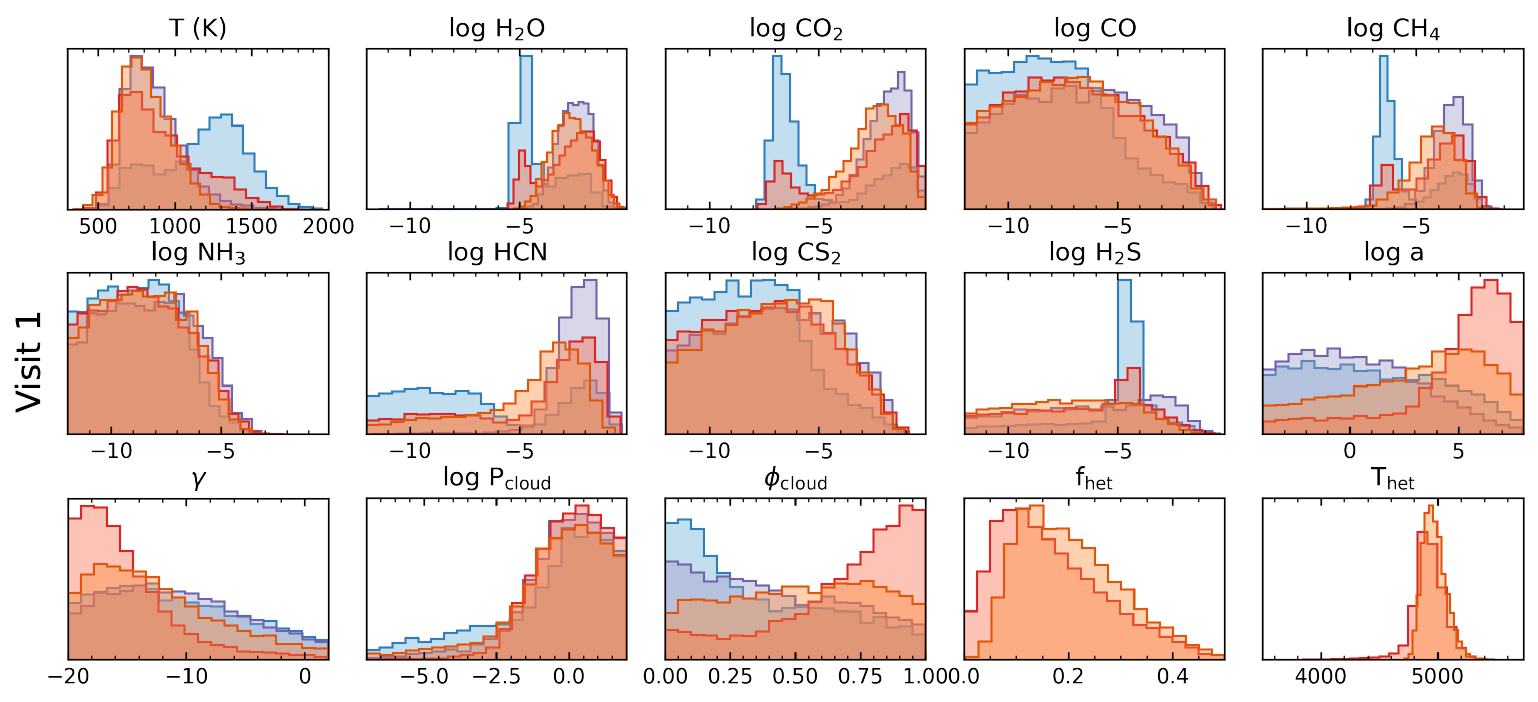}
    \rule{\textwidth}{0.5pt}
    \includegraphics[width=\linewidth]{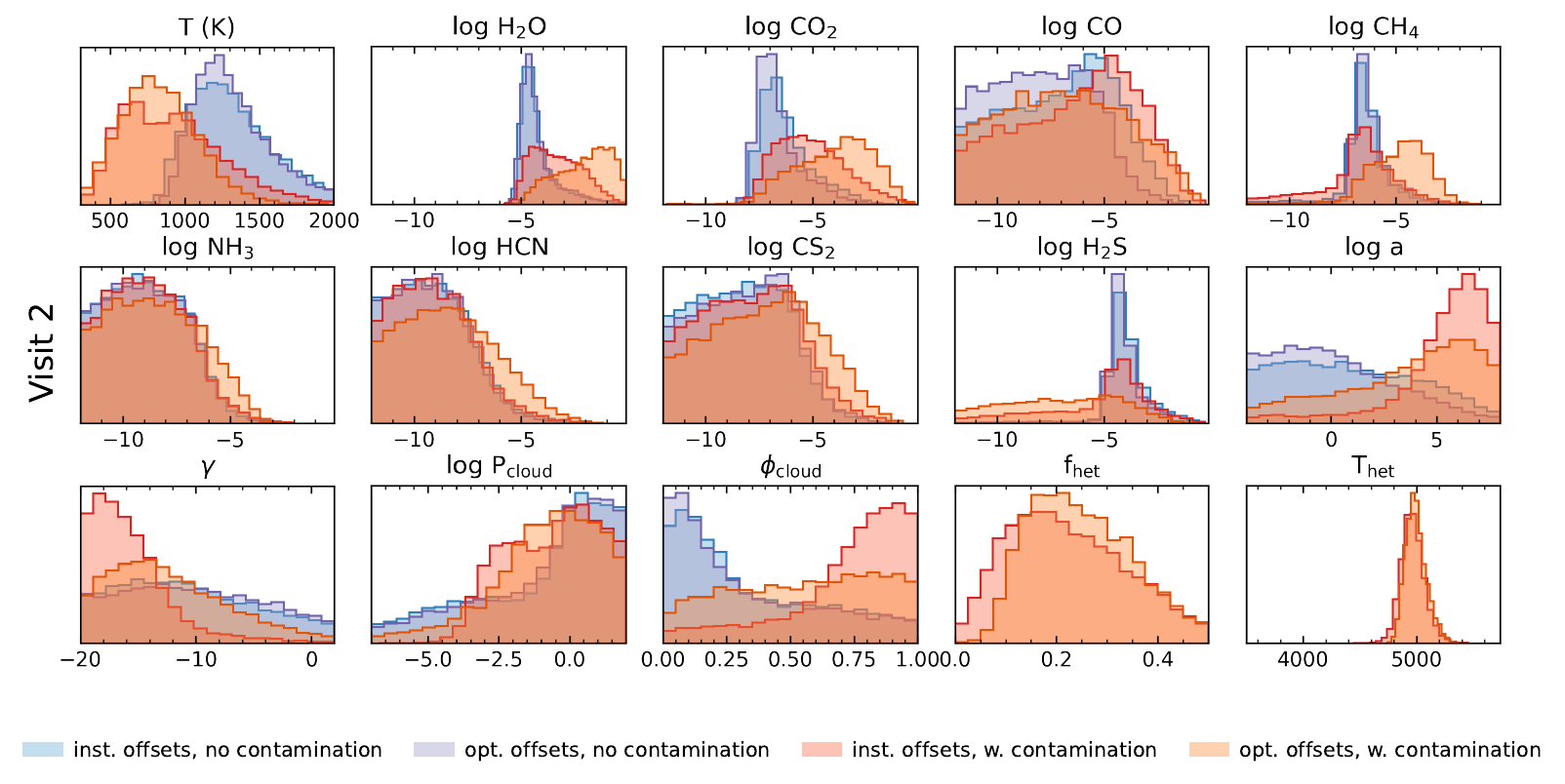}
    \caption{Probability density histograms testing different model set-ups for the free chemistry \poseidon retrievals on the the HST STIS+WFC3 and JWST NIRSpec/G395H spectra for Visits 1 and 2. We display models with `instrumental' and `optimised' offsets (see section \ref{section:hst+jwst_retrievals} for details) and models with and without stellar contamination. A subset of the full model parameters are presented here. The full posterior distributions can be found in the accompanying Zenodo.} 
    \label{fig:app_retrieval_tests_histograms}
\end{figure*}

% making results tables, will move where appropriate :) 
\begin{table}
\caption{Atmospheric retrieval results for the JWST NIRSpec/G395H 30-pixel spectra: The retrieved median values and 1-$\sigma$ errors of all parameters in our \poseidon free chemistry retrievals. The retrieved planetary gravity, $\log{g}$ is reported in cgs units and the cloud pressure level, $\log{P_\mathrm{cloud}}$ in bar. The species abundances are reported as volume mixing ratios (VMRs) and the NRS1 offset, $\delta_\mathrm{rel, NRS1}$, is measured in parts per million (ppm), where positive values lower the transit depth of the spectrum. Metallicity and C/O are derived quantities from the retrieved species abundances, where the metallicity is reported relative to solar ($Z/Z_\odot$) and stellar ($Z/Z_*$) values. We defined the metallicity of HAT-P-11A as [Fe/H] = 0.31 \citep{Southworth2011,Basilicata2024} to convert between solar and stellar values. For model comparison, we report the model evidence $\ln{\mathcal{Z}}$, $\chi^2_\nu$
and degrees of freedom (d.o.f). Reported uncertainties are the 1-$\sigma$ / 16th and 84th percentiles.}
\label{tab:jwst_retrieval_results}
\setlength{\tabcolsep}{2pt}
\centering
\begin{tabular}{l|ccc}
\toprule 
& Visit 1  & Visit 2  & Weighted Average  \\ 
\midrule
$R_p$ ($R_{\rm J}$) & $0.424^{+0.002}_{-0.003}$ & $0.425^{+0.002}_{-0.003}$ & $0.424^{+0.002}_{-0.003}$\\
$\log{g}$ & $3.35^{+0.18}_{-0.14}$ & $3.78^{+0.25}_{-0.26}$ & $3.38^{+0.17}_{-0.14}$\\
$T$ (K) & $662^{+203}_{-154}$ & $818^{+391}_{-268}$ & $619^{+173}_{-128}$\\
$\log{P_{\rm cloud}}$ & $-1.13^{+2.02}_{-2.77}$ & $-2.00^{+2.36}_{-2.45}$ & $-1.35^{+2.15}_{-2.17}$\\
$\phi_{\rm cloud}$ & $0.37^{+0.35}_{-0.24}$ & $0.46^{+0.32}_{-0.28}$ & $0.40^{+0.34}_{-0.25}$\\

\midrule
$\delta_\mathrm{rel}$ NRS1 (ppm) & $17^{+11}_{-12}$ & $37^{+11}_{-11}$ & $28^{+8}_{-8}$\\

\midrule
$\log{X}_\mathrm{H_2O}$ & $-7.45^{+2.98}_{-2.93}$ &  $-7.35^{+3.20}_{-2.89}$ & $-7.54^{+2.65}_{-2.81}$ \\
$\log{X}_\mathrm{CO}$ & $-8.36^{+2.34}_{-2.39}$ & $-7.05^{+5.16}_{-4.58}$ & $-8.44^{+2.36}_{-2.30}$\\ 
$\log{X}_\mathrm{CO_2}$ & $-4.83^{+1.71}_{-1.30}$ & $-2.75^{+1.48}_{-3.40}$ & $-4.82^{+1.89}_{-1.36}$\\
$\log{X}_\mathrm{CH_4}$ & $-9.28^{+1.91}_{-1.78}$ & $-8.05^{+3.91}_{-3.65}$ & $-9.21^{+1.77}_{-1.80}$\\ 
$\log{X}_\mathrm{NH_3}$ & $-8.28^{+2.45}_{-2.43}$ & $-8.40^{+5.02}_{-3.36}$ & $-8.89^{+2.22}_{-2.02}$\\ 
$\log{X}_\mathrm{HCN}$ & $-9.28^{+1.98}_{-1.78}$ & $-8.82^{+4.49}_{-2.96}$ & $-9.65^{+1.62}_{-1.53}$\\ 
$\log{X}_\mathrm{H_2S}$ & $-8.43^{+2.39}_{-2.36}$ & $-7.59^{+4.92}_{-4.11}$ & $-8.50^{+2.36}_{-2.30}$\\ 
$\log{X}_\mathrm{CS_2}$ &  $-8.98^{+2.02}_{-1.93}$ & $-8.28^{+4.92}_{-3.47}$ & $-9.06^{+1.83}_{-1.91}$\\ 
$\log{X}_\mathrm{SO_2}$ & $-9.07^{+1.81}_{-1.82}$ & $-7.77^{+4.77}_{-3.89}$ & $ -8.99^{+1.76}_{-1.88}$\\ 

\midrule
$Z/Z_\odot$ & $0.042^{+2.10}_{-0.039}$ & $5.25^{+40.46}_{-5.09}$ & $0.037^{+2.72}_{-0.035}$ \\
$Z/Z_*$ & $0.021^{+1.05}_{-0.012}$ & $2.63^{+20.28}_{-2.55}$ & $0.019^{+1.36}_{-0.018}$ \\
C/O & $0.50^{+0.03}_{-0.14}$ & $0.50^{+0.05}_{-0.03}$ & $0.50^{+0.02}_{-0.08}$\\

\midrule
d.o.f. & 91 & 91 & 91 \\
$\chi^2_\nu$ & 1.28 & 1.04 & 1.21 \\
$\ln{\mathcal{Z}}$ & 890.14 & 881.39 & 918.02\\
% BIC & -1745.02 & -1722.37   \\
% AIC & -1784.97 & -1762.32 & \\
% BPICS & -1778.09 & -1755.64 &  \\
\end{tabular}
\end{table}

% making results tables, will move where appropriate :) 
\begin{table}
\caption{Atmospheric retrieval results for the combined HST STIS+WFC3 and JWST NIRSpec/G395H spectra: The retrieved median values 1-$\sigma$ errors of all parameters in our \poseidon free chemistry retrievals. The %retrieved planetary gravity, $\log{g}$ is reported in cgs units and the 
cloud pressure level, $\log{P_\mathrm{cloud}}$ in bar. 
The species abundances are reported as volume mixing ratios (VMRs) and offsets, $\delta_\mathrm{rel}$, are measured in parts per million (pppm) relative to NRS2, where positive values lower the transit depth of the spectrum. Metallicity and C/O are derived quantities from the retrieved species abundances, where the metallicity is reported relative to solar ($Z/Z_\odot$) and stellar ($Z/Z_*$) values. We defined the metallicity of HAT-P-11A as [Fe/H] = 0.31 \citep{Southworth2011,Basilicata2024}. %to convert between solar and stellar values. 
For model comparison, we report the model evidence $\ln{\mathcal{Z}}$, $\chi^2_\nu$
degrees of freedom (d.o.f) and Bayes factors ($\ln{B}$) for \ce{H2O}, \ce{CO2} and \ce{CH4} 
for the weighted average spectrum. % are also reported.
Reported uncertainties are the 1-$\sigma$ / 16th and 84th percentiles.}
\label{tab:jwst_hst_retrieval_result}
\setlength{\tabcolsep}{1pt}
\centering
\begin{tabular}{l|cccc|cccc|cc}
\toprule 
\multicolumn{1}{c}{} &
\multicolumn{4}{c}{Visit 1} &
\multicolumn{4}{c}{Visit 2} &
\multicolumn{2}{c}{Weighted Average} \\
\midrule
Offsets & inst. & inst.  & opt.   & opt. & inst.  & inst.  & opt.  & opt.  & opt. & opt. \\
Contam. & 1 comp. & - & 1 comp. & - & 1 comp. & - & 1 comp. & - & 1 comp. & - \\ 
\midrule
$R_p$ ($R_{\rm J}$) & $0.418^{+0.004}_{-0.004}$ & $0.415^{+0.003}_{-0.003}$ & $0.421^{+0.003}_{-0.003}$ & $0.415^{+0.002}_{-0.002}$ & $0.419^{+0.004}_{-0.005}$& $0.414^{+0.003}_{-0.003}$ & $0.424^{+0.002}_{-0.003}$ & $0.414^{+0.002}_{-0.003}$ & $0.426^{+0.002}_{-0.002}$ & $0.416^{+0.002}_{-0.003}$  \\
$\log{g}$ (cgs)& $3.30^{+0.18}_{-0.50}$ & $3.32^{+0.13}_{-0.19}$ & $3.40^{+0.15}_{-0.34}$ & $3.24^{+0.21}_{-0.47}$ & $3.34^{+0.27}_{-0.27}$ & $3.40^{+0.21}_{-0.16}$ & $3.43^{+0.19}_{-0.29}$ & $3.39^{+0.19}_{-0.15}$ & $3.34^{+0.18}_{-0.40}$ & $3.38^{+0.11}_{-0.10}$  \\
$T$ (K) & $846^{+353}_{-182}$ & $1221^{+232}_{-400}$ & $794^{+189}_{-142}$ & $834^{+201}_{-141}$ & $882^{+379}_{-296}$ & $1277^{+320}_{-233}$ & $816^{+273}_{-238}$ & $1273^{+295}_{-196}$ & $619^{+161}_{-125}$  & $1149^{+199}_{-161}$\\
$\log{a}$ & $5.69^{+1.47}_{-3.22}$ & $0.86^{+3.91}_{-3.28}$ & $3.5^{+2.7}_{-4.3}$ & $0.2^{+3.3}_{-2.7}$ & $5.88^{+1.32}_{-2.26}$ & $0.69^{+3.92}_{-3.16}$ & $4.2^{+2.4}_{-4.5}$ & $-0.2^{+3.5}_{-2.6}$ & $4.8^{+2.1}_{-4.3}$ & $-0.1^{+3.7}_{-2.6}$   \\
$\gamma$ & $-16.2^{+4.5}_{-2.5}$ & $-11.6^{+7.4}_{-5.5}$& $-13.4^{+6.6}_{-4.3}$ & $-11.3^{+6.7}_ {-5.4}$ & $-16.4^{+3.5}_{-2.4}$ & $-11.3^{+7.1}_{-5.6}$ & $-13.1^{+6.2}_{-4.3}$ & $-10.6^{+7.3}_{-6.1}$ & $-13.7^{+6.0}_{-3.9}$ & $-10.7^{+7.6}_{-6.3}$ \\
$\log{P_{\rm cloud}}$ & $0.17^{+1.18}_{-1.34}$ & $-0.07^{+1.36}_{-3.01}$ & $-0.09^{+1.34}_{-1.71}$ & $0.05^{+1.23}_{-1.49}$ & $-0.44^{+1.56}_{-2.06}$ & $-0.13^{+1.44}_{-3.68}$ & $-0.58^{+1.62}_{-2.02}$ & $-0.17^{+1.46}_{-3.37}$ & $-0.59^{+1.66}_{-1.80}$ & $-0.18^{+1.50}_{-4.06}$  \\
$\phi_{\rm cloud}$ & $0.76^{+0.17}_{-0.35}$ & $0.29^{+0.42}_{-0.21}$ & $0.53^{+0.31}_{-0.34}$ & $0.39^{+0.37}_{-0.28}$ & $0.79^{+0.14}_{-0.28}$ & $0.25^{+0.45}_{-0.18}$ & $0.57^{+0.29}_{-0.36}$ & $0.23^{+0.44}_{-0.17}$ & $0.64^{+0.25}_{-0.36}$ & $0.21^{+0.44}_{-0.15}$ \\
\midrule
%$\delta_\mathrm{rel}$ (ppm)\\
$\delta_\mathrm{rel}$ G430 &$64^{+46}_{-43}$ & $50^{+43}_{-36}$ & $179^{+52}_{-58}$ & $117^{+38}_{-40}$ & $70^{+50}_{-50}$ & $66^{+35}_{-35}$ & $210^{+55}_{-59}$ & $70^{+39}_{-36}$ & $205^{+53}_{-55}$ & $51^{+34}_{-35}$ \\
$\delta_\mathrm{rel}$ G750 & $64^{+46}_{-43}$ & $50^{+43}_{-36}$ & $57^{+42}_{-44}$ & $43^{+42}_{-44}$ & $70^{+50}_{-50}$ & $66^{+35}_{-35}$ & $64^{+40}_{-41}$ & $27^{+41}_{-44}$ & $53^{+40}_{-39}$  & $4^{+42}_{-44}$ \\
$\delta_\mathrm{rel}$ G102 & $107^{+19}_{-20}$ & $104^{+19}_{-20}$ & $102^{+18}_{-20}$ & $98^{+17}_{-17}$ & $111^{+21}_{-20}$ & $118^{+22}_{-21}$  & $97^{+16}_{-16}$ & $111^{+22}_{-25}$ & $84^{+15}_{-15}$ & $89^{+19}_{-19}$  \\
$\delta_\mathrm{rel}$ G141 & $107^{+19}_{-20}$ & $104^{+19}_{-20}$ & $102^{+18}_{-20}$ & $98^{+17}_{-17}$ &  $111^{+21}_{-20}$ & $118^{+22}_{-21}$ & $97^{+16}_{-16}$ & $111^{+22}_{-25}$ & $84^{+15}_{-15}$ & $89^{+19}_{-19}$  \\
$\delta_\mathrm{rel}$ NRS1 & $-3^{+12}_{-13}$ & $-7^{+15}_{-17}$ & - & - & $23^{+16}_{-15}$ & $20^{+18}_{-16}$ & - & - & - & -  \\

\midrule
$f_{\rm het}$ & $0.15^{+0.13}_{-0.08}$ & - & $0.19^{+0.12}_{-0.08}$ & - & $0.21^{+0.14}_{-0.11}$ & - & $0.24^{+0.12}_{-0.09}$ & - & $0.26^{+0.13}_{-0.11}$ & -    \\
$T_{\rm het}$ (K) & $4921^{+122}_{-102}$ & - & $4963^{+113}_{-86}$ & - & $4961^{+104}_{-94}$ & - & $4987^{+103}_{-83}$ & - & $4987^{+108}_{-75}$ & -  \\
$T_{\rm phot}$(K) & $4787^{+43}_{-46}$& - & $4787^{+41}_{-42}$ & - & $4789^{+43}_{-45}$ & -  & $4789^{+42}_{-43}$ & - & $4790^{+40}_{-42}$ & - \\

\midrule
$\log{X}_\mathrm{H_2O}$ & $-2.53^{+1.02}_{-1.95}$ & $-4.57^{+2.10}_{-0.46}$ & $-2.62^{+0.97}_{-0.94}$ & $-2.42^{+0.76}_{-0.81}$ & $-3.39^{+1.36}_{-1.13}$ & $-4.49^{+0.91}_{-0.42}$ & $-1.91^{+1.11}_{-1.66}$ & $-4.49^{+1.02}_{-0.41}$ & $-1.74^{+0.99}_{-1.28}$ & $-4.42^{+0.60}_{-0.39}$    \\
$\log{X}_\mathrm{CO}$ & $-7.21^{+3.35}_{-2.97}$ & $-8.13^{+2.75}_{-2.54}$ & $-7.08^{+3.11}_{-3.11}$ & $-6.79^{+3.24}_{-3.24}$ & $-5.89^{+2.49}_{-3.73}$ & $-6.85^{+2.42}_{-3.25}$ & $-6.88^{+3.20}_{-3.19}$ & $-7.95^{+2.50}_{-2.63}$ & $-7.42^{+3.03}_{-2.88}$ & $-8.35^{+2.36}_{-2.43}$   \\ 
$\log{X}_\mathrm{CO_2}$  & $-2.21^{+1.31}_{-3.80}$ & $-6.15^{+4.67}_{-0.79}$ & $-2.34^{+1.12}_{-1.38}$ & $-1.71^{+0.84}_{-1.10}$ & $-5.23^{+1.80}_{-1.49}$ & $ -6.53^{+1.47}_{-0.78}$ & $-3.78^{+1.55}_{-2.13}$ & $-6.88^{+1.23}_{-0.63}$ & $-2.48^{+1.15}_{-1.66}$  & $-6.36^{+0.82}_{-0.50}$  \\
$\log{X}_\mathrm{CH_4}$ & $-3.87^{+1.01}_{-2.34}$ & $-6.09^{+2.86}_{-0.51}$ & $-4.15^{+0.91}_{-1.15}$ & $-3.34^{+0.66}_{-0.78}$ & $-6.56^{+1.34}_{-1.69}$ & $-6.50^{+0.78}_{-0.56}$ & $-4.70^{+1.17}_{-1.54}$ & $-6.37^{+0.90}_{-0.48}$ & $-4.74^{+0.91}_{-1.31}$  & $-6.39^{+0.58}_{-0.38}$ \\ 
$\log{X}_\mathrm{NH_3}$ & $-8.65^{+2.32}_{-2.17}$ & $-8.85^{+2.04}_{-2.06}$ & $-8.58^{+2.20}_{-2.17}$ & $-8.34^{+2.29}_{-2.31}$ & $-8.92^{+2.05}_{-1.92}$ & $-8.98^{+2.04}_{-1.95}$ & $-8.58^{+2.44}_{-2.17}$ & $-8.97^{+2.06}_{-1.98}$ & $-8.41^{+2.39}_{-2.24}$ & $-8.94^{+2.05}_{-2.05}$ \\ 
$\log{X}_\mathrm{HCN}$ & $-3.07^{+1.42}_{-5.35}$ & $-7.47^{+5.43}_{-2.99}$ & $-3.80^{+1.47}_{-3.85}$ & $-2.20^{+0.84}_{-1.04}$ & $-9.24^{+1.99}_{-1.75}$ & $-9.30^{+1.93}_{-1.78}$ & $-8.50^{+2.47}_{-2.21}$ & $-9.32^{+1.89}_{-1.77}$ & $-8.19^{+2.67}_{-2.40}$ & $-9.33^{+1.95}_{-1.78}$ \\ 
$\log{X}_\mathrm{H_2S}$ & $-5.89^{+2.01}_{-3.87}$ & $-4.56^{+0.69}_{-2.40}$ & $-7.16^{+2.89}_{-3.01}$ & $-5.95^{+3.10}_{-3.71}$ & $-4.50^{+1.24}_{-3.59}$ & $-4.03^{+0.94}_{-0.51}$ & $-8.50^{+2.47}_{-2.21}$ & $-4.24^{+0.71}_{-0.47}$ & $-6.30^{+2.55}_{-3.46}$ & $-4.14^{+0.54}_{-0.38}$  \\ 
$\log{X}_\mathrm{CS_2}$ & $-7.30^{+2.98}_{-3.01}$ & $-8.13^{+2.43}_{-2.57}$ & $-6.95^{+2.74}_{-3.05}$ & $-7.03^{+3.05}_{-3.14}$ & $-7.94^{+2.35}_{-2.54}$ & $-8.34^{+2.23}_{-2.38}$ &  $-7.14^{+2.58}_{-2.95}$ & $-8.12^{+2.13}_{-2.51}$ & $-7.68^{+2.43}_{-2.77}$ & $-8.97^{+2.05}_{-1.99}$ \\ 
$\log{X}_\mathrm{SO_2}$ & $-8.29^{+2.61}_{-2.39}$ & $-8.83^{+2.17}_{-2.03}$ & $-8.32^{+2.26}_{-2.24}$ & $-7.77^{+2.61}_{-2.65}$ & $-7.79^{+2.11}_{-2.63}$ & $-7.98^{+2.08}_{-2.62}$ & $-8.16^{+2.21}_{-2.35}$ & $-8.69^{+2.07}_{-2.17}$ & $-8.53^{+2.20}_{-2.19}$  & $-9.19^{+1.99}_{-1.84}$\\ 
$\log{X}_\mathrm{Na}$ & $-7.84^{+3.39}_{-2.71}$ & $-8.89^{+2.48}_{-2.00}$ & $-6.23^{+2.82}_{-3.24}$ & $-6.45^{+2.39}_{-3.14}$ & $-7.83^{+3.16}_{-2.66}$ & $-8.93^{+2.29}_{-1.98}$ & $-5.95^{+3.18}_{-3.48}$ & $-8.34^{+2.34}_{-2.34}$ & $-6.16^{+3.24}_{-3.50}$  & $-8.36^{+2.22}_{-2.32}$ \\
$\log{X}_\mathrm{K}$  & $-9.35^{+2.61}_{-1.74}$ & $-10.24^{+1.59}_{-1.18}$ & $-8.32^{+2.43}_{-2.34}$ & $-8.93^{+2.26}_{-2.06}$ & $-9.42^{+2.38}_{-1.73}$ & $-10.35^{+1.47}_{-1.13}$ & $-7.86^{+3.08}_{-2.56}$ & $-10.13^{+1.53}_{-1.27}$ & $-7.41^{+2.85}_{-2.87}$ & $-10.20^{+1.43}_{-1.22}$  \\   

\midrule

% M/H ($\times$ solar) & \\
% M/H ($\times$ stellar) & \\
% C/O & \\
$Z/Z_\odot$ & $21.65^{+371.55}_{-21.59}$ & $0.07^{+103.48}_{-0.05}$ & $16.21^{+170.26}_{-15.06}$ & $62.02^{+358.82}_{-55.43}$ & $0.70^{+15.38}_{-0.64}$ & $0.11^{+1.33}_{-0.08}$ &  $14.06^{+140.58}_{-13.79}$ & $0.07^{+0.62}_{-0.05}$  & $26.18^{+233.75}_{-25.00}$ &$0.08^{+0.23}_{-0.05}$\\

$Z/Z_*$ & $10.85^{+186.22}_{-10.82}$ & $0.03^{+51.86}_{-0.02}$ & $8.12^{+85.33}_{-7.55}$ & $31.09^{+179.84}_{-27.78}$ & $0.35^{+7.71}_{-0.32}$ & $0.06^{+0.67}_{-0.04}$ & $7.05^{+70.46}_{-6.91}$ & $0.04^{+0.31}_{-0.02}$ & $13.12^{+117.15}_{-12.53}$  & $0.04^{+0.12}_{-0.02}$ \\

C/O & $0.49^{+0.15}_{-0.41}$ & $0.13^{+0.53}_{-0.08}$ & $0.46^{+0.12}_{-0.25}$  & $0.63^{+0.20}_{-0.11}$ &
$0.07^{+0.40}_{-0.06}$ & $0.07^{+0.43}_{-0.05}$ & $0.03^{+0.15}_{-0.03}$ & $0.04^{+0.13}_{-0.02}$&
$0.12^{+0.18}_{-0.09}$ & $0.03^{+0.05}_{-0.01}$ \\

\midrule
d.o.f. & 76 & 79 & 76 & 79 & 76 & 79 & 76 & 79 & 76 & 79  \\
$\chi^2_\nu$ & 1.57 & 1.54 & 1.61 & 1.63 & 1.66 & 1.64 & 1.71 & 1.63 & 1.45 & 1.44\\
$\ln{Z}$ & 828.61 & 828.02 & 831.13 & 829.82 & 824.94 & 824.45 & 827.44 & 825.35 & 1294.39 & 1289.90  \\

$\ln{B}_\mathrm{H_2O}$ & - & - & - & - & - & - & - & - & 7.89 & - \\
$\ln{B}_\mathrm{CO_2}$ & - & - & - & - & - & - & - & - & 22.78 & - \\
$\ln{B}_\mathrm{CH_4}$ & - & - & - & - & - & - & - & - & 1.98 & - \\

% BIC & & & \\
% AIC & & & \\
% BPICS & & & \\
\end{tabular}
\end{table}

\begin{figure}
    \centering
    \includegraphics[width=\linewidth]{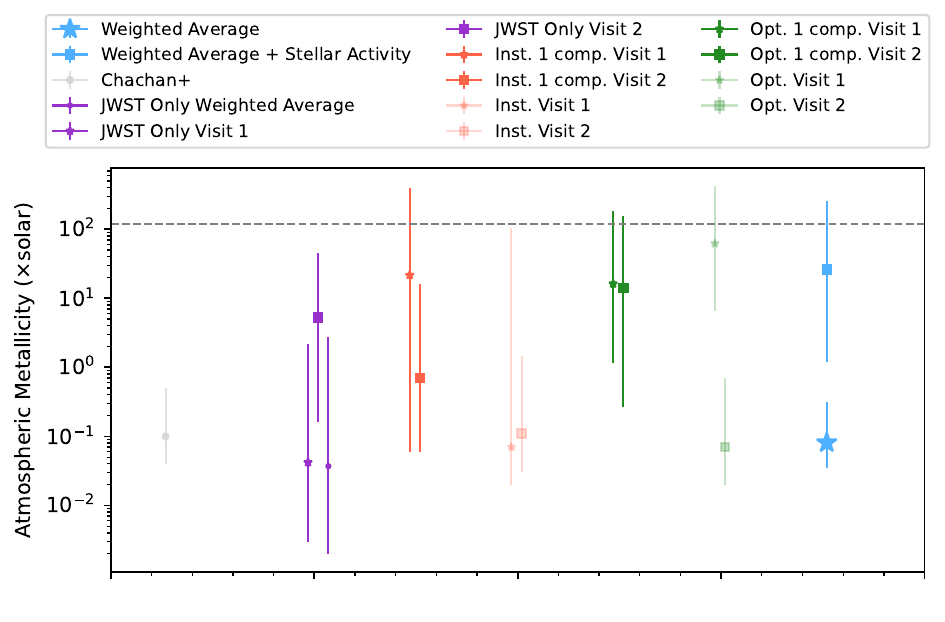}
    \caption{Metallicities and 1-$\sigma$ uncertainties for HAT-P-11b as reported by \citet{Chachan2019} (grey), and the results of this work. From left to right, JWST only retrievals for each visit and the weighted average (purple), the HST+JWST instrumental offset model with and without a stellar contamination component (dark and light orange, respectively), the HST+JWST optimised offset model with and without a stellar contamination component (dark and light green, respectively), and the weighted average HST+JWST model (blue). For both visits, like-for-like retrieval set-ups are consistent within 1-$\sigma$, other than for the optimised offset model without stellar activity (light green). The dashed line corresponds to the approximate value of the Solar System mass-metallicity trend at the mass of HAT-P-11b.}
    \label{fig:hp11_mets}
\end{figure}

\begin{figure*}
    \centering
    \includegraphics[width=\linewidth]{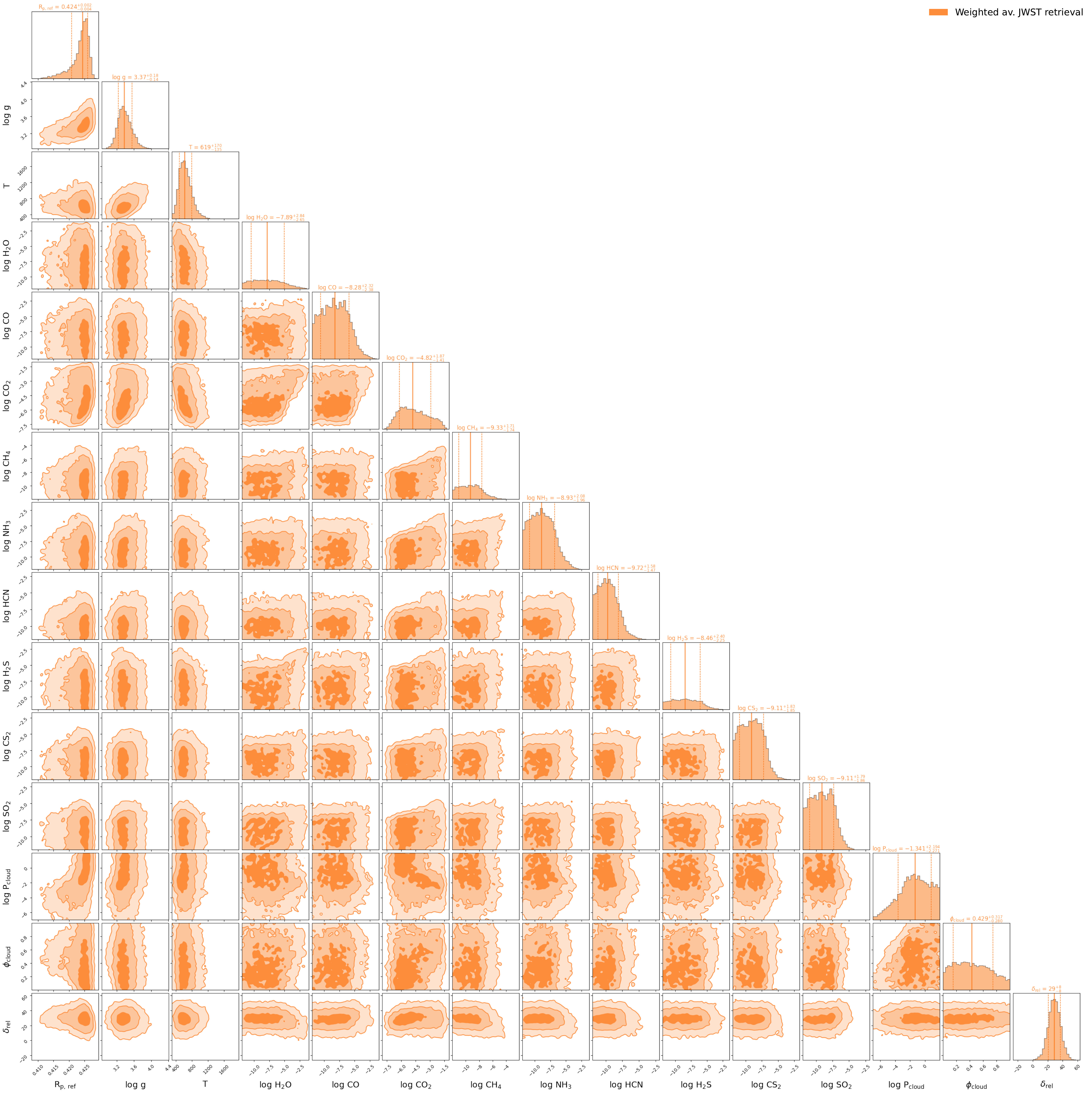}
    \caption{Posterior distribution for the free chemistry retrieval on the weighted average JWST-only 30-pixel spectrum. Reported uncertainties are the 1-$\sigma$ / 16th and 84th percentiles.}
    \label{fig:jwst_corner}
\end{figure*}

\begin{figure*}
    \centering
    \includegraphics[width=\linewidth]{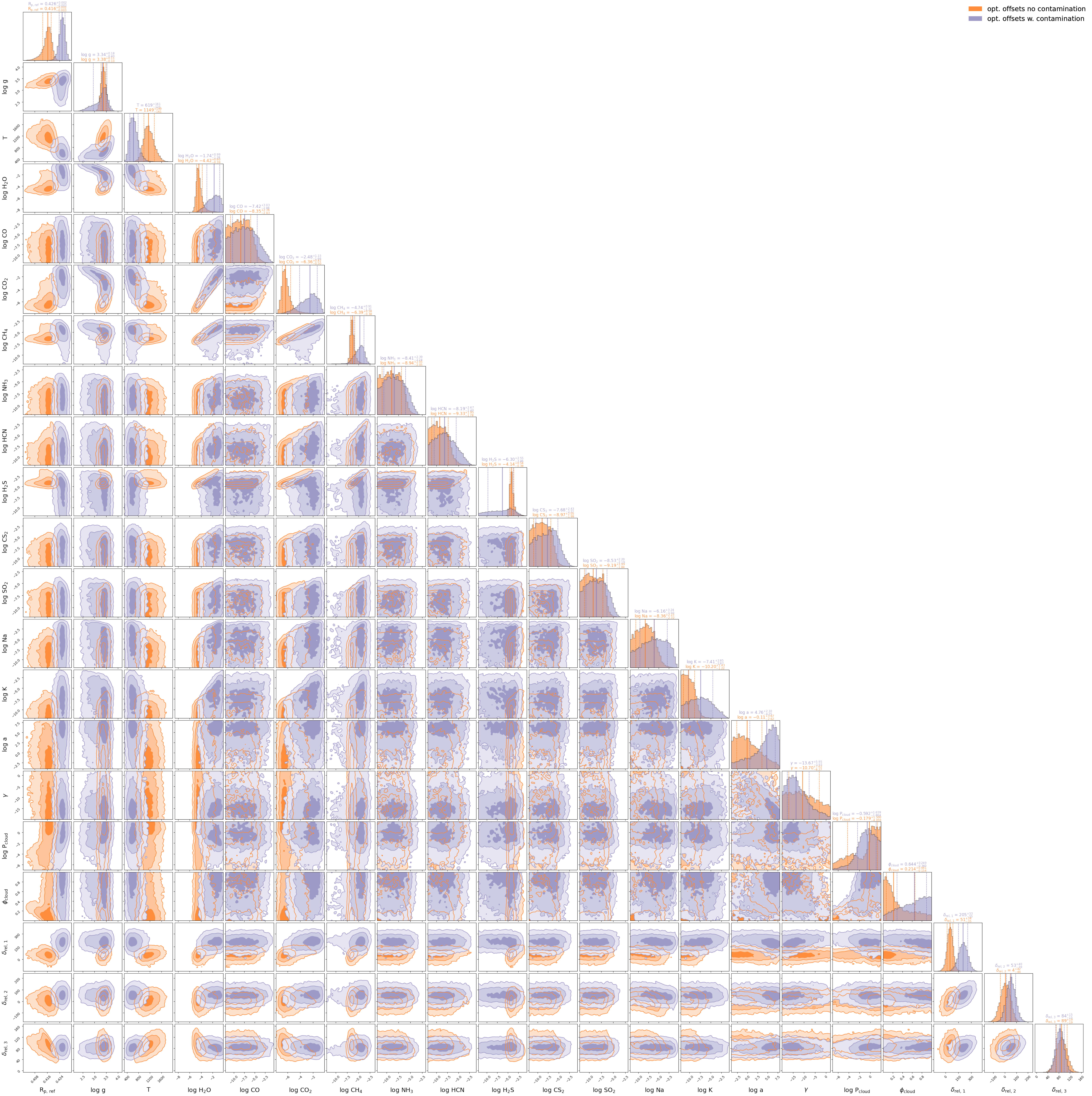}
    \caption{Posterior distribution for the free chemistry retrievals on the HST + weighted average 30-pixel JWST spectrum, for the `optimised' offset model, with (orange) and without (purple) stellar contamination. Reported uncertainties are the 1-$\sigma$ / 16th and 84th percentiles.}
    \label{fig:hst_jwst_corner}
\end{figure*}

\end{document}